\documentclass[a4paper,fleqn]{cas-sc}

\usepackage[natbibapa]{apacite}
\usepackage{tabularx}
\usepackage{multirow}
\usepackage{longtable}
\makeatletter
\def\LT@makecaption#1#2#3{%
  \LT@mcol\LT@cols{l}{\hbox to\z@{\parbox[t]\LTcapwidth{%
    \rightskip=0pt\sffamily\small\textbf{\color{scolor}#2}\par#3\par\vskip4pt}\hss}}}
\makeatother
\usepackage{lscape}
\usepackage{tikz}
\usepackage{pgfplots}
\pgfplotsset{compat=1.18}
\usepgfplotslibrary{groupplots}
\usepackage{flafter}
\usepackage{placeins}
\newcounter{satprocedure}
\newcounter{satline}
\newcommand{\satlineno}{\stepcounter{satline}\makebox[1.5em][r]{\scriptsize\arabic{satline}}\>}

\def\tsc#1{\csdef{#1}{\textsc{\lowercase{#1}}\xspace}}
\tsc{WGM}
\tsc{QE}

\newtheorem{theorem}{Theorem}

\newtheorem{proposition}[theorem]{Proposition}
\newdefinition{rmk}{Remark}
\newproof{pf}{Proof}
\newproof{pot}{Proof of Theorem \ref{thm}}

\begin{document}
\let\WriteBookmarks\relax
\def\floatpagepagefraction{1}
\def\textpagefraction{.001}

\shorttitle{Exact Solutions for the Distributed Job Shop Scheduling Problem}    

\shortauthors{Huy Tuan Nguyen, Duc Nguyen Kim Trung, and Khanh To Van}

\title [mode = title]{Exact Solutions for the Distributed Job Shop Scheduling Problem}  

\author[1]{Huy Tuan Nguyen}[
  orcid=0009-0000-8781-7010
]
\ead{24020165@vnu.edu.vn}
\credit{Methodology, Software, Validation, Investigation, Data curation, Visualization, Writing -- review \& editing}

\affiliation[1]{organization={Faculty of Information Technology, VNU University of Engineering and Technology},
            addressline={E3 Building, 144 Xuan Thuy Street, Cau Giay},
            city={Ha Noi},
            postcode={11314},
            country={Vietnam}}

\author[1]{Duc Nguyen Kim Trung}[
  orcid=0009-0001-7828-4985
]
\ead{23021533@vnu.edu.vn}
\credit{Conceptualization, Methodology, Formal analysis, Visualization, Writing -- original draft, Writing -- review \& editing}

\author[1]{Khanh To Van}[
  orcid=0009-0008-1907-7848
]
\cormark[1]
\ead{khanhtv@vnu.edu.vn}
\credit{Investigation, Conceptualization, Methodology, Formal analysis, Supervision, Project administration, Writing -- review \& editing}

\cortext[1]{Corresponding author}

\begin{abstract}
The distributed job shop scheduling problem (DJSP) requires coordinating factory assignment and operation scheduling to minimize makespan. Research on the DJSP has been dominated by heuristic methods, which currently achieve state-of-the-art solution quality, while certifying optimality remains a major computational challenge. Exact approaches can provide optimal solutions, but remain underexplored, with existing studies relying primarily on MILP formulations that exhibit limited scalability. To address this gap, we propose the first SAT-based exact approach for the DJSP, built on an efficient Boolean representation, together with a constraint programming (CP) formulation adapted from the distributed flexible job shop scheduling problem. The proposed SAT encoding jointly captures factory assignments, operation precedence, and assignment-dependent machine conflicts. Combined with incremental SAT solving, it checks feasibility under progressively tighter makespan bounds using a persistent solver, reusing learned clauses across iterations to establish optimality. We further investigate the computational impact of factory symmetry breaking. Extensive experiments on 210 Taillard-derived instances involving two, three, and four factories demonstrate the effectiveness of the two proposed SAT configurations, with and without factory symmetry breaking, in improving best-known solutions and establishing optimality for the DJSP. The SAT configurations improve the best-known makespans for 53 of the 210 instances (25\%). Moreover, the SAT configurations certify optimality for all 67 additional instances (32\% of the benchmark) beyond those already certified by state-of-the-art heuristic methods. These results demonstrate the effectiveness of SAT as an exact optimization approach for the DJSP and provide improved benchmark solutions and additional optimality certificates for future research.
\end{abstract}


\maketitle

\section{Introduction}\label{sec:introduction}

Production scheduling determines how limited manufacturing resources are allocated over time to execute production tasks. Effective scheduling requires coordinating processing requirements and competing demands for machines while controlling production completion times \citep{pinedo2016scheduling}. The job shop scheduling problem (JSP) provides a fundamental model for this setting, in which each job consists of a prescribed sequence of operations, each requiring a designated machine for a given processing time \citep{manne1960job}. The objective considered here is to minimize the makespan, defined as the completion time of the last operation, subject to the precedence constraints within each job and the requirement that each machine process at most one operation at a time. The makespan-minimization JSP has attracted extensive research on exact and heuristic solution methods, from classical exact algorithms and tabu search \citep{carlier1989algorithm,nowicki1996fast} to recent advances in neighborhood search and constraint programming \citep{tamssaouet2023general,yuraszeck2026comprehensive}. Nevertheless, the problem is strongly NP-hard \citep{garey1976complexity}, and finding optimal schedules and certifying their optimality remain computationally challenging in general.

The distributed job shop scheduling problem (DJSP) extends the JSP to multiple factories by jointly considering job-to-factory assignment and operation scheduling to minimize the global makespan \citep{naderi2014modeling}. These decisions are closely coupled because factory assignments determine which operations compete for the same machines, thereby affecting their sequencing and the resulting makespan. Balancing workloads across factories is insufficient to guarantee a minimum makespan because aggregate workloads do not capture machine conflicts or the precedence constraints that limit the parallel execution of operations. This motivates methods that coordinate factory assignment and operation scheduling \citep{huang2024iterated,huang2026enhanced}. The DJSP inherits the NP-hardness of the JSP \citep{naderi2014modeling}, and the interaction between factory assignment and the sequencing of job operations within each factory introduces an additional challenge in finding globally optimal schedules.

While existing approaches have made substantial progress in finding high-quality DJSP schedules through constructive heuristics, evolutionary search, and local improvement \citep{xie2024hybrid,huang2024iterated,huang2026enhanced}, they provide no general optimality guarantee, beyond instances on which a reported makespan happens to match an elementary lower bound. Conversely, although exact approaches based on mixed-integer linear programming (MILP) have been developed to find optimal solutions \citep{naderi2014modeling,naderi2015improved}, solving these formulations requires substantial computational effort, limiting their success in certifying optimality mainly to small instances. These limitations motivate the development of effective methods capable of both obtaining high-quality schedules and certifying optimality.

Constraint programming (CP) has demonstrated strong performance on scheduling problems \citep{laborie2018optimizer,yuraszeck2026comprehensive}. While MILP relies on linear formulations and relaxation-based search \citep{ku2016mixed}, CP uses interval variables and global scheduling constraints to propagate temporal and resource restrictions during search \citep{laborie2018optimizer}. For the distributed flexible job shop scheduling problem (DFJSP), \citet{meng2020mixed} demonstrated the effectiveness of CP in both finding high-quality schedules and certifying optimality. Since the DJSP is a special case of the DFJSP in which each operation has a fixed machine requirement, this CP model can also be specialized to the DJSP. However, the effectiveness of applying this CP model to the DJSP has not been fully evaluated.

Boolean satisfiability (SAT) offers another promising paradigm for exact scheduling by encoding the existence of a schedule within a given makespan bound as a propositional formula. Through conflict-driven clause learning \citep{marquessilva2021conflict} and incremental solving \citep{een2004extensible}, modern SAT solvers efficiently prune incompatible decisions and reuse learned clauses across successive makespan checks to certify optimality. This mechanism is well-suited to the coupled decision structure of the DJSP. Because factory assignment dictates whether operations from different jobs compete for the same machine, the interaction between job allocation and operation sequencing can be directly captured using Boolean variables and conditional disjunctive clauses. Despite this natural structural fit, to the best of our knowledge, SAT-based approaches have not yet been explored for the DJSP.

To address this gap, we propose a SAT-based exact approach and adapt the CP model of \citet{meng2020mixed} for DJSP makespan minimization. Both approaches jointly optimize factory assignment and operation scheduling. The SAT approach constitutes the main methodological contribution, whereas the CP model serves as a strong exact baseline built on interval-based scheduling constraints.

The main contributions of this study are as follows:

\begin{enumerate}
\item We introduce the first SAT-based exact approach, to the best of our knowledge, specifically designed for DJSP makespan minimization, and adapt a CP formulation as a strong interval-based exact baseline. The SAT approach employs an efficient Boolean encoding that jointly captures factory assignment, operation precedence, and assignment-dependent machine conflicts, combined with incremental SAT solving under progressively tightened makespan bounds to improve schedules and certify optimality. The adapted CP formulation extends the model of \citet{meng2020mixed} to jointly represent factory assignment and operation scheduling through optional operation intervals and job-level assignment constraints.

\item We conduct extensive experiments on 210 Taillard-derived DJSP instances involving two, three, and four factories. The proposed SAT approaches establish 53 new best-known makespans (25\% of the benchmark), 20 of which are also attained by the adapted CP approach. Furthermore, the SAT approaches certify optimality for 67 additional instances (32\% of the benchmark) beyond those certified by state-of-the-art heuristic methods for the DJSP, demonstrating their effectiveness in both improving solution quality and establishing optimality.

\end{enumerate}

The remainder of this paper is organized as follows. Section~\ref{sec:related-works} reviews previous approaches to the DJSP, while Section~\ref{sec:problem-definition} defines the problem and presents its MILP formulation. Section~\ref{sec:solution-approaches} describes the heuristic procedure for computing an initial upper bound, the adapted CP model, and the proposed SAT encoding and incremental optimization procedure. Section~\ref{sec:computational-experiments} presents the benchmark instances and experimental setup, compares the computational performance of SAT and CP, and evaluates the obtained makespans against previously published results. Finally, Section~\ref{sec:conclusion} summarizes the main findings and concludes the paper.

\section{Literature Review}\label{sec:related-works}

Research on DJSP solution methods has pursued both heuristic search for high-quality schedules and exact optimization for certifying the optimality of solutions. Table~\ref{tab:djsp-related-work} provides an overview of DJSP studies and related research on the DFJSP, including their key contributions, the problems addressed, and whether optimality is certified.

Heuristic approaches to the DJSP have developed through constructive scheduling, population-based search combined with local improvement, and learned decision policies. \citet{naderi2014modeling} proposed greedy operation-insertion heuristics that eliminate redundant permutations representing the same schedule, while their subsequent study \citep{naderi2015improved} developed simulated annealing with encoding-specific moves, local search, and restart mechanisms. Ant colony approaches incorporated local search to exploit machine idle intervals \citep{chaouch2017modified} and diversified factory assignments through effective workload information and randomized job permutations \citep{chaouch2019dynamic}. \citet{sahman2021discrete} combined a discrete spotted hyena optimizer with random-key encoding, workload-based factory ordering, and greedy schedule construction. Learning-based methods have also sought to coordinate assignment and sequencing. \citet{huang2024endtoend} used a graph neural network and proximal policy optimization to select operation--factory pairs jointly, whereas \citet{huang2023cooperative} developed cooperating assignment and sequencing agents based on deep Q-networks for the dynamic DJSP with random job arrivals.

Recent hybrid search methods further integrate factory assignment and operation sequencing through problem-specific operators and local improvement. \citet{xie2024hybrid} proposed a hybrid genetic tabu search algorithm (HGTSA) whose crossover and mutation operators target the critical factory, with tabu search further improving its operation schedule; the method improved upper bounds for 235 of 240 benchmark instances. \citet{wang2024multidisjunctive} developed a multi-disjunctive-graph model-based memetic algorithm (MDGMBMA) that represents factory assignment and operation sequencing through a dedicated encoding and two decoding strategies. Its tabu search uses a neighborhood based on critical job exchanges between factories to improve factory assignments. \citet{huang2024iterated} developed an iterated greedy algorithm integrating job insertion (IGJI), which exploits machine idle time during insertion, uses three job-level destruction--reconstruction mechanisms to adjust factory assignments, and applies tabu search to improve sequencing. IGJI reported 231 new solutions on 240 instances relative to the reference results used in that study. \citet{huang2026enhanced} introduced an enhanced graphical method (EGM) that combines bidirectional shifting and layered path planning based on non-dominated sorting with three neighborhood structures and dynamic tabu search on the critical factory. EGM attained the best compared solutions on 188 of 210 instances, including 71 new best-known solutions. Together, these studies demonstrate the benefits of eliminating redundant representations, coordinating assignment and sequencing, and exploiting critical-factory structure.

\begin{table}[t]
\caption{Representative studies on the DJSP and DFJSP.}
\label{tab:djsp-related-work}
\small
\setlength{\tabcolsep}{4pt}
\renewcommand{\arraystretch}{1.13}
\begin{tabularx}{\linewidth}{@{}>{\raggedright\arraybackslash}p{0.21\linewidth}>{\raggedright\arraybackslash}X>{\raggedright\arraybackslash}p{0.16\linewidth}>{\raggedright\arraybackslash}p{0.18\linewidth}@{}}
\toprule
Work & Contribution & Problem & Optimality certification \\
\midrule
\citet{naderi2014modeling} & Sequence- and position-based MILP; greedy insertion with redundancy elimination & DJSP & Yes, via MILP \\
\citet{naderi2015improved} & Improved MILP; simulated annealing with local search and restart & DJSP & Yes, via MILP \\
\citet{chaouch2017modified} & Modified ant colony optimization with local search & DJSP & No \\
\citet{chaouch2019dynamic} & Dynamic factory assignment integrated with hybrid ant colony optimization & DJSP & No \\
\citet{sahman2021discrete} & Discrete spotted hyena search with workload-based ordering and greedy construction & DJSP & No \\
\citet{huang2023cooperative} & Cooperative assignment and sequencing agents using deep reinforcement learning & DJSP with random job arrivals & No \\
\citet{huang2024endtoend} & Graph neural network policy with joint operation--factory actions & DJSP & No \\
\citet{xie2024hybrid} & Hybrid genetic tabu search with critical-factory-based operators & DJSP & No \\
\citet{wang2024multidisjunctive} & Multi-disjunctive-graph-based memetic search with critical job exchanges and tabu search & DJSP & No \\
\citet{huang2024iterated} & Iterated greedy search with idle-time-based job insertion and tabu search & DJSP & No \\
\citet{huang2026enhanced} & Enhanced graphical search with bidirectional shifting, layered path planning, and dynamic tabu search & DJSP & No \\
\citet{meng2020mixed} & Four MILP formulations and an interval-based CP model & DFJSP & Yes, via MILP and CP \\
\citet{xiong2026logic} & Logic-based Benders decomposition integrating MILP, enhanced CP, and critical-path local search & DFJSP & Yes, on instances with a closed optimality gap \\
\bottomrule
\end{tabularx}
\end{table}

For exact DJSP optimization, \citet{naderi2014modeling} proposed sequence-based and position-based MILP formulations. Under a 3000~s limit, the sequence-based formulation certified optimality for 17 of 24 small instances, compared with 7 for the position-based formulation. Although the position-based formulation uses fewer binary variables, its larger constraint set was associated with poorer computational performance in those experiments. The comparison illustrates the importance of formulation structure beyond variable count alone. In subsequent work, \citet{naderi2015improved} refined their sequence-based model to reduce overall size. This improved formulation certified optimality for 20 of the 24 small instances within the same 3000~s cutoff and achieved tighter gaps on the remaining unsolved cases. These results show that formulation structure strongly affects the performance of MILP models, although the reported optimality certificates remain limited to small instances.

Beyond these MILP approaches, CP has demonstrated strong performance on scheduling problems in general \citep{laborie2018optimizer,yuraszeck2026comprehensive} and on the closely related DFJSP in particular \citep{meng2020mixed}. \citet{meng2020mixed} proposed a CP model using interval variables and optional processing alternatives, with global constraints enforcing alternative selection, machine non-overlap, and operation precedence. The CP model obtained 11 new best-known solutions, while the study's MILP and CP models certified 62 best-known solutions as optimal. Its reported performance relative to four MILP formulations and existing algorithms supports investigating scheduling-oriented constraints for distributed job shops. More recently, \citet{xiong2026logic} incorporated CP into three logic-based Benders decomposition frameworks for the DFJSP. These frameworks coordinate MILP master problems and CP subproblems, with a hybrid variant combining an enhanced CP model and critical-path-based local search. On an extended set of 286 instances, the hybrid algorithm achieved a reported average optimality gap below 1.20\%. Since the DJSP is a special case of the DFJSP with fixed machine requirements, the CP formulation of \citet{meng2020mixed} can be specialized to jointly model factory assignment and operation sequencing in the DJSP. However, the studies reviewed above have not examined this specialization or systematically evaluated its effectiveness on DJSP benchmarks.

Alongside MILP and CP, SAT offers a distinct exact paradigm that formulates operation precedence and resource non-overlap directly in propositional logic. Applying this paradigm to the distributed setting of the DJSP is particularly appealing because the coupling between job-to-factory allocation and machine contention can be expressed as conditional logical constraints rather than linear relaxations or interval-based propagators. However, the existing exact literature on distributed shop scheduling has focused exclusively on MILP and CP formulations, leaving SAT-based approaches unexplored for the DJSP.

Overall, the heuristic and learning-based methods reviewed above improve upper bounds but provide no general optimality guarantee, beyond instances on which a reported makespan happens to match an elementary lower bound, whereas exact optimization for the DJSP has so far relied on MILP formulations whose optimality certificates are limited to small instances. Although CP has demonstrated strong performance on the closely related DFJSP and SAT is naturally suited to modeling the coupled discrete decisions of the DJSP, neither paradigm has been systematically adapted or evaluated for this problem. To address this gap, we develop a SAT encoding that jointly captures factory allocation and conditional machine sequencing, alongside a DJSP specialization of the CP model of \citet{meng2020mixed} as a strong exact baseline.

\section{Problem Statement and Mathematical Formulation}\label{sec:problem-definition}

The DJSP coordinates job allocation and operation scheduling across multiple factories to minimize the overall completion time. Consider a set of jobs $\mathcal J=\{1,\ldots,n\}$ to be processed at a set of identical factories $\mathcal F=\{1,\ldots,q\}$, each equipped with a set of $m$ machines $\mathcal M=\{1,\ldots,m\}$. Each job $j\in\mathcal J$ consists of a sequence of $r_j$ operations $O_{j,1},\ldots,O_{j,r_j}$. Operation $O_{j,k}$ requires machine $\mu_{j,k}\in\mathcal M$ for an integer processing time $p_{j,k}\in\mathbb Z_{>0}$, which are identical across all factories.

A schedule assigns each job to exactly one factory and specifies the integer start time $s_{j,k}\in\mathbb Z_{\ge0}$ of each operation $O_{j,k}$, which then completes at time $s_{j,k}+p_{j,k}$. Within its assigned factory, the operations of a job must be processed in the prescribed order, with waiting allowed between consecutive operations. Each machine can process at most one operation at a time, and operations run without interruption once started. All jobs and machines are available from time zero, and transportation and setup times are omitted. The objective is to minimize the global makespan $C_{\max}$, defined as the maximum completion time among all jobs:
\begin{equation}
C_{\max}=\max_{j\in\mathcal J}\,(s_{j,r_j}+p_{j,r_j}).
\label{eq:global-makespan}
\end{equation}
Table~\ref{tab:djsp-notation} summarizes the main notation used throughout this paper.

\begin{table}[pos=htbp]
\caption{Main notation for the DJSP and the SAT and CP formulations.}
\label{tab:djsp-notation}
\small
\renewcommand{\arraystretch}{1.08}
\begin{tabularx}{\linewidth}{@{}l>{\raggedright\arraybackslash}X@{}}
\toprule
Symbol & Definition \\
\midrule
\multicolumn{2}{@{}l}{\textit{Problem parameters and schedule variables}} \\
$\mathcal J,\mathcal F,\mathcal M$ & Sets of jobs $\{1,\ldots,n\}$, factories $\{1,\ldots,q\}$, and machines $\{1,\ldots,m\}$. \\
$O_{j,k}$ & The $k$-th operation of job $j\in\mathcal J$, for $k\in\{1,\ldots,r_j\}$. \\
$\mu_{j,k},p_{j,k}$ & Required machine $\mu_{j,k}\in\mathcal M$ and processing time $p_{j,k}\in\mathbb Z_{>0}$ of $O_{j,k}$. \\
$\mathcal P$ & Set of competing operation pairs, i.e., operations of different jobs that require the same machine, each listed once as $(u,v)=(O_{j,k},O_{j',k'})$ with $j<j'$ and $\mu_{j,k}=\mu_{j',k'}$. \\
$s_{j,k}$ & Start time of operation $O_{j,k}$ (completion time is $s_{j,k}+p_{j,k}$). \\
$C_{\max}$ & Global makespan of the schedule. \\
\addlinespace[4pt]
\multicolumn{2}{@{}l}{\textit{Bounds on the makespan}} \\
$H$ & Makespan of the initial heuristic schedule, used as an upper bound by all exact methods and as the planning horizon of the SAT encoding (Subsection~\ref{sec:initial-ub}). \\
$\mathrm{LB}$ & Lower bound~\eqref{eq:trivial-lb}, given by the largest total processing time of any job. \\
$B$ & Candidate makespan bound tested in each SAT call. \\
\addlinespace[4pt]
\multicolumn{2}{@{}l}{\textit{SAT encoding parameters and variables}} \\
$E_{j,k},L_{j,k}$ & Earliest and latest start times of $O_{j,k}$ within horizon $H$. \\
$x_{j,k,t}$ & True iff operation $O_{j,k}$ starts at or after time threshold $t$ ($s_{j,k}\ge t$). \\
$a_{j,f}$ & True iff job $j$ is assigned to factory $f$. \\
$z_{j,j'}$ & True iff jobs $j$ and $j'$ ($j<j'$) are assigned to the same factory. \\
$b_{u,v},b_{v,u}$ & If true, operation $u$ precedes $v$, or $v$ precedes $u$, respectively, for $(u,v)\in\mathcal P$. \\
\addlinespace[4pt]
\multicolumn{2}{@{}l}{\textit{CP interval variables}} \\
$I_{j,k}$ & Mandatory interval variable of size $p_{j,k}$ representing the execution of $O_{j,k}$. \\
$A_{j,k,f}$ & Optional interval variable of size $p_{j,k}$ representing the execution of $O_{j,k}$ in factory $f$. \\
\bottomrule
\end{tabularx}
\end{table}
 
The DJSP can be formulated as a mixed-integer linear program (MILP) using the sequence-based model of \citet{naderi2015improved}. Let $\alpha_{j,f}\in\{0,1\}$ equal $1$ if job $j$ is assigned to factory $f$, and $0$ otherwise. For each operation $O_{j,k}$, let $c_{j,k}\in\mathbb R_{\ge0}$ denote its completion time, so that $s_{j,k}=c_{j,k}-p_{j,k}$. For each competing pair $(O_{j,k},O_{j',k'})\in\mathcal P$ assigned to the same factory, $y_{j,j',k,k'}\in\{0,1\}$ equals $1$ if $O_{j,k}$ precedes $O_{j',k'}$, and $0$ otherwise.

Let $M=\sum_{j\in\mathcal J}\sum_{k=1}^{r_j}p_{j,k}$ be the makespan of a schedule that processes all operations sequentially in one factory. Using this upper bound as the big-$M$ constant, the MILP model is given by
\begingroup
\interdisplaylinepenalty=10000
\begin{subequations}\label{eq:milp-model}
\begin{align}
\min\quad&C_{\max},
\label{eq:milp-objective}\\
\text{s.t.}\quad&\sum_{f\in\mathcal F}\alpha_{j,f}=1,
&&\forall j\in\mathcal J,
\label{eq:milp-assignment}\\
&c_{j,k}\ge p_{j,k},
&&\forall j\in\mathcal J,\quad 1\le k\le r_j,
\label{eq:milp-operation-completion}\\
&c_{j,k+1}\ge c_{j,k}+p_{j,k+1},
&&\forall j\in\mathcal J,\quad 1\le k<r_j,
\label{eq:milp-job-order}\\
&\begin{aligned}
c_{j',k'}&\ge c_{j,k}+p_{j',k'}-M(3-y_{j,j',k,k'}-\alpha_{j,f}-\alpha_{j',f}),\\
c_{j,k}&\ge c_{j',k'}+p_{j,k}-M(2+y_{j,j',k,k'}-\alpha_{j,f}-\alpha_{j',f}),
\end{aligned}
&&\forall (O_{j,k},O_{j',k'})\in\mathcal P,\quad \forall f\in\mathcal F,
\label{eq:milp-machine-order}\\
&C_{\max}\ge c_{j,k},
&&\forall j\in\mathcal J,\quad 1\le k\le r_j.
\label{eq:milp-global-makespan}
\end{align}
\end{subequations}
\endgroup

Objective~\eqref{eq:milp-objective} minimizes the global makespan. Constraint~\eqref{eq:milp-assignment} assigns each job to exactly one factory. Constraint~\eqref{eq:milp-operation-completion} ensures that each operation starts at or after time zero, and constraint~\eqref{eq:milp-job-order} enforces the operation sequence of each job. For a competing pair in the same factory, constraints~\eqref{eq:milp-machine-order} use $y_{j,j',k,k'}$ to enforce the selected order and prevent overlap. For jobs assigned to different factories, the big-$M$ terms relax both inequalities. Finally, constraint~\eqref{eq:milp-global-makespan} bounds the completion time of each operation by $C_{\max}$. With integer processing times, the earliest schedule for any feasible assignment and machine order has integer completion times.

\begin{figure}[pos=htbp]
\centering
\begin{tikzpicture}[x=0.95cm,y=0.65cm,font=\small,
    operation/.style={draw=black!70,line width=0.4pt},
    jobone/.style={operation,fill=blue!25},
    jobtwo/.style={operation,fill=orange!35},
    jobthree/.style={operation,fill=green!25},
    jobfour/.style={operation,fill=violet!25}]
\foreach \offset/\factory/\finish in {0/1/9,-5.5/2/8} {
  \begin{scope}[shift={(0,\offset)}]
    \node[anchor=west,font=\small\bfseries] at (-0.8,3.3) {Factory $F_{\factory}$};
    \foreach \t in {0,...,9} {
      \draw[gray!25,line width=0.3pt] (\t,0.25) -- (\t,2.9);
      \draw (\t,0.05) -- (\t,-0.05) node[below] {\t};
    }
    \foreach \machine/\row in {1/2.5,2/1.5,3/0.5} {
      \node[anchor=east] at (-0.2,\row) {$M_{\machine}$};
      \draw[gray!40] (0,\row-0.36) -- (9,\row-0.36);
    }
    \draw[->] (0,0) -- (9.5,0) node[right] {Time};
    \draw[dashed,black!70] (\finish,0.15) -- (\finish,3.05);
  \end{scope}
}
\node[anchor=east] at (9,3.3) {$C_{\max}=9$};

\draw[jobone] (0,2.15) rectangle (3,2.85) node[midway] {$O_{1,1}$};
\draw[jobone] (3,1.15) rectangle (5,1.85) node[midway] {$O_{1,2}$};
\draw[jobone] (5,0.15) rectangle (9,0.85) node[midway] {$O_{1,3}$};
\draw[jobtwo] (0,0.15) rectangle (2,0.85) node[midway] {$O_{2,1}$};
\draw[jobtwo] (3,2.15) rectangle (5,2.85) node[midway] {$O_{2,2}$};
\draw[jobtwo] (5,1.15) rectangle (7,1.85) node[midway] {$O_{2,3}$};

\begin{scope}[shift={(0,-5.5)}]
\draw[jobthree] (0,1.15) rectangle (3,1.85) node[midway] {$O_{3,1}$};
\draw[jobthree] (3,0.15) rectangle (5,0.85) node[midway] {$O_{3,2}$};
\draw[jobthree] (5,2.15) rectangle (7,2.85) node[midway] {$O_{3,3}$};
\draw[jobfour] (0,2.15) rectangle (2,2.85) node[midway] {$O_{4,1}$};
\draw[jobfour] (3,1.15) rectangle (5,1.85) node[midway] {$O_{4,2}$};
\draw[jobfour] (5,0.15) rectangle (8,0.85) node[midway] {$O_{4,3}$};
\end{scope}

\foreach \pos/\style/\job in {0/jobone/1,2.5/jobtwo/2,5/jobthree/3,7.5/jobfour/4} {
  \draw[\style] (\pos,-7) rectangle +(0.35,0.35);
  \node[anchor=west] at (\pos+0.45,-6.825) {$J_{\job}$};
}
\end{tikzpicture}
\caption{An optimal schedule for the instance in Table~\ref{tab:djsp-example}.}
\label{fig:djsp-example-gantt}
\end{figure}
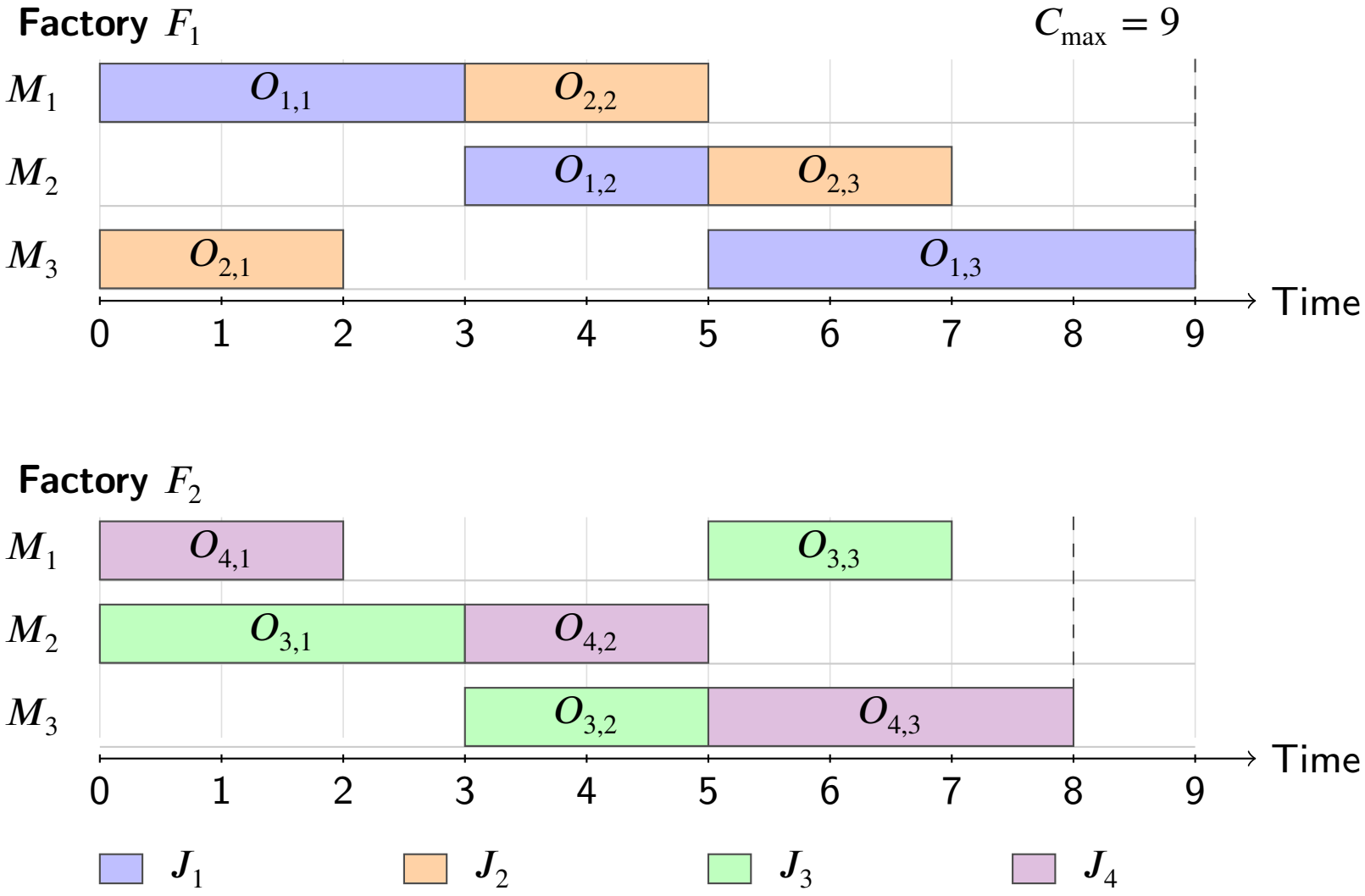

Table~\ref{tab:djsp-example} illustrates a DJSP instance with $n=4$ jobs, $m=3$ machines per factory, and $q=2$ identical factories, where each entry gives $(\mu_{j,k},p_{j,k})$. Figure~\ref{fig:djsp-example-gantt} depicts an optimal schedule that assigns $J_1,J_2$ to factory $F_1$ (completing at time $9$) and $J_3,J_4$ to factory $F_2$ (completing at time $8$), achieving an optimal makespan of $C_{\max}=9$.

\begin{table}[pos=htbp]
\caption{A DJSP instance with four jobs and two identical factories, each containing three machines.}
\label{tab:djsp-example}
\centering
\begin{tabular*}{\linewidth}{@{\extracolsep{\fill}}lccc@{}}
\toprule
Job & $O_{j,1}$ & $O_{j,2}$ & $O_{j,3}$ \\
\midrule
$J_1$ & $(M_1,3)$ & $(M_2,2)$ & $(M_3,4)$ \\
$J_2$ & $(M_3,2)$ & $(M_1,2)$ & $(M_2,2)$ \\
$J_3$ & $(M_2,3)$ & $(M_3,2)$ & $(M_1,2)$ \\
$J_4$ & $(M_1,2)$ & $(M_2,2)$ & $(M_3,3)$ \\
\bottomrule
\end{tabular*}
\end{table}

\section{Proposed Exact Optimization Methods}\label{sec:solution-approaches}

To solve the DJSP to optimality, we develop a SAT-based exact approach and, as a strong exact baseline, an interval-based CP model, together with a constructive heuristic that computes an initial upper bound on the makespan. Subsection~\ref{sec:initial-ub} presents this randomized heuristic, whose makespan $H$ serves as an upper bound for all exact methods and as the time horizon that bounds the start times in the SAT encoding, together with the lower bound used to terminate the exact searches early. Subsection~\ref{sec:cp-model} then specializes the CP formulation of \citet{meng2020mixed} to the DJSP, using optional operation intervals and job-level assignment constraints alongside precedence and machine non-overlap constraints to jointly model factory allocation and scheduling. Finally, Subsection~\ref{sec:sat-approach} presents a SAT encoding that exploits $H$ to restrict start-time domains, incorporates factory symmetry breaking, and minimizes the makespan via incremental solver calls.

\subsection{Initial Upper and Lower Bounds}\label{sec:initial-ub}

The proposed SAT encoding requires a finite time horizon to bound the possible start times represented by Boolean variables. The makespan of any feasible schedule provides a valid upper bound $H$ on the optimal makespan, allowing the search to be restricted to this horizon without excluding optimal solutions. Rather than relying on a trivial sequential schedule, we employ a constructive improvement heuristic to obtain a tighter horizon $H$ and thereby reduce the size of the SAT encoding.

Algorithm~\ref{alg:ub} combines load-based factory assignment, randomized schedule construction, and job reassignment from a critical factory. In the algorithm, a global schedule $S=(S_1,\ldots,S_q)$ partitions $\mathcal J$ into factory job sets $\{\mathcal J_f\}_{f\in\mathcal F}$, where each factory schedule $S_f$ has local makespan $C_f$ (with $C_f=0$ if $\mathcal J_f=\varnothing$). For each job $j\in\mathcal J$ and machine $i\in\mathcal M$, let $w_{j,i}=\sum_{k:\mu_{j,k}=i}p_{j,k}$ denote the total processing time of job $j$ on machine $i$, so that $\lambda_{f,i}=\sum_{j\in\mathcal J_f}w_{j,i}$ gives the total load on machine $i$ in factory $f$. For each operation $O_{j,k}$, let $\tau_{j,k}=\sum_{\ell=k+1}^{r_j}p_{j,\ell}$ be the remaining processing time of job $j$ after $O_{j,k}$. Furthermore, $U$ tracks the factories whose schedules require reconstruction, $d$ counts consecutive unsuccessful improvement attempts, and $\bot$ indicates an uninitialized schedule.

\par\addvspace{\intextsep}
\begingroup
\hrule\nobreak\smallskip
\noindent\refstepcounter{satprocedure}\textbf{Algorithm \thesatprocedure: Initial Upper-Bound Construction}\label{alg:ub}\par\nobreak
\smallskip\hrule\nobreak\smallskip
\small
\noindent\textbf{Input:} problem instance, time budget $T$, restart probability $\rho\in[0,1]$, exchange probability $\sigma\in[0,1]$, randomization range $\Delta\in[0,1]$, failure limit $K\ge1$.\\*
\textbf{Output:} a feasible schedule $S^*$ and upper bound $H$.
\setlength{\topsep}{0pt}
\setlength{\partopsep}{0pt}
\setcounter{satline}{0}
\begin{tabbing}
\hspace{2em}\=\hspace{1em}\=\hspace{1em}\=\hspace{1em}\=\hspace{1em}\=\hspace{1em}\=\kill
\satlineno $S^*\gets\bot$; $H\gets\infty$\\
\satlineno \textbf{while} $S^*=\bot$ \textbf{or} $\operatorname{elapsed}()<T$:\\
\satlineno \>\textbf{if} $S^*=\bot$ \textbf{or} $q=1$ \textbf{or} $\operatorname{rand}()<\rho$:\\
\satlineno \>\>$\{\mathcal J_f\}_{f\in\mathcal F}\gets\operatorname{Assign}(\mathcal J)$\\
\satlineno \>\>$S\gets(\varnothing,\ldots,\varnothing)$; $C_f\gets0$ for all $f\in\mathcal F$; $U\gets\mathcal F$\\
\satlineno \>\textbf{else}:\\
\satlineno \>\>restore $\{\mathcal J_f\}_{f\in\mathcal F}$, $S$, and $\{C_f\}_{f\in\mathcal F}$ from $S^*$\\
\satlineno \>\>select a critical factory $f\in\arg\max_{h\in\mathcal F} C_h$ and a random factory $g\in\mathcal F\setminus\{f\}$\\
\satlineno \>\>move a random job $j\in\mathcal J_f$ to $\mathcal J_g$\\
\satlineno \>\>\textbf{if} $\mathcal J_g\setminus\{j\}\ne\varnothing$ \textbf{and} $\operatorname{rand}()<\sigma$:\\
\satlineno \>\>\>move a random job from $\mathcal J_g\setminus\{j\}$ to $\mathcal J_f$\\
\satlineno \>\>$U\gets\{f,g\}$\\
\satlineno \>$d\gets0$\\
\satlineno \>\textbf{while} $d<K$:\\
\satlineno \>\>select $f\in U$ if $U\ne\varnothing$, \textbf{else} select $f\in\arg\max_{h\in\mathcal F} C_h$\\
\satlineno \>\>$(\widetilde S_f,\widetilde C_f)\gets\operatorname{Construct}(\mathcal J_f)$\\
\satlineno \>\>\textbf{if} $f\in U$ \textbf{or} $\widetilde C_f<C_f$:\\
\satlineno \>\>\>$S_f\gets\widetilde S_f$; $C_f\gets\widetilde C_f$; $d\gets0$; $U\gets U\setminus\{f\}$\\
\satlineno \>\>\textbf{else}:\\
\satlineno \>\>\>$d\gets d+1$\\
\satlineno \>$C_{\max}\gets\max_{h\in\mathcal F} C_h$\\
\satlineno \>\textbf{if} $S^*=\bot$ \textbf{or} $C_{\max}\le H$:\\
\satlineno \>\>$S^*\gets S$; $H\gets C_{\max}$\\
\satlineno \textbf{return} $(S^*,H)$\\[0.5em]
\satlineno \textbf{function} $\operatorname{Assign}(\mathcal J)$:\\
\satlineno \>initialize $\mathcal J_f\gets\varnothing$ and $\lambda_{f,i}\gets0$ for all $f\in\mathcal F,\ i\in\mathcal M$\\
\satlineno \>\textbf{for} $j\in\mathcal J$ in random order:\\
\satlineno \>\>select $f\in\mathcal F$ lexicographically minimizing $\bigl(\max_{i\in\mathcal M}(\lambda_{f,i}+w_{j,i}),\ \sum_{i\in\mathcal M}\lambda_{f,i}\bigr)$ \textnormal{(ties broken randomly)}\\
\satlineno \>\>$\mathcal J_f\gets\mathcal J_f\cup\{j\}$; $\lambda_{f,i}\gets\lambda_{f,i}+w_{j,i}$ for all $i\in\mathcal M$\\
\satlineno \>\textbf{return} $\{\mathcal J_f\}_{f\in\mathcal F}$\\[0.5em]
\satlineno \textbf{function} $\operatorname{Construct}(\mathcal J_f)$:\\
\satlineno \>initialize $S_f\gets\varnothing$, job ready times $R_j\gets0\ (j\in\mathcal J_f)$, and machine ready times $Q_i\gets0\ (i\in\mathcal M)$\\
\satlineno \>draw $\delta\sim\operatorname{Uniform}(0,\Delta)$\\
\satlineno \>\textbf{while} the set $\mathcal E$ of next unscheduled operations of jobs in $\mathcal J_f$ is nonempty:\\
\satlineno \>\>compute $e_{j,k}\gets\max(R_j,Q_{\mu_{j,k}})$ and $c_{j,k}\gets e_{j,k}+p_{j,k}$ for all $O_{j,k}\in\mathcal E$\\
\satlineno \>\>select $O_{j^*,k^*}\in\arg\min_{O_{j,k}\in\mathcal E} c_{j,k}$, and set $i^*\gets\mu_{j^*,k^*}$, $c^*\gets c_{j^*,k^*}$\\
\satlineno \>\>set $\mathcal E_{i^*}\gets\{O_{j,k}\in\mathcal E:\mu_{j,k}=i^*\}$ and $e_{\min}\gets\min_{O_{j,k}\in\mathcal E_{i^*}}e_{j,k}$\\
\satlineno \>\>select $O_{j,k}\in\mathcal E_{i^*}$ with $e_{j,k}\le e_{\min}+\delta(c^*-e_{\min})$ maximizing $\tau_{j,k}$\\
\satlineno \>\>schedule $O_{j,k}$ in $S_f$ at start time $s_{j,k}\gets e_{j,k}$\\
\satlineno \>\>update $R_j\gets e_{j,k}+p_{j,k}$ and $Q_{i^*}\gets R_j$\\
\satlineno \>\textbf{return} $\bigl(S_f,\ \max(\{R_j:j\in\mathcal J_f\}\cup\{0\})\bigr)$
\end{tabbing}
\nobreak\hrule
\endgroup
\addvspace{\intextsep}

Within this framework, $\operatorname{Assign}$ balances machine workloads across factories, while $\operatorname{Construct}$ resolves machine conflicts using earliest completion times and remaining job work within a randomized candidate window. Because operations are scheduled sequentially at times respecting both job and machine availability, precedence and capacity constraints are inherently satisfied, ensuring that every generated makespan is a valid upper bound. To iteratively tighten this bound, the search reassigns jobs out of a critical factory, applies periodic restarts to diversify factory allocations, and accepts equal-makespan solutions to traverse plateaus. Using the parameter settings $T=5$~s, $\rho=0.10$, $\sigma=0.50$, $\Delta=0.50$, and $K=3$, the resulting best makespan $H$ serves as the time horizon for the exact formulations described next.

Complementing the upper bound $H$, all exact approaches considered in this study, namely SAT, CP, and the MILP formulation~\eqref{eq:milp-model}, also exploit the job-length lower bound reported by \citet{huang2026enhanced}, given by the largest total processing time of any job:
\begin{equation}
\mathrm{LB}=\max_{j\in\mathcal J}\sum_{k=1}^{r_j}p_{j,k}.
\label{eq:trivial-lb}
\end{equation}
Since all operations of a job are processed sequentially within a single factory, no feasible schedule has a makespan below $\mathrm{LB}$. Hence, any schedule with $C_{\max}=\mathrm{LB}$ is optimal, and each exact approach terminates as soon as it finds such a schedule.

\FloatBarrier
\subsection{Constraint Programming Model}\label{sec:cp-model}

We adapt the CP formulation of \citet{meng2020mixed} originally developed for the DFJSP to the DJSP. Since machine flexibility is absent, each operation $O_{j,k}$ is preassigned to a dedicated machine $\mu_{j,k}\in\mathcal M$ with an identical processing time $p_{j,k}$ across all factories. 

To model the problem, each operation $O_{j,k}$ is represented by a mandatory interval variable $I_{j,k}$ of fixed size $p_{j,k}$, which captures its actual execution schedule. In addition, for each factory $f\in\mathcal F$, we introduce an optional interval variable $A_{j,k,f}$ of size $p_{j,k}$ to represent the potential execution of $O_{j,k}$ in factory $f$. All present intervals are non-preemptive and take nonnegative integer start times. Let $\operatorname{presenceOf}(\cdot)$ denote the binary presence status of an optional interval and $\operatorname{endOf}(\cdot)$ denote the completion time of an interval. The resulting CP model is formulated as follows:
\begingroup
\interdisplaylinepenalty=10000
\begin{subequations}\label{eq:cp-model}
\begin{alignat}{2}
\min\quad & \max_{j\in\mathcal J}\operatorname{endOf}(I_{j,r_j}),
\label{eq:cp-objective}
\\
\text{s.t.}\quad
& \operatorname{alternative}\bigl(I_{j,k},\{A_{j,k,f}:f\in\mathcal F\}\bigr)
&\qquad& \forall j\in\mathcal J,\ 1\le k\le r_j,
\label{eq:cp-alternative}
\\
& \operatorname{presenceOf}(A_{j,k,f})=\operatorname{presenceOf}(A_{j,1,f})
&\qquad& \forall j\in\mathcal J,\ f\in\mathcal F,\ 2\le k\le r_j,
\label{eq:cp-factory-assignment}
\\
& \operatorname{endBeforeStart}(I_{j,k},I_{j,k+1})
&\qquad& \forall j\in\mathcal J,\ 1\le k<r_j,
\label{eq:cp-precedence}
\\
& \operatorname{noOverlap}\bigl(\{A_{j,k,f}:j\in\mathcal J,\ 1\le k\le r_j,\ \mu_{j,k}=i\}\bigr)
&\qquad& \forall f\in\mathcal F,\ i\in\mathcal M.
\label{eq:cp-machine-capacity}
\end{alignat}
\end{subequations}
\endgroup

The objective function~\eqref{eq:cp-objective} minimizes the global makespan $C_{\max}$, defined as the maximum completion time among the final operations $O_{j,r_j}$ of all jobs. Job-to-factory assignment is governed jointly by the $\operatorname{alternative}$ and presence-equality constraints. Specifically, constraints~\eqref{eq:cp-alternative} ensure that each operation $O_{j,k}$ is executed in exactly one factory by synchronizing the start and end times of the master interval $I_{j,k}$ with its unique present factory interval $A_{j,k,f}$. Constraints~\eqref{eq:cp-factory-assignment} then link the presence status of all operations within job $j$ to that of its first operation $O_{j,1}$ in every factory $f$, guaranteeing that the entire job is processed within a single factory.

Intra-factory scheduling is enforced by the $\operatorname{endBeforeStart}$ constraints~\eqref{eq:cp-precedence} and the $\operatorname{noOverlap}$ constraints~\eqref{eq:cp-machine-capacity}. The former impose the technological routing sequence of each job by requiring operation $O_{j,k}$ to complete before its successor $O_{j,k+1}$ begins on the master intervals. The latter prevent overlapping executions among operations assigned to the same machine $i$ within each factory $f$; since absent intervals are automatically ignored, only operations allocated to factory $f$ compete for its machine capacity.

\subsection{SAT Encoding and Incremental Optimization}\label{sec:sat-approach}

Using the upper bound $H$ obtained in Subsection~\ref{sec:initial-ub} to restrict operation start times to a finite horizon, the proposed SAT encoding introduces Boolean variables to represent the factory assignment of each job and the start time of each operation. These decisions are coupled through constraints that enforce job operation sequences and prevent conflicts on machines shared within the same factory. To find an optimal schedule, the resulting model is solved iteratively to test whether all jobs can finish by a candidate makespan bound $B$, starting from $B=H$ and setting $B$ to one less than the makespan of each returned schedule. All feasibility tests are performed incrementally within a single SAT solver instance so that learned clauses are retained across iterations, until the best recorded makespan reaches $\mathrm{LB}$ in~\eqref{eq:trivial-lb} or unsatisfiability below it certifies optimality.

The proof of correctness for the SAT encoding is given in Appendix~\ref{app:sat-correctness}.

\subsubsection{Start-Time Domains and Boolean Variables}\label{sec:sat-variables}

Before introducing the Boolean variables, we restrict the start time of each operation to reduce the number of time thresholds that must be represented. For each operation $O_{j,k}$, let $E_{j,k}$ and $L_{j,k}$ denote lower and upper bounds on its start time $s_{j,k}$, respectively. These bounds are given by
\begin{equation}
E_{j,k}=\sum_{\ell=1}^{k-1}p_{j,\ell},\qquad
L_{j,k}=H-\sum_{\ell=k}^{r_j}p_{j,\ell}.
\label{eq:sat-domains}
\end{equation}

To capture both temporal and spatial decisions, the SAT encoding introduces Boolean variables for operation start times, factory assignments, and machine precedence. At the temporal level, order variables $x_{j,k,t}$ indicate whether operation $O_{j,k}$ starts at or after time $t$:
\begin{equation}
x_{j,k,t}\ \Longleftrightarrow\ (s_{j,k}\ge t),\qquad
E_{j,k}<t\le L_{j,k},\quad t\in\mathbb Z.
\label{eq:sat-time-variable}
\end{equation}
This encoding yields a cumulative step representation that stays true up to $s_{j,k}$ and turns false thereafter, with values outside the variable window $E_{j,k}<t\le L_{j,k}$ fixed as constants:
\begin{equation}
x_{j,k,t}=\begin{cases}
\mathrm{true},&t\le E_{j,k},\\
\mathrm{false},&t > L_{j,k}.
\end{cases}
\label{eq:sat-time-constants}
\end{equation}

Thus, each operation uses $L_{j,k}-E_{j,k}$ time variables; if $E_{j,k}=L_{j,k}$, its start time is fixed and no time variable is needed.

At the factory level, assignment variables $a_{j,f}$ specify whether job $j$ is allocated to factory $f$, while auxiliary variables $z_{j,j'}$ ($j<j'$) indicate whether two jobs share the same factory and thus compete for its machines. To resolve this competition, we associate each competing operation pair $(u,v)=(O_{j,k},O_{j',k'})\in\mathcal P$ with precedence variables $b_{u,v}$ and $b_{v,u}$. Setting $b_{u,v}$ requires $u$ to finish before $v$ starts, whereas $b_{v,u}$ enforces the opposite order; combined with $z_{j,j'}$, these variables ensure that machine non-overlap is enforced conditionally on factory co-assignment. For brevity in subsequent formulations, $p_u, E_u, L_u$, and $x_{u,t}$ denote the parameters and order variables associated with operation $u$.

\subsubsection{Boolean Clauses for Scheduling Constraints}\label{sec:sat-constraints}

To ensure that any satisfying truth assignment corresponds to a valid schedule completed by the candidate bound $B$, the decision variables are governed by five groups of constraints. These constraints enforce unique factory allocations, maintain the cumulative structure of the start-time variables, preserve intra-job operation sequences, prevent machine conflicts within each factory, and bound the completion time of all jobs.

\paragraph{Job-to-Factory Assignment.}
Each job must be allocated to exactly one factory, where all of its operations are processed. Accordingly, the assignment variables are subject to the following at-least-one and pairwise at-most-one clauses, which guarantee that a single factory is selected for every job:
\begin{equation}
\begin{aligned}
&\bigvee_{f\in\mathcal F}a_{j,f}
&&j\in\mathcal J,
\\
&a_{j,f}\to\neg a_{j,g}
&&j\in\mathcal J,\quad 1\le f<g\le q.
\end{aligned}
\label{eq:sat-factory-assignment}
\end{equation}

\paragraph{Monotonicity of Start-Time Variables.}
Because $x_{j,k,t}$ indicates that operation $O_{j,k}$ starts at or after time $t$, a true value at threshold $t+1$ implies a true value at threshold $t$. This monotonic step structure is enforced via the implication clauses
\begin{equation}
x_{j,k,t+1}\to x_{j,k,t},\qquad
j\in\mathcal J,\quad 1\le k\le r_j,\quad E_{j,k}<t<L_{j,k},
\label{eq:sat-monotonicity}
\end{equation}
which, combined with the boundary constants in~\eqref{eq:sat-time-constants}, ensure that the variable sequence transitions from true to false uniquely after the encoded start time $s_{j,k}$.

\paragraph{Intra-Job Operation Precedence.}
The technological routing of each job requires operation $O_{j,k}$ to complete before its successor $O_{j,k+1}$ can begin; thus, starting $O_{j,k}$ at or after time $t$ forces $O_{j,k+1}$ to start at or after $t+p_{j,k}$. For every pair of consecutive operations, this precedence relation is encoded as
\begin{equation}
x_{j,k,t}\to x_{j,k+1,t+p_{j,k}},\qquad
j\in\mathcal J,\quad 1\le k<r_j,\quad E_{j,k}\le t\le L_{j,k}.
\label{eq:sat-precedence}
\end{equation}
Whenever the shifted threshold $t+p_{j,k}$ falls outside the active window of $O_{j,k+1}$, the boundary conventions in~\eqref{eq:sat-time-constants} apply automatically.

\paragraph{Assignment-Dependent Machine Capacity.}
Within each factory, any machine can process at most one operation at a time, meaning that operations requiring the same machine must be sequenced whenever their jobs are co-assigned, whereas operations in different factories may execute in parallel. To capture this conditional dependency, the co-assignment variable $z_{j,j'}$ is coupled with the factory assignment variables through
\begin{equation}
\begin{aligned}
(a_{j,f}\land a_{j',f})&\to z_{j,j'}
&&1\le j<j'\le n,\quad f\in\mathcal F,
\\
(z_{j,j'}\land a_{j,f})&\to a_{j',f}
&&1\le j<j'\le n,\quad f\in\mathcal F.
\end{aligned}
\label{eq:sat-same-factory}
\end{equation}

For each competing pair $(u,v)=(O_{j,k},O_{j',k'})\in\mathcal P$, an active co-assignment ($z_{j,j'}=\mathrm{true}$) requires at least one relative execution order to be chosen, which in turn propagates the start-time thresholds of the preceding operation to the succeeding one:
\begin{equation}
\begin{aligned}
z_{j,j'}&\to(b_{u,v}\lor b_{v,u})
&&(u,v)=(O_{j,k},O_{j',k'})\in\mathcal P,
\\
(b_{u,v}\land x_{u,t})&\to x_{v,t+p_u}
&&E_u\le t\le L_u,
\\
(b_{v,u}\land x_{v,t})&\to x_{u,t+p_v}
&&E_v\le t\le L_v.
\end{aligned}
\label{eq:sat-machine-capacity}
\end{equation}
Here, selecting $b_{u,v}$ schedules $v$ after the completion of $u$ (and vice versa for $b_{v,u}$), while assigning jobs $j$ and $j'$ to different factories allows both $b_{u,v}$ and $b_{v,u}$ to remain false so that no temporal separation is imposed. Note that operations belonging to the same job are already separated by~\eqref{eq:sat-precedence}, and shifted thresholds outside the active domains are resolved via the boundary constants in~\eqref{eq:sat-time-constants} just as in the precedence constraints.

\paragraph{Global Makespan Bound.}
Finally, testing feasibility for a candidate makespan bound $B$ requires all jobs to complete no later than this value. Because intra-job precedence is already enforced by~\eqref{eq:sat-precedence}, it suffices to bound the completion time of each job's terminal operation $O_{j,r_j}$. The condition $s_{j,r_j}\le B-p_{j,r_j}$ is encoded directly by forbidding $O_{j,r_j}$ from starting at or after $B-p_{j,r_j}+1$:
\begin{equation}
\neg x_{j,r_j,B-p_{j,r_j}+1},\qquad j\in\mathcal J.
\label{eq:sat-makespan}
\end{equation}

\paragraph{Choice of Time Representation.}
Clauses~\eqref{eq:sat-precedence} and~\eqref{eq:sat-machine-capacity} state every temporal constraint over the threshold literals $x_{u,t}$, so that each precedence or machine-order implication requires only one clause per threshold of the preceding operation. A natural alternative is a direct encoding, in which a Boolean variable indicates that an operation starts exactly at a given time and each temporal constraint is stated by excluding every incompatible pair of start times. As detailed in Appendix~\ref{app:direct-encoding}, this alternative requires a number of clauses that grows quadratically rather than linearly with the width of the start-time windows (Propositions~\ref{prop:direct-size} and~\ref{prop:direct-pair}). The threshold literals also strengthen propagation: once the lower bound on the start time of an operation increases, unit propagation on~\eqref{eq:sat-precedence} immediately raises the lower bound of its successor, whereas the pairwise clauses of the direct encoding become unit only after a start time has been fixed, so that the same inference otherwise requires additional search or clause learning. Subsection~\ref{sec:encoding-ablation} quantifies the computational effect of this design choice.

\subsubsection{Factory Symmetry Breaking for Domain Reduction}\label{sec:sat-symmetry}

Since the factories are identical, permuting their indices preserves both machine feasibility and makespan. We break this symmetry, hereafter referred to as factory symmetry breaking (SB), without introducing additional clauses by restricting each job $j$ to factories $1,\ldots,d_j$, where $d_j=\min(j,q)$. Specifically, job~1 is fixed to factory~1, job~2 is restricted to factories~1 and~2 (when $q\ge 2$), and jobs with $j\ge q$ may use any factory. Before emitting the clauses, the encoder substitutes the following constants:
\begin{equation}
a_{1,1}=\mathrm{true},\qquad
a_{j,f}=\mathrm{false}\quad (j\in\mathcal J,\ d_j<f\le q).
\label{eq:sat-factory-symmetry}
\end{equation}

\begin{figure}[pos=htbp]
\centering
\begin{tikzpicture}[x=0.95cm,y=-0.52cm,font=\small]
\begin{scope}[shift={(0,0)}]
  \node[font=\small\bfseries] at (2,-0.8) {Original $(3,3,1,2)$};
  \foreach \f in {1,...,3} \node at (\f,0) {$F_{\f}$};
  \foreach \j in {1,...,4}{
    \node[anchor=east] at (0.45,\j) {$J_{\j}$};
    \foreach \f in {1,...,3}{
      \ifnum\f>\j
        \node[gray!80] at (\f,\j) {$\times$};
      \else
        \draw[black!70] (\f,\j) circle (2.4pt);
      \fi
    }
  }
  \foreach \j/\f in {1/3,2/3,3/1,4/2}{
    \fill[red!75!black] (\f,\j) circle (2.2pt);
  }
\end{scope}

\draw[->,thick,black!70] (3.7,2.5) -- node[above,font=\scriptsize,align=center] {relabel\\$(F_3,F_1,F_2)\mapsto(F_1,F_2,F_3)$} (5.8,2.5);

\begin{scope}[shift={(6.2,0)}]
  \node[font=\small\bfseries] at (2,-0.8) {Relabeled $(1,1,2,3)$};
  \foreach \f in {1,...,3} \node at (\f,0) {$F_{\f}$};
  \foreach \j in {1,...,4}{
    \node[anchor=east] at (0.45,\j) {$J_{\j}$};
    \foreach \f in {1,...,3}{
      \ifnum\f>\j
        \node[gray!80] at (\f,\j) {$\times$};
      \else
        \draw[black!70] (\f,\j) circle (2.4pt);
      \fi
    }
  }
  \foreach \j/\f in {1/1,2/1,3/2,4/3}{
    \fill[blue!75!black] (\f,\j) circle (2.4pt);
  }
\end{scope}
\end{tikzpicture}
\caption{Symmetry-breaking relabeling from $(3,3,1,2)$ to $(1,1,2,3)$ under~\eqref{eq:sat-factory-symmetry}.}
\label{fig:sat-factory-domains}
\end{figure}
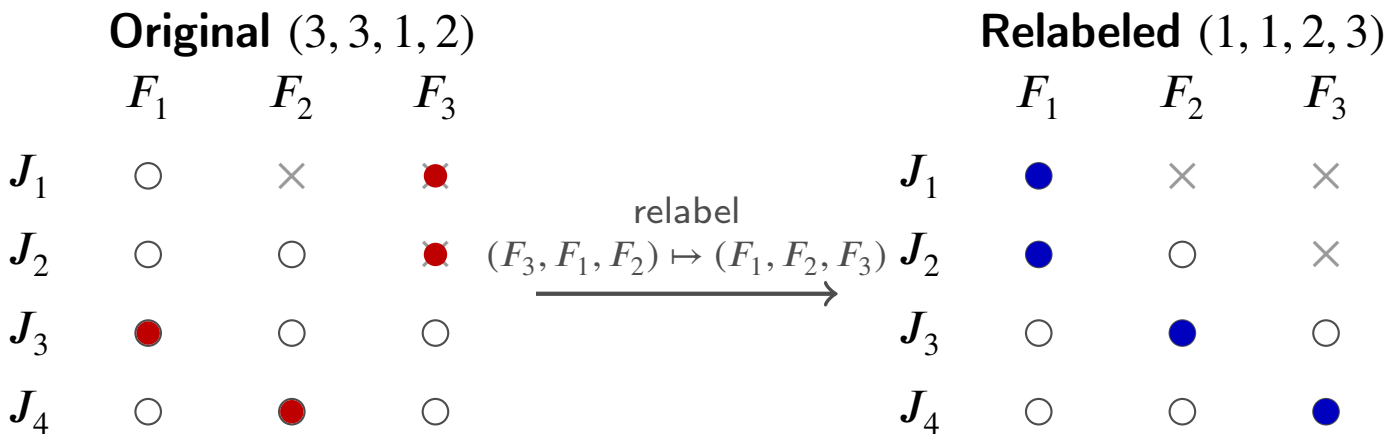

Figure~\ref{fig:sat-factory-domains} illustrates this domain reduction for $n=4$ jobs and $q=3$ identical factories. Consider a schedule that assigns jobs~$J_1$ and~$J_2$ to~$F_3$, $J_3$ to~$F_1$, and $J_4$ to~$F_2$, corresponding to the assignment vector $(3,3,1,2)$. This vector violates~\eqref{eq:sat-factory-symmetry} because $J_1$ and $J_2$ are placed in forbidden cells ($\times$). Relabeling the factories via the permutation $(F_3,F_1,F_2)\mapsto(F_1,F_2,F_3)$ yields the symmetric assignment $(1,1,2,3)$, which preserves all operation start times and makespan while lying entirely within the allowed domain.

\subsubsection{Incremental Search for Makespan Minimization}\label{sec:sat-search}

Makespan minimization is performed through successive feasibility tests on a single persistent SAT solver instance $\mathsf{solver}$, as summarized in Algorithm~\ref{alg:sat-search}. Each call to $\operatorname{Solve}(\mathsf{solver})$ returns a status $r\in\{\mathrm{SAT},\mathrm{UNSAT}\}$ and, when satisfiable, a decoded schedule $S$ with makespan $C_{\max}$. The search begins at $B=H$ and tests whether all jobs can complete within this candidate bound. Whenever the formula is satisfiable, the returned schedule is recorded as $(S^*,C_{\max}^*)$. If $C_{\max}^*$ equals the lower bound $\mathrm{LB}$ in~\eqref{eq:trivial-lb}, the procedure stops immediately; otherwise, the next bound is tightened to $B\gets C_{\max}^*-1$ by adding the corresponding completion-time clauses~\eqref{eq:sat-makespan} to $\mathsf{solver}$. The procedure also terminates as soon as a candidate bound renders the formula unsatisfiable.

\begin{figure}[pos=htbp]
\centering
\begin{minipage}{\linewidth}
\hrule\smallskip
\refstepcounter{satprocedure}\textbf{Algorithm \thesatprocedure: Incremental Makespan Minimization}\label{alg:sat-search}
\smallskip\hrule\smallskip
\small
\textbf{Input:} problem instance, feasible horizon $H$, lower bound $\mathrm{LB}$ from~\eqref{eq:trivial-lb}.\\
\textbf{Output:} an optimal schedule $S^*$ and its makespan $C_{\max}^*$.
\begingroup
\setlength{\topsep}{0pt}
\setlength{\partopsep}{0pt}
\setcounter{satline}{0}
\begin{tabbing}
\hspace{2em}\=\hspace{1em}\=\hspace{1em}\=\hspace{1em}\=\hspace{1em}\=\kill
\satlineno initialize $\mathsf{solver}$ with base clauses~\eqref{eq:sat-factory-assignment}--\eqref{eq:sat-machine-capacity} under horizon $H$\\
\satlineno $B\gets H$; $S^*\gets\bot$; $C_{\max}^*\gets\infty$\\
\satlineno \textbf{while true}:\\
\satlineno \>add the bound clauses~\eqref{eq:sat-makespan} for $B$ to $\mathsf{solver}$\\
\satlineno \>$(r,S,C_{\max})\gets\operatorname{Solve}(\mathsf{solver})$\\
\satlineno \>\textbf{if} $r=\mathrm{SAT}$:\\
\satlineno \>\>$S^*\gets S$; $C_{\max}^*\gets C_{\max}$\\
\satlineno \>\>\textbf{if} $C_{\max}^*=\mathrm{LB}$: \textbf{return} $(S^*,C_{\max}^*)$\\
\satlineno \>\>$B\gets C_{\max}^*-1$\\
\satlineno \>\textbf{else}:\\
\satlineno \>\>\textbf{return} $(S^*,C_{\max}^*)$
\end{tabbing}
\endgroup
\hrule
\end{minipage}
\end{figure}

Because the base clauses~\eqref{eq:sat-factory-assignment}--\eqref{eq:sat-machine-capacity} and variable domains~\eqref{eq:sat-domains} depend only on the fixed horizon $H$, tightening the bound to $B'<B$ merely augments the existing formula with new unit clauses~\eqref{eq:sat-makespan}. Consequently, all conflict clauses learned under larger bounds remain logically valid under $B'$ and can be safely reused across iterations. Moreover, since $H$ is the makespan of a known feasible schedule, the initial check at $B=H$ is guaranteed to be satisfiable, and each subsequent satisfiable call strictly decreases the nonnegative integer bound $B$. Algorithm~\ref{alg:sat-search} therefore terminates in finitely many calls. If it stops because the recorded makespan reaches $\mathrm{LB}$, this makespan is optimal because no feasible schedule has a smaller makespan. Otherwise, it stops at an unsatisfiable call with $B=C_{\max}^*-1$, and Theorem~\ref{thm:sat-correctness} shows that no schedule with $C_{\max}<C_{\max}^*$ exists. In both cases, the returned schedule $(S^*,C_{\max}^*)$ is optimal.

\subsubsection{Theoretical Analysis of Encoding Size}\label{sec:sat-complexity}

To characterize the theoretical size of the proposed formulation, we analyze its complexity in terms of Boolean variables, clauses, and literal occurrences. Let $R=\sum_{j\in\mathcal J}r_j$ denote the total number of operations and $P=|\mathcal P|$ the number of competing operation pairs. The overall encoding size with respect to the planning horizon $H$ is bounded as follows.

\begin{theorem}[Size of the SAT Encoding]\label{thm:sat-complexity}
For a feasible horizon $H$, let $d=\min(n,q)$. The SAT encoding with~\eqref{eq:sat-factory-symmetry} uses $O(RH+nd+n^2+P)$ Boolean variables. Its clause count and its total number of literal occurrences are both $O((R+P)H+nd^2+n^2d)$.
\end{theorem}

\begin{pf}
By~\eqref{eq:sat-domains}, each operation of job $j$ has $L_{j,k}-E_{j,k}=H-\sum_{\ell=1}^{r_j}p_{j,\ell}\le H$ time variables, giving at most $RH$ variables in total. After the substitutions in~\eqref{eq:sat-factory-symmetry}, job~1 needs no assignment variable and each job $j\ge 2$ uses $d_j$ such variables. Their total is $\sum_{j=2}^{n}d_j\le nd$. Adding $\binom n2$ co-assignment variables and $2P$ machine-precedence variables gives the stated variable bound.

The constants in~\eqref{eq:sat-factory-symmetry} require no additional clauses. After constant substitution, the exactly-one constraints~\eqref{eq:sat-factory-assignment} contribute $\sum_{j=2}^{n}(1+\binom{d_j}{2})=O(nd^2)$ clauses. For each pair $j<j'$, both implications in~\eqref{eq:sat-same-factory} hold trivially for $f>d_j$, since their antecedents contain $a_{j,f}$. The remaining factories contribute two clauses each, giving $2\sum_{j=1}^{n-1}(n-j)d_j=O(n^2d)$ co-assignment clauses.

Monotonicity and job precedence~\eqref{eq:sat-monotonicity}--\eqref{eq:sat-precedence} contribute $O(RH)$ clauses. For each competing pair,~\eqref{eq:sat-machine-capacity} contributes one order-selection clause and at most $2(H+1)$ temporal implication clauses, totaling $O(PH)$ clauses. Each tested bound in~\eqref{eq:sat-makespan} adds at most $n$ unit clauses, or $O(nH)$ over the decreasing sequence of integer bounds. Since $n\le R$, the stated clause bound also covers the accumulated encoding. Only the factory at-least-one clauses can exceed three literals, and their combined length is $\sum_{j=2}^{n}d_j$, so literal occurrences satisfy the same bound.
\qed
\end{pf}

\section{Computational Experiments}\label{sec:computational-experiments}
\subsection{Benchmark Instances and Experiment Setup}
To evaluate the performance of SAT and CP, we benchmark on test instances derived from the \textit{Taillard} dataset \citep{taillard1993benchmarks}, a standard testbed widely employed in prior research on the DJSP. In particular, we adopt 210 instances from the first 70 problems (\textit{tai01}--\textit{tai70}) of the benchmark, which are organized into seven groups of ten with problem sizes ($n \times m$) of $15\times15$, $20\times15$, $20\times20$, $30\times15$, $30\times20$, $50\times15$, and $50\times20$. For these benchmarks, each job visits every machine exactly once, so $r_j=m$ for all jobs. For each instance, we retained the original machine routes and processing times while considering two, three, and four identical factories, each equipped with the full set of machines. We restricted our evaluation to \textit{tai01}--\textit{tai70} for two main reasons. First, one of the baseline studies reports results exclusively for this subset across all three factory configurations, so this restriction ensures a consistent and complete comparison across all methods. Second, the remaining ten instances (\textit{tai71}--\textit{tai80}) are substantially larger and more computationally demanding, posing severe challenges for exact solution methods due to memory limitations in our experimental environment.

All experiments for SAT and CP were executed on a Google Cloud Compute Engine \texttt{c4-highmem-8} instance equipped with 8~vCPUs and 60~GB of RAM running Ubuntu~22.04.5. We employed CaDiCaL~1.9.5 \citep{biere2024cadical} as the SAT solver and the CP Optimizer engine from IBM ILOG CPLEX Optimization Studio~22.2.0 \citep{ibm2026cplex} for the CP model. CaDiCaL ran on a single thread, while CP Optimizer used its default thread count. We ran CaDiCaL and CP Optimizer once per instance with their default settings. In the same computational environment, we also re-evaluated the existing MILP formulation of \citet{naderi2015improved}, given in~\eqref{eq:milp-model}, using both IBM ILOG CPLEX Optimizer and Gurobi Optimizer~13.0.2 \citep{gurobi2026optimizer} under their default settings. For each instance, we precomputed a common initial upper bound $H$ using the heuristic in Subsection~\ref{sec:initial-ub}. This precomputation was performed once per instance and is not included in the reported runtimes or in the time limit. SAT used $H$ to fix the time horizon and the operation start-time domains. For CP, we added the constraint $\max_{j\in\mathcal J}\operatorname{endOf}(I_{j,r_j})\le H$ to the adapted CP model in Subsection~\ref{sec:cp-model}. For MILP, we passed $H$ directly to each solver as an upper bound on the objective. All three approaches also stopped as soon as they found a schedule whose makespan equals $\mathrm{LB}$ in~\eqref{eq:trivial-lb}. Across all three approaches (SAT, CP, and MILP), we set a uniform time limit of 3000~s per DJSP instance, which encompassed input parsing, model or encoding construction, and the search for a schedule and the certification of its optimality. This limit corresponds to the cumulative wall-clock budget behind the EGM results, which are the best of ten independent runs of at most 5~min each \citep{huang2026enhanced}, whereas IGJI and HGTSA stop after a fixed number of iterations rather than a time limit \citep{huang2024iterated,xie2024hybrid}.

To assess the contribution of the order encoding, we additionally evaluated an ablated SAT configuration, referred to as SAT-direct, which represents operation start times with the direct encoding described in Appendix~\ref{app:direct-encoding}. SAT-direct shares every other component with SAT with SB, namely the initial upper bound $H$, the start-time domains~\eqref{eq:sat-domains}, the factory assignment, co-assignment, and machine-order variables with their clauses, the factory symmetry breaking~\eqref{eq:sat-factory-symmetry}, and the incremental search of Algorithm~\ref{alg:sat-search} with termination at $\mathrm{LB}$. It also uses the same solver, hardware, and time limit. The two configurations therefore differ only in how start times and the temporal constraints that depend on them are encoded. A run that exhausted the available memory before reaching the time limit was recorded as MEMOUT and returned no schedule.

For the baseline comparison, we consider four recent metaheuristics for the DJSP, namely EGM \citep{huang2026enhanced}, IGJI \citep{huang2024iterated}, HGTSA \citep{xie2024hybrid}, and MDGMBMA \citep{wang2024multidisjunctive}. These methods, all published since 2024, report instance-level makespans for \textit{tai01}--\textit{tai70} with two, three, and four factories and collectively provide the best published results on this benchmark. 
Reproducing their experiments is infeasible because complete source code and detailed execution instructions are not available for all methods. Therefore, following common practice in the DJSP literature \citep[e.g.,][]{huang2026enhanced, xie2024hybrid}, we take the best reported makespans directly from the original publications to compare against the solution quality achieved by the authors' implementations and parameter settings. This avoids potentially understating the original methods through independent re-implementations. Since the published results are the best of ten independent runs conducted on different hardware and software environments, we restrict the comparison to solution quality and report the runtimes of SAT and CP separately for reference.

\subsection{Evaluation Metrics}\label{sec:metrics}
To evaluate the performance of the compared methods, we assess three primary aspects: computational efficiency, solution quality, and optimality certification. 
Computational efficiency is directly measured by the overall runtime (in seconds), which for SAT and CP includes all execution stages detailed in the experimental setup. 

The remaining aspects are quantified using several makespan-based summary metrics. Let $I$ denote the set of evaluated DJSP instances and $I_a\subseteq I$ the subset for which method $a$ returns a feasible schedule. Let $C_{\max,i}^{a}$ denote its makespan and $C_{\max,i}^{\mathrm{best}} = \min_{a'\in\mathcal A} C_{\max,i}^{a'}$ the best available makespan across the full set $\mathcal A$ of methods and configurations: SAT without and with SB, CP, MILP with CPLEX and Gurobi, and the four heuristic baselines. The minimum is taken over the available makespans for each instance, and this common reference is used for average deviations in both comparisons. SAT-direct is used only in the encoding ablation of Subsection~\ref{sec:encoding-ablation} and is not included in $\mathcal A$. We report the following metrics:
\begin{itemize}
    \item \textit{\#Solved}: The number of instances for which a method finds a feasible solution, whether or not its optimality is certified. For the heuristic baselines, this is the number of instances with a published makespan.
    \item \textit{\#Optimal}: The number of instances with global optimality certification. For SAT, CP, and each MILP solver, we count an instance if the solver certifies optimality within the prescribed time limit, either by proving that no better schedule exists or by finding a schedule whose makespan equals $\mathrm{LB}$ in~\eqref{eq:trivial-lb}. For each heuristic, we count an instance if its reported makespan equals $\mathrm{LB}$, as reported by \citet{huang2026enhanced} for that instance.
    \item \textit{\#Best}: The number of instances on which a method attains the lowest makespan among the methods included in the corresponding comparison. Each method attaining a tied best value receives credit.
    \item \textit{\#New}: The number of instances on which a given SAT, CP, or MILP configuration achieves a makespan strictly lower than the best makespan across the four heuristic baselines, namely EGM \citep{huang2026enhanced}, IGJI \citep{huang2024iterated}, HGTSA \citep{xie2024hybrid}, and MDGMBMA \citep{wang2024multidisjunctive}. For each configuration, this count considers only the instances for which it returned a feasible schedule.
    \item \textit{Avg. Dev. (\%)}: The average percentage deviation from the best available makespan, reported only for methods that return a feasible schedule within the time limit for every instance in the evaluated set:
    \begin{equation}
    \operatorname{Avg.\ Dev.}_{a}(I) = \frac{1}{|I_a|}\sum_{i\in I_a} \frac{C_{\max,i}^{a}-C_{\max,i}^{\mathrm{best}}}{C_{\max,i}^{\mathrm{best}}}\times100\%.
    \label{eq:avg-deviation}
    \end{equation}
\end{itemize}

\subsection{Empirical Results and Discussion}

The following subsections summarize the aggregate performance across the 210 benchmark instances. Instance-level makespans and percentage deviations for the SAT, CP, and MILP configurations are provided in Appendix~\ref{app:makespans}, and their runtimes and solution statuses in Appendix~\ref{app:runtimes}, while the instance-level results of SAT-direct, which serves only for the ablation in Subsection~\ref{sec:encoding-ablation}, are omitted for brevity.

\subsubsection{Effect of the Time Representation on SAT}\label{sec:encoding-ablation}

Table~\ref{tab:encoding-ablation} compares SAT with SB, which uses the order encoding, with SAT-direct, which differs only in the representation of start times as described in Appendix~\ref{app:direct-encoding}. Replacing the order encoding with the direct encoding reduces the number of certified optimal solutions from 135 to 28, and SAT-direct returns a feasible schedule on only 30 of the 210 instances. The remaining runs either exhausted the available memory, which occurred on 144 instances and is counted by \#MEMOUT in Table~\ref{tab:encoding-ablation}, or reached the time limit without finding any schedule. At $q=2$, SAT-direct finds no schedule at all. Its encoding could be constructed only for the ten $15\times15$ instances, and even on these the solver did not find a first satisfying assignment within the time limit, although the horizon $H$ is the makespan of a known feasible schedule. At $q=3$ and $q=4$, SAT-direct solves only instances with at most 20 jobs. Instance-level statuses, runtimes, and encoding sizes of both configurations are provided in the accompanying repository.

\begin{table}[pos=htbp]
\caption{Comparison of the order and direct encodings of start times for SAT with SB.}
\label{tab:encoding-ablation}
\centering
\small
\setlength{\tabcolsep}{4pt}
\begin{tabular}{@{}crrrrrrrrrr@{}}
\toprule
 & \multicolumn{2}{c}{\#Optimal} & \multicolumn{2}{c}{\#Solved} & \multicolumn{2}{c}{\#MEMOUT} & \multicolumn{2}{c}{\shortstack{Median variables\\($\times10^3$)}} & \multicolumn{2}{c}{\shortstack{Median clauses\\($\times10^6$)}} \\
\cmidrule(lr){2-3}\cmidrule(lr){4-5}\cmidrule(lr){6-7}\cmidrule(lr){8-9}\cmidrule(lr){10-11}
Factories & Order & Direct & Order & Direct & Order & Direct & Order & Direct & Order & Direct \\
\midrule
2   & 30  & 0  & 70  & 0  & 0 & 60  & 253.7 & 494.4 & 4.07 & 2108.4 \\
3   & 50  & 10 & 70  & 10 & 0 & 44  & 161.7 & 310.3 & 1.77 & 812.1 \\
4   & 55  & 18 & 70  & 20 & 0 & 40  & 119.8 & 226.7 & 1.04 & 418.9 \\
\midrule
All & 135 & 28 & 210 & 30 & 0 & 144 & 157.5 & 301.0 & 1.35 & 630.1 \\
\bottomrule
\end{tabular}
\end{table}

The encoding sizes explain most of this gap. For SAT-direct runs that exhausted the available memory, Table~\ref{tab:encoding-ablation} reports the numbers of variables and clauses computed from the encoding before constructing the formula; on the 66 runs whose direct encoding was constructed, these numbers agree with the constructed formulas to within 0.2\% for variables and 0.001\% for clauses. Across all 210 instances, the direct encoding contains a median of 467 times as many clauses as the order encoding, with ratios between 233 and 785, and its largest formula reaches 26.2 billion clauses. In line with Propositions~\ref{prop:direct-size} and~\ref{prop:direct-pair}, the size of the direct encoding is governed by the width of the start-time windows: as the tighter horizons at larger $q$ narrow these windows, its median size decreases from 2108.4 million clauses at $q=2$ to 418.9 million at $q=4$, which is also where SAT-direct begins to certify optimality. The number of variables, in contrast, only roughly doubles, with medians of 301.0 thousand for SAT-direct and 157.5 thousand for SAT with SB.

Encoding size is not the only factor. On the 28 instances for which both configurations certify optimality, SAT with SB needs a median runtime of 0.07~s and at most 0.17~s, whereas SAT-direct needs a median of 1190.1~s and at least 156.8~s, a median slowdown by a factor of about $1.2\times10^4$. Almost all of this time is spent before the first satisfying assignment is found at $B=H$, and 26 of the 28 certifications are obtained by reaching $\mathrm{LB}$ rather than by proving unsatisfiability. Although these formulas are large, they take at most 35~s to construct, so the remaining time reflects the difficulty of the search itself. This is consistent with the weaker propagation of the direct encoding discussed in Subsection~\ref{sec:sat-constraints}, under which bounds on start times are not passed on to subsequent operations until start times are fixed. Overall, the comparison confirms that stating the temporal constraints over threshold literals is essential to the performance of the proposed SAT approach.

\subsubsection{Effect of Factory Symmetry Breaking on SAT}\label{sec:sat-sb-results}

Table~\ref{tab:sat-sb-results} evaluates the computational impact of the factory-domain restrictions defined in~\eqref{eq:sat-factory-symmetry} by comparing the SAT encoding with and without SB across all 210 benchmark instances. Among the 134 instances where both configurations certified optimality within the time limit, incorporating SB achieved an overall median speedup ratio of 1.76. This runtime reduction is greater for two and three factories, yielding median speedup ratios of 1.91 and 1.81, respectively, and remains substantial at 1.52 for four factories. In terms of optimality certification, the two configurations exhibited nearly identical coverage, certifying optimality on 135 instances with SB and 136 without it. Three instances account for this difference. On \textit{tai39} with three factories, SAT with SB certified a makespan of 953 as optimal in 2560.50~s. The run without SB reached the time limit with a makespan of 958. With four factories, SAT without SB certified optimality on \textit{tai60} in 2716.19~s and on \textit{tai66} in 2217.84~s. The runs with SB ended four and two time units above the optimum, respectively.

\begin{table}[pos=htbp]
\caption{SAT results with and without factory symmetry breaking.}
\label{tab:sat-sb-results}
\centering
\small
\setlength{\tabcolsep}{5pt}
\begin{tabular}{@{}crrrrrr@{}}
\toprule
 & \multicolumn{2}{c}{Optimality certification}
 & \multicolumn{1}{c}{\shortstack{Runtime when both\\certify optimality}}
 & \multicolumn{3}{c}{\shortstack{Makespan when neither\\certifies optimality}} \\
\cmidrule(lr){2-3}\cmidrule(lr){4-4}\cmidrule(lr){5-7}
Factories & Without SB & With SB & Median speedup & Lower & Equal & Higher \\
\midrule
2   & 30  & 30  & 1.91 & 26 & 3 & 11 \\
3   & 49  & 50  & 1.81 & 7  & 0 & 13 \\
4   & 57  & 55  & 1.52 & 3  & 1 & 9  \\
\midrule
All & 136 & 135 & 1.76 & 36 & 4 & 33 \\
\bottomrule
\end{tabular}
\par\smallskip
\begin{minipage}{\linewidth}
\footnotesize\raggedright
Median speedup is the median of the per-instance runtime ratios (without SB divided by with SB).
Lower, equal, and higher count instances by comparing the makespan with SB to the makespan without SB.
\end{minipage}
\end{table}

For the 73 harder instances on which both runs terminated with feasible schedules but without certifying optimality, the effect of SB on the final makespan varied across the benchmark groups. At $q=2$, the symmetry-broken encoding attained a lower makespan on 26 instances and a higher makespan on 11. Most of this difference came from the 30-job instances, for which SB lowered the makespan in 16 cases and raised it in 3, while the corresponding counts for the 50-job instances were 10 and 8. At $q=3$ and $q=4$, all of these instances belong to the 50-job group (\textit{tai51}--\textit{tai70}), and SAT without SB attained the lower makespan more often, on 13 versus 7 instances and on 9 versus 3 instances, respectively. In all three settings, SB removes some equivalent factory assignments and simplifies the co-assignment clauses in~\eqref{eq:sat-same-factory}. This can change how factory assignments propagate to machine-order constraints and which variables the solver branches on. The solver may therefore explore the smaller search space in a different order, finding a better schedule sooner on some instances and reaching the time limit with a higher makespan on others.

\subsubsection{Exact Optimization Performance of SAT, CP, and MILP}\label{sec:sat-cp-results}

\begin{table}[pos=htbp]
\caption{Optimality certification and makespan quality of the exact methods.}
\label{tab:exact-performance}
\centering
\small
\begin{tabular}{@{}lrrrrrr@{}}
\toprule
 & & & \multicolumn{4}{c}{Optimality certification} \\
\cmidrule(lr){4-7}
Method & \#Solved & \#Best & $q=2$ & $q=3$ & $q=4$ & Total \\
\midrule
SAT without SB & \textbf{210} & 149 & \textbf{30} & 49 & \textbf{57} & \textbf{136} \\
SAT with SB & \textbf{210} & 148 & \textbf{30} & \textbf{50} & 55 & 135 \\
CP & \textbf{210} & \textbf{165} & \textbf{30} & 34 & 54 & 118 \\
MILP--CPLEX & 161 & 116 & 29 & 35 & 49 & 113 \\
MILP--Gurobi & 164 & 113 & 28 & 33 & 50 & 111 \\
\bottomrule
\end{tabular}
\end{table}
\begin{figure}[pos=htbp]
\centering
\begin{tikzpicture}[font=\sffamily\fontsize{9}{10}\selectfont]
\begin{groupplot}[group style={group size=2 by 2,horizontal sep=13mm,vertical sep=18mm},
width=0.49\linewidth,height=58mm,
xmode=log,xmin=0.01,xmax=3000,ymin=0,ymax=70,
xtick={0.01,1,100,3000},xticklabels={0.01,1,100,3000},
ytick={0,10,20,30,40,50,60,70},
xlabel={Total runtime (s)},
axis x line*=bottom,axis y line*=left,
ymajorgrids=true,grid style={gray!20},
tick label style={font=\sffamily\fontsize{8}{9}\selectfont},
legend columns=3,legend style={draw=none,column sep=3mm},
title style={font=\fontsize{10}{11}\selectfont}]
\nextgroupplot[title={$q=2$},ylabel={Instances with optimality certification},legend to name=exact-performance-legend]
\addplot[blue!65!black,dashed,line width=0.85pt,no marks] coordinates {(0.01,0) (0.517,0) (0.517,1) (0.918,1) (0.918,2) (0.918,2) (0.918,3) (1.003,3) (1.003,4) (1.039,4) (1.039,5) (1.171,5) (1.171,6) (1.171,6) (1.171,7) (1.772,7) (1.772,8) (2.076,8) (2.076,9) (2.126,9) (2.126,10) (9.48,10) (9.48,11) (10.472,11) (10.472,12) (12.196,12) (12.196,13) (13.832,13) (13.832,14) (14.581,14) (14.581,15) (19.012,15) (19.012,16) (20.321,16) (20.321,17) (21.036,17) (21.036,18) (22.97,18) (22.97,19) (23.549,19) (23.549,20) (25.377,20) (25.377,21) (30.713,21) (30.713,22) (32.608,22) (32.608,23) (33.252,23) (33.252,24) (34.029,24) (34.029,25) (40.489,25) (40.489,26) (41.001,26) (41.001,27) (42.836,27) (42.836,28) (43.312,28) (43.312,29) (53.621,29) (53.621,30) (3000,30)};
\addlegendentry{SAT without SB}
\addplot[blue!65!black,solid,line width=0.85pt,no marks] coordinates {(0.01,0) (0.417,0) (0.417,1) (0.517,1) (0.517,2) (0.567,2) (0.567,3) (0.567,3) (0.567,4) (0.667,4) (0.667,5) (0.717,5) (0.717,6) (0.767,6) (0.767,7) (0.868,7) (0.868,8) (1.002,8) (1.002,9) (1.171,9) (1.171,10) (2.329,10) (2.329,11) (4.246,11) (4.246,12) (4.289,12) (4.289,13) (4.947,13) (4.947,14) (8.702,14) (8.702,15) (9.272,15) (9.272,16) (9.319,16) (9.319,17) (10.539,17) (10.539,18) (11.423,18) (11.423,19) (12.176,19) (12.176,20) (13.457,20) (13.457,21) (13.897,21) (13.897,22) (14.807,22) (14.807,23) (15.095,23) (15.095,24) (16.191,24) (16.191,25) (16.791,25) (16.791,26) (20.206,26) (20.206,27) (27.589,27) (27.589,28) (31.524,28) (31.524,29) (46.116,29) (46.116,30) (3000,30)};
\addlegendentry{SAT with SB}
\addplot[orange!85!black,solid,line width=0.85pt,no marks] coordinates {(0.01,0) (1.68,0) (1.68,1) (1.683,1) (1.683,2) (1.719,2) (1.719,3) (1.765,3) (1.765,4) (1.984,4) (1.984,5) (2.02,5) (2.02,6) (2.253,6) (2.253,7) (2.315,7) (2.315,8) (2.832,8) (2.832,9) (3.29,9) (3.29,10) (4.551,10) (4.551,11) (8.331,11) (8.331,12) (11.674,12) (11.674,13) (13.41,13) (13.41,14) (18.323,14) (18.323,15) (20.967,15) (20.967,16) (22.017,16) (22.017,17) (32.838,17) (32.838,18) (34.961,18) (34.961,19) (39,19) (39,20) (41.635,20) (41.635,21) (43.519,21) (43.519,22) (52.028,22) (52.028,23) (63.32,23) (63.32,24) (66.398,24) (66.398,25) (79.596,25) (79.596,26) (89.144,26) (89.144,27) (95.534,27) (95.534,28) (99.235,28) (99.235,29) (113.745,29) (113.745,30) (3000,30)};
\addlegendentry{CP}
\addplot[teal!80!black,dashdotted,line width=0.85pt,no marks] coordinates {(0.01,0) (4.589,0) (4.589,1) (5.075,1) (5.075,2) (5.12,2) (5.12,3) (5.631,3) (5.631,4) (6.601,4) (6.601,5) (6.696,5) (6.696,6) (7.169,6) (7.169,7) (12.128,7) (12.128,8) (12.142,8) (12.142,9) (21.664,9) (21.664,10) (40.498,10) (40.498,11) (88.356,11) (88.356,12) (138.763,12) (138.763,13) (149.321,13) (149.321,14) (167.194,14) (167.194,15) (167.785,15) (167.785,16) (183.833,16) (183.833,17) (204.332,17) (204.332,18) (204.958,18) (204.958,19) (228.344,19) (228.344,20) (241.106,20) (241.106,21) (282.421,21) (282.421,22) (318.421,22) (318.421,23) (364.079,23) (364.079,24) (372.871,24) (372.871,25) (416.672,25) (416.672,26) (781.755,26) (781.755,27) (1317.025,27) (1317.025,28) (2217.539,28) (2217.539,29) (3000,29)};
\addlegendentry{MILP--CPLEX}
\addplot[violet,densely dotted,line width=0.85pt,no marks] coordinates {(0.01,0) (5.8,0) (5.8,1) (7.53,1) (7.53,2) (8.004,2) (8.004,3) (8.538,3) (8.538,4) (8.821,4) (8.821,5) (10.022,5) (10.022,6) (11.41,6) (11.41,7) (11.551,7) (11.551,8) (13.224,8) (13.224,9) (30.118,9) (30.118,10) (46.844,10) (46.844,11) (49.324,11) (49.324,12) (56.984,12) (56.984,13) (71.461,13) (71.461,14) (94.076,14) (94.076,15) (124.367,15) (124.367,16) (162.601,16) (162.601,17) (163.578,17) (163.578,18) (218.829,18) (218.829,19) (281.895,19) (281.895,20) (308.633,20) (308.633,21) (492.853,21) (492.853,22) (496.468,22) (496.468,23) (587.891,23) (587.891,24) (719.153,24) (719.153,25) (1195.173,25) (1195.173,26) (2386.627,26) (2386.627,27) (2451,27) (2451,28) (3000,28)};
\addlegendentry{MILP--Gurobi}
\nextgroupplot[title={$q=3$}]
\addplot[blue!65!black,dashed,line width=0.85pt,no marks] coordinates {(0.01,0) (0.116,0) (0.116,1) (0.116,1) (0.116,2) (0.116,2) (0.116,3) (0.116,3) (0.116,4) (0.116,4) (0.116,5) (0.116,5) (0.116,6) (0.116,6) (0.116,7) (0.216,7) (0.216,8) (0.267,8) (0.267,9) (0.268,9) (0.268,10) (0.317,10) (0.317,11) (0.318,11) (0.318,12) (0.67,12) (0.67,13) (0.719,13) (0.719,14) (0.97,14) (0.97,15) (0.971,15) (0.971,16) (1.223,16) (1.223,17) (1.273,17) (1.273,18) (1.474,18) (1.474,19) (1.476,19) (1.476,20) (1.53,20) (1.53,21) (1.573,21) (1.573,22) (1.624,22) (1.624,23) (1.724,23) (1.724,24) (1.727,24) (1.727,25) (1.827,25) (1.827,26) (1.877,26) (1.877,27) (1.927,27) (1.927,28) (2.131,28) (2.131,29) (2.581,29) (2.581,30) (6.601,30) (6.601,31) (54.007,31) (54.007,32) (88.185,32) (88.185,33) (100.591,33) (100.591,34) (101.666,34) (101.666,35) (109.483,35) (109.483,36) (119.442,36) (119.442,37) (147.047,37) (147.047,38) (165.833,38) (165.833,39) (177.807,39) (177.807,40) (187.813,40) (187.813,41) (203.68,41) (203.68,42) (224.235,42) (224.235,43) (225.149,43) (225.149,44) (236.444,44) (236.444,45) (333.842,45) (333.842,46) (354.892,46) (354.892,47) (524.748,47) (524.748,48) (659.69,48) (659.69,49) (3000,49)};
\addplot[blue!65!black,solid,line width=0.85pt,no marks] coordinates {(0.01,0) (0.066,0) (0.066,1) (0.066,1) (0.066,2) (0.066,2) (0.066,3) (0.066,3) (0.066,4) (0.066,4) (0.066,5) (0.066,5) (0.066,6) (0.071,6) (0.071,7) (0.116,7) (0.116,8) (0.166,8) (0.166,9) (0.166,9) (0.166,10) (0.167,10) (0.167,11) (0.217,11) (0.217,12) (0.369,12) (0.369,13) (0.369,13) (0.369,14) (0.418,14) (0.418,15) (0.468,15) (0.468,16) (0.468,16) (0.468,17) (0.518,17) (0.518,18) (0.568,18) (0.568,19) (0.618,19) (0.618,20) (0.619,20) (0.619,21) (0.72,21) (0.72,22) (0.77,22) (0.77,23) (0.77,23) (0.77,24) (0.77,24) (0.77,25) (0.82,25) (0.82,26) (0.869,26) (0.869,27) (0.869,27) (0.869,28) (0.971,28) (0.971,29) (1.011,29) (1.011,30) (2.639,30) (2.639,31) (45.351,31) (45.351,32) (65.464,32) (65.464,33) (67.155,33) (67.155,34) (76.505,34) (76.505,35) (76.604,35) (76.604,36) (81.898,36) (81.898,37) (86.617,37) (86.617,38) (86.972,38) (86.972,39) (94.41,39) (94.41,40) (114.99,40) (114.99,41) (115.834,41) (115.834,42) (119.046,42) (119.046,43) (126.863,43) (126.863,44) (180.968,44) (180.968,45) (194.555,45) (194.555,46) (222.194,46) (222.194,47) (230.053,47) (230.053,48) (402.911,48) (402.911,49) (2560.497,49) (2560.497,50) (3000,50)};
\addplot[orange!85!black,solid,line width=0.85pt,no marks] coordinates {(0.01,0) (0.076,0) (0.076,1) (0.087,1) (0.087,2) (0.091,2) (0.091,3) (0.094,3) (0.094,4) (0.098,4) (0.098,5) (0.098,5) (0.098,6) (0.102,6) (0.102,7) (0.122,7) (0.122,8) (0.126,8) (0.126,9) (0.133,9) (0.133,10) (0.25,10) (0.25,11) (0.703,11) (0.703,12) (0.747,12) (0.747,13) (1.207,13) (1.207,14) (1.239,14) (1.239,15) (1.251,15) (1.251,16) (1.627,16) (1.627,17) (1.953,17) (1.953,18) (2.479,18) (2.479,19) (3.03,19) (3.03,20) (4.272,20) (4.272,21) (4.275,21) (4.275,22) (4.586,22) (4.586,23) (4.62,23) (4.62,24) (4.645,24) (4.645,25) (5.248,25) (5.248,26) (5.547,26) (5.547,27) (5.962,27) (5.962,28) (6.038,28) (6.038,29) (6.625,29) (6.625,30) (7.26,30) (7.26,31) (43.079,31) (43.079,32) (81.319,32) (81.319,33) (266.695,33) (266.695,34) (3000,34)};
\addplot[teal!80!black,dashdotted,line width=0.85pt,no marks] coordinates {(0.01,0) (1.017,0) (1.017,1) (1.018,1) (1.018,2) (1.021,2) (1.021,3) (1.021,3) (1.021,4) (1.021,4) (1.021,5) (1.022,5) (1.022,6) (2.02,6) (2.02,7) (2.079,7) (2.079,8) (2.535,8) (2.535,9) (3.538,9) (3.538,10) (4.065,10) (4.065,11) (4.073,11) (4.073,12) (4.654,12) (4.654,13) (9.62,13) (9.62,14) (11.654,14) (11.654,15) (12.158,15) (12.158,16) (13.12,16) (13.12,17) (13.225,17) (13.225,18) (13.671,18) (13.671,19) (13.676,19) (13.676,20) (13.807,20) (13.807,21) (14.238,21) (14.238,22) (14.686,22) (14.686,23) (15.62,23) (15.62,24) (16.727,24) (16.727,25) (17.228,25) (17.228,26) (17.308,26) (17.308,27) (17.615,27) (17.615,28) (19.23,28) (19.23,29) (36.916,29) (36.916,30) (127.373,30) (127.373,31) (254.699,31) (254.699,32) (941.268,32) (941.268,33) (1312.418,33) (1312.418,34) (1544.144,34) (1544.144,35) (3000,35)};
\addplot[violet,densely dotted,line width=0.85pt,no marks] coordinates {(0.01,0) (0.384,0) (0.384,1) (0.394,1) (0.394,2) (0.405,2) (0.405,3) (0.474,3) (0.474,4) (0.484,4) (0.484,5) (0.545,5) (0.545,6) (0.877,6) (0.877,7) (0.99,7) (0.99,8) (1.298,8) (1.298,9) (1.352,9) (1.352,10) (2.631,10) (2.631,11) (4.367,11) (4.367,12) (7.168,12) (7.168,13) (8.624,13) (8.624,14) (9.651,14) (9.651,15) (11.719,15) (11.719,16) (12.099,16) (12.099,17) (12.187,17) (12.187,18) (13.639,18) (13.639,19) (13.765,19) (13.765,20) (14.62,20) (14.62,21) (14.974,21) (14.974,22) (15.274,22) (15.274,23) (15.588,23) (15.588,24) (16.167,24) (16.167,25) (17.937,25) (17.937,26) (18.378,26) (18.378,27) (20.581,27) (20.581,28) (20.885,28) (20.885,29) (21.452,29) (21.452,30) (100.97,30) (100.97,31) (490.014,31) (490.014,32) (1146.707,32) (1146.707,33) (3000,33)};
\nextgroupplot[title={$q=4$},ylabel={Instances with optimality certification},
at={($(group c1r1.south)!0.5!(group c2r1.south)-(0,18mm)$)},anchor=north]
\addplot[blue!65!black,dashed,line width=0.85pt,no marks] coordinates {(0.01,0) (0.066,0) (0.066,1) (0.066,1) (0.066,2) (0.066,2) (0.066,3) (0.116,3) (0.116,4) (0.116,4) (0.116,5) (0.116,5) (0.116,6) (0.116,6) (0.116,7) (0.116,7) (0.116,8) (0.116,8) (0.116,9) (0.116,9) (0.116,10) (0.168,10) (0.168,11) (0.168,11) (0.168,12) (0.168,12) (0.168,13) (0.168,13) (0.168,14) (0.169,14) (0.169,15) (0.218,15) (0.218,16) (0.218,16) (0.218,17) (0.218,17) (0.218,18) (0.219,18) (0.219,19) (0.219,19) (0.219,20) (0.219,20) (0.219,21) (0.268,21) (0.268,22) (0.269,22) (0.269,23) (0.269,23) (0.269,24) (0.269,24) (0.269,25) (0.318,25) (0.318,26) (0.369,26) (0.369,27) (0.469,27) (0.469,28) (0.669,28) (0.669,29) (0.673,29) (0.673,30) (0.82,30) (0.82,31) (0.875,31) (0.875,32) (0.976,32) (0.976,33) (1.422,33) (1.422,34) (1.773,34) (1.773,35) (1.824,35) (1.824,36) (2.539,36) (2.539,37) (3.053,37) (3.053,38) (3.49,38) (3.49,39) (3.892,39) (3.892,40) (8.637,40) (8.637,41) (10.341,41) (10.341,42) (10.838,42) (10.838,43) (11.989,43) (11.989,44) (14.624,44) (14.624,45) (14.789,45) (14.789,46) (16.761,46) (16.761,47) (18.354,47) (18.354,48) (19.314,48) (19.314,49) (33.769,49) (33.769,50) (214.796,50) (214.796,51) (225.315,51) (225.315,52) (389.025,52) (389.025,53) (537.678,53) (537.678,54) (660.318,54) (660.318,55) (2217.836,55) (2217.836,56) (2716.191,56) (2716.191,57) (3000,57)};
\addplot[blue!65!black,solid,line width=0.85pt,no marks] coordinates {(0.01,0) (0.066,0) (0.066,1) (0.066,1) (0.066,2) (0.066,2) (0.066,3) (0.066,3) (0.066,4) (0.066,4) (0.066,5) (0.066,5) (0.066,6) (0.066,6) (0.066,7) (0.066,7) (0.066,8) (0.068,8) (0.068,9) (0.116,9) (0.116,10) (0.117,10) (0.117,11) (0.117,11) (0.117,12) (0.117,12) (0.117,13) (0.118,13) (0.118,14) (0.167,14) (0.167,15) (0.167,15) (0.167,16) (0.167,16) (0.167,17) (0.167,17) (0.167,18) (0.167,18) (0.167,19) (0.168,19) (0.168,20) (0.168,20) (0.168,21) (0.168,21) (0.168,22) (0.168,22) (0.168,23) (0.168,23) (0.168,24) (0.217,24) (0.217,25) (0.218,25) (0.218,26) (0.269,26) (0.269,27) (0.318,27) (0.318,28) (0.369,28) (0.369,29) (0.472,29) (0.472,30) (0.518,30) (0.518,31) (0.622,31) (0.622,32) (0.672,32) (0.672,33) (0.724,33) (0.724,34) (0.825,34) (0.825,35) (0.872,35) (0.872,36) (1.378,36) (1.378,37) (1.432,37) (1.432,38) (2.018,38) (2.018,39) (2.291,39) (2.291,40) (2.887,40) (2.887,41) (3.249,41) (3.249,42) (4.029,42) (4.029,43) (4.254,43) (4.254,44) (4.41,44) (4.41,45) (7.314,45) (7.314,46) (9.577,46) (9.577,47) (9.638,47) (9.638,48) (13.63,48) (13.63,49) (14.356,49) (14.356,50) (82.663,50) (82.663,51) (236.311,51) (236.311,52) (469.775,52) (469.775,53) (496.698,53) (496.698,54) (814.782,54) (814.782,55) (3000,55)};
\addplot[orange!85!black,solid,line width=0.85pt,no marks] coordinates {(0.01,0) (0.097,0) (0.097,1) (0.098,1) (0.098,2) (0.098,2) (0.098,3) (0.101,3) (0.101,4) (0.101,4) (0.101,5) (0.101,5) (0.101,6) (0.103,6) (0.103,7) (0.105,7) (0.105,8) (0.107,8) (0.107,9) (0.119,9) (0.119,10) (0.121,10) (0.121,11) (0.133,11) (0.133,12) (0.135,12) (0.135,13) (0.139,13) (0.139,14) (0.139,14) (0.139,15) (0.159,15) (0.159,16) (0.164,16) (0.164,17) (0.171,17) (0.171,18) (0.174,18) (0.174,19) (0.19,19) (0.19,20) (0.195,20) (0.195,21) (0.207,21) (0.207,22) (0.217,22) (0.217,23) (0.218,23) (0.218,24) (0.248,24) (0.248,25) (0.268,25) (0.268,26) (0.27,26) (0.27,27) (0.279,27) (0.279,28) (0.315,28) (0.315,29) (0.335,29) (0.335,30) (0.337,30) (0.337,31) (0.36,31) (0.36,32) (0.434,32) (0.434,33) (0.511,33) (0.511,34) (0.517,34) (0.517,35) (0.942,35) (0.942,36) (1.512,36) (1.512,37) (3.789,37) (3.789,38) (5.84,38) (5.84,39) (6.434,39) (6.434,40) (6.707,40) (6.707,41) (8.412,41) (8.412,42) (9.107,42) (9.107,43) (16.586,43) (16.586,44) (24.882,44) (24.882,45) (26.168,45) (26.168,46) (31.789,46) (31.789,47) (34.964,47) (34.964,48) (36.875,48) (36.875,49) (44.482,49) (44.482,50) (96.588,50) (96.588,51) (123.831,51) (123.831,52) (424.289,52) (424.289,53) (1840.211,53) (1840.211,54) (3000,54)};
\addplot[teal!80!black,dashdotted,line width=0.85pt,no marks] coordinates {(0.01,0) (1.02,0) (1.02,1) (1.021,1) (1.021,2) (1.021,2) (1.021,3) (1.023,3) (1.023,4) (1.024,4) (1.024,5) (1.024,5) (1.024,6) (1.024,6) (1.024,7) (1.027,7) (1.027,8) (1.524,8) (1.524,9) (1.541,9) (1.541,10) (2.04,10) (2.04,11) (2.041,11) (2.041,12) (2.042,12) (2.042,13) (2.042,13) (2.042,14) (2.048,14) (2.048,15) (2.541,15) (2.541,16) (2.549,16) (2.549,17) (2.55,17) (2.55,18) (3.043,18) (3.043,19) (3.052,19) (3.052,20) (3.089,20) (3.089,21) (4.057,21) (4.057,22) (4.07,22) (4.07,23) (4.53,23) (4.53,24) (4.555,24) (4.555,25) (5.092,25) (5.092,26) (10.576,26) (10.576,27) (10.649,27) (10.649,28) (11.096,28) (11.096,29) (11.098,29) (11.098,30) (13.731,30) (13.731,31) (14.115,31) (14.115,32) (15.622,32) (15.622,33) (27.109,33) (27.109,34) (42.139,34) (42.139,35) (51.735,35) (51.735,36) (64.18,36) (64.18,37) (73.317,37) (73.317,38) (74.769,38) (74.769,39) (81.135,39) (81.135,40) (86.012,40) (86.012,41) (91.664,41) (91.664,42) (105.894,42) (105.894,43) (126.243,43) (126.243,44) (128.317,44) (128.317,45) (325.457,45) (325.457,46) (436.687,46) (436.687,47) (665.706,47) (665.706,48) (795.595,48) (795.595,49) (3000,49)};
\addplot[violet,densely dotted,line width=0.85pt,no marks] coordinates {(0.01,0) (0.517,0) (0.517,1) (0.518,1) (0.518,2) (0.528,2) (0.528,3) (0.549,3) (0.549,4) (0.55,4) (0.55,5) (0.56,5) (0.56,6) (0.56,6) (0.56,7) (0.658,7) (0.658,8) (0.721,8) (0.721,9) (1.033,9) (1.033,10) (1.055,10) (1.055,11) (1.217,11) (1.217,12) (1.266,12) (1.266,13) (1.348,13) (1.348,14) (1.575,14) (1.575,15) (1.707,15) (1.707,16) (1.73,16) (1.73,17) (1.829,17) (1.829,18) (1.921,18) (1.921,19) (1.972,19) (1.972,20) (2.131,20) (2.131,21) (3.549,21) (3.549,22) (3.824,22) (3.824,23) (3.852,23) (3.852,24) (5.68,24) (5.68,25) (5.904,25) (5.904,26) (6.32,26) (6.32,27) (7.178,27) (7.178,28) (8.168,28) (8.168,29) (8.633,29) (8.633,30) (10.344,30) (10.344,31) (10.823,31) (10.823,32) (13.428,32) (13.428,33) (16.833,33) (16.833,34) (18.706,34) (18.706,35) (24.84,35) (24.84,36) (39.052,36) (39.052,37) (40.556,37) (40.556,38) (41.979,38) (41.979,39) (54.997,39) (54.997,40) (83.408,40) (83.408,41) (135.972,41) (135.972,42) (163.464,42) (163.464,43) (207.149,43) (207.149,44) (216.098,44) (216.098,45) (226.484,45) (226.484,46) (256.536,46) (256.536,47) (1020.343,47) (1020.343,48) (1023.155,48) (1023.155,49) (1467.239,49) (1467.239,50) (3000,50)};
\end{groupplot}
\node[anchor=north,yshift=-14mm] at (group c1r2.south) {\pgfplotslegendfromname{exact-performance-legend}};
\end{tikzpicture}
\caption{Cumulative number of instances with optimality certification as a function of total runtime for two, three, and four factories. The horizontal axes use a logarithmic scale.}
\label{fig:exact-performance}
\end{figure}
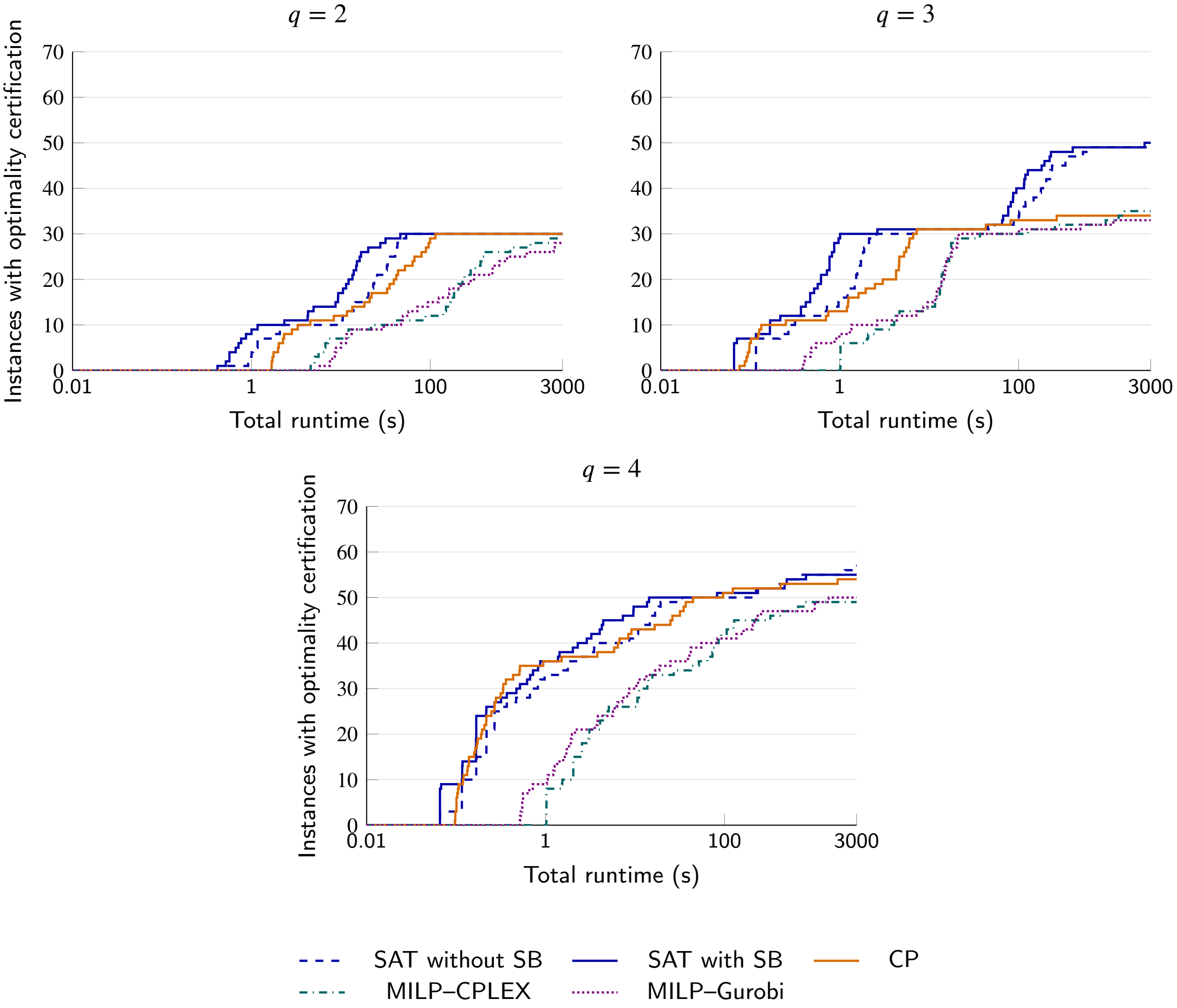

Table~\ref{tab:exact-performance} summarizes the feasibility coverage, makespan quality, and optimality certification of the exact methods across the 210 benchmark instances. Both SAT configurations and CP achieve complete feasibility coverage by returning valid schedules for every instance, whereas MILP with CPLEX and Gurobi leave roughly one-fifth of the benchmark unsolved within the time limit (161 and 164 solved instances, respectively).

For optimality certification, the two SAT configurations certify the most instances overall, reaching 136 without SB and 135 with SB compared with 118 for CP and at most 113 for MILP. Breaking certification down by factory count shows where this separation emerges. At $q=2$, all five solvers certify between 28 and 30 instances, indicating a similar difficulty boundary under high machine contention. The main gap appears at $q=3$, where SAT certifies 49 to 50 instances while CP and both MILP solvers remain between 33 and 35. At $q=4$, certification counts increase across all methods and the gap narrows, with SAT without SB leading at 57 certified instances. Across the full benchmark, adding symmetry breaking yields nearly identical total certification counts for SAT, with only minor shifts between $q=3$ and $q=4$.

Comparing optimality certification with \#Best highlights a complementary trade-off between SAT and CP. Although SAT certifies optimality on 17 to 18 more instances than CP, CP achieves the best makespan most frequently overall, leading with 165 instances against 149 and 148 for the two SAT configurations. Because a certified optimum necessarily attains the best makespan, CP's lead in \#Best reflects better primal solution quality on the uncertified instances. Mechanistically, increasing the number of factories distributes operations across more machines, which shortens makespan horizons and reduces candidate start times to produce more compact SAT encodings with faster optimality certification at higher $q$. Conversely, smaller factory counts create heavier machine contention over longer time horizons, where CP benefits from modeling operations as intervals with global $\operatorname{noOverlap}$ constraints for joint propagation rather than introducing separate Boolean variables for each candidate start time.

Figure~\ref{fig:exact-performance} illustrates how the number of certified optimal solutions increases with runtime. Against the MILP solvers, SAT with SB is faster on every commonly certified instance, with CPLEX and Gurobi requiring median runtimes 18.50 and 16.05 times longer, respectively. Its advantage over CP is smaller and depends on the number of factories. Across the 118 instances for which both SAT with SB and CP certify optimality, SAT with SB finishes earlier in 92 cases, and CP requires a median of 1.86 times its runtime. This advantage is concentrated at $q=2$ and $q=3$, where SAT with SB is faster on all 30 and on 29 of 34 commonly certified instances, with median CP-to-SAT runtime ratios of 3.07 and 2.29, respectively. At $q=2$, both methods converge to the same final count, so SAT gains only through shorter runtimes, whereas at $q=3$ the CP and MILP curves level off early while SAT continues to certify optimality on 16 further instances. At $q=4$, by contrast, the advantage almost vanishes: SAT with SB is faster on only 33 of the 54 commonly certified instances, the median ratio falls to 1.19, and both methods certify 35 of these instances in less than one second.

\subsubsection{Comparison Against Published Heuristics}\label{sec:published-benchmarks}
Table~\ref{tab:published-benchmarks} compares the SAT and CP results with four published metaheuristics, namely EGM~\citep{huang2026enhanced}, IGJI~\citep{huang2024iterated}, HGTSA~\citep{xie2024hybrid}, and MDGMBMA~\citep{wang2024multidisjunctive}. The results indicate that the proposed exact approaches and the existing metaheuristics serve complementary roles across the benchmark. The primary contribution of the SAT and CP formulations lies in certifying optimality and identifying new best-known makespans. Specifically, SAT without SB, SAT with SB, and CP certify optimality for 136, 135, and 118 instances, respectively, whereas the heuristic baselines certify optimality on up to 70 instances by matching theoretical lower bounds. Furthermore, the two SAT configurations improve upon the best published heuristic makespans on 52 and 53 instances, respectively, and CP on 28. All of CP's improvements are also obtained by SAT, which attains an even lower makespan on 8 of them, so SAT establishes more new best-known values than CP and both SAT configurations achieve the highest overall counts of best values. Although MILP with CPLEX and Gurobi also improves upon the heuristics on 32 and 22 instances, respectively, every best value and optimality certificate obtained by either MILP solver is also obtained by at least one SAT configuration. At the same time, the metaheuristics remain effective for minimizing average makespan deviation across the full benchmark, with EGM achieving the lowest overall average deviation of 0.36\%, followed by IGJI at 0.59\% and HGTSA at 0.99\%.

\begin{table}[pos=htbp]
\caption{Makespan quality and optimality certification against the published heuristic baselines.}
\label{tab:published-benchmarks}
\centering
\footnotesize
\setlength{\tabcolsep}{2pt}
\begin{tabular*}{\linewidth}{@{\extracolsep{\fill}}cclrrrrrrrrr@{}}
\toprule
Factories & \#Instances & Metric & \shortstack{SAT\\without SB} & \shortstack{SAT\\with SB} & CP & \shortstack{MILP\\CPLEX} & \shortstack{MILP\\Gurobi} & EGM & IGJI & HGTSA & MDGMBMA \\
\midrule
\multirow{5}{*}{2} & \multirow{5}{*}{70} & \#Solved & \textbf{70} & \textbf{70} & \textbf{70} & 50 & 50 & \textbf{70} & \textbf{70} & \textbf{70} & \textbf{70} \\
 &  & \#Optimal & \textbf{30} & \textbf{30} & \textbf{30} & 29 & 28 & 1 & 1 & 1 & 0 \\
 &  & \#Best & 30 & 31 & 30 & 30 & 29 & \textbf{39} & 36 & 29 & 0 \\
 &  & \#New & 10 & \textbf{11} & 10 & 10 & 9 & --- & --- & --- & --- \\
 &  & Avg. Dev. (\%) & 4.25 & 4.13 & 1.70 & --- & --- & \textbf{0.11} & 0.18 & 0.39 & 18.41 \\
\midrule
\multirow{5}{*}{3} & \multirow{5}{*}{70} & \#Solved & \textbf{70} & \textbf{70} & \textbf{70} & 51 & 50 & \textbf{70} & \textbf{70} & \textbf{70} & \textbf{70} \\
 &  & \#Optimal & 49 & \textbf{50} & 34 & 35 & 33 & 22 & 20 & 17 & 0 \\
 &  & \#Best & 49 & \textbf{50} & 34 & 35 & 33 & 49 & 31 & 18 & 0 \\
 &  & \#New & \textbf{20} & \textbf{20} & 8 & 16 & 7 & --- & --- & --- & --- \\
 &  & Avg. Dev. (\%) & 1.40 & 1.42 & 1.04 & --- & --- & \textbf{0.42} & 0.77 & 1.26 & 19.37 \\
\midrule
\multirow{5}{*}{4} & \multirow{5}{*}{70} & \#Solved & \textbf{70} & \textbf{70} & \textbf{70} & 60 & 64 & \textbf{70} & \textbf{70} & \textbf{70} & \textbf{70} \\
 &  & \#Optimal & \textbf{57} & 55 & 54 & 49 & 50 & 47 & 45 & 37 & 9 \\
 &  & \#Best & \textbf{67} & 59 & 54 & 50 & 50 & 48 & 46 & 37 & 9 \\
 &  & \#New & \textbf{22} & \textbf{22} & 10 & 6 & 6 & --- & --- & --- & --- \\
 &  & Avg. Dev. (\%) & \textbf{0.02} & 0.06 & 0.61 & --- & --- & 0.55 & 0.83 & 1.33 & 14.35 \\
\midrule
\multirow{5}{*}{All} & \multirow{5}{*}{210} & \#Solved & \textbf{210} & \textbf{210} & \textbf{210} & 161 & 164 & \textbf{210} & \textbf{210} & \textbf{210} & \textbf{210} \\
 &  & \#Optimal & \textbf{136} & 135 & 118 & 113 & 111 & 70 & 66 & 55 & 9 \\
 &  & \#Best & \textbf{146} & 140 & 118 & 115 & 112 & 136 & 113 & 84 & 9 \\
 &  & \#New & 52 & \textbf{53} & 28 & 32 & 22 & --- & --- & --- & --- \\
 &  & Avg. Dev. (\%) & 1.89 & 1.87 & 1.12 & --- & --- & \textbf{0.36} & 0.59 & 0.99 & 17.38 \\
\bottomrule
\end{tabular*}
\par\smallskip
\begin{minipage}{\linewidth}
\footnotesize\raggedright
Dashes (---) indicate that \#New applies only to exact methods (SAT, CP, and MILP) and that Avg. Dev. (\%) is computed only when all instances in a set are solved.
\end{minipage}
\end{table}

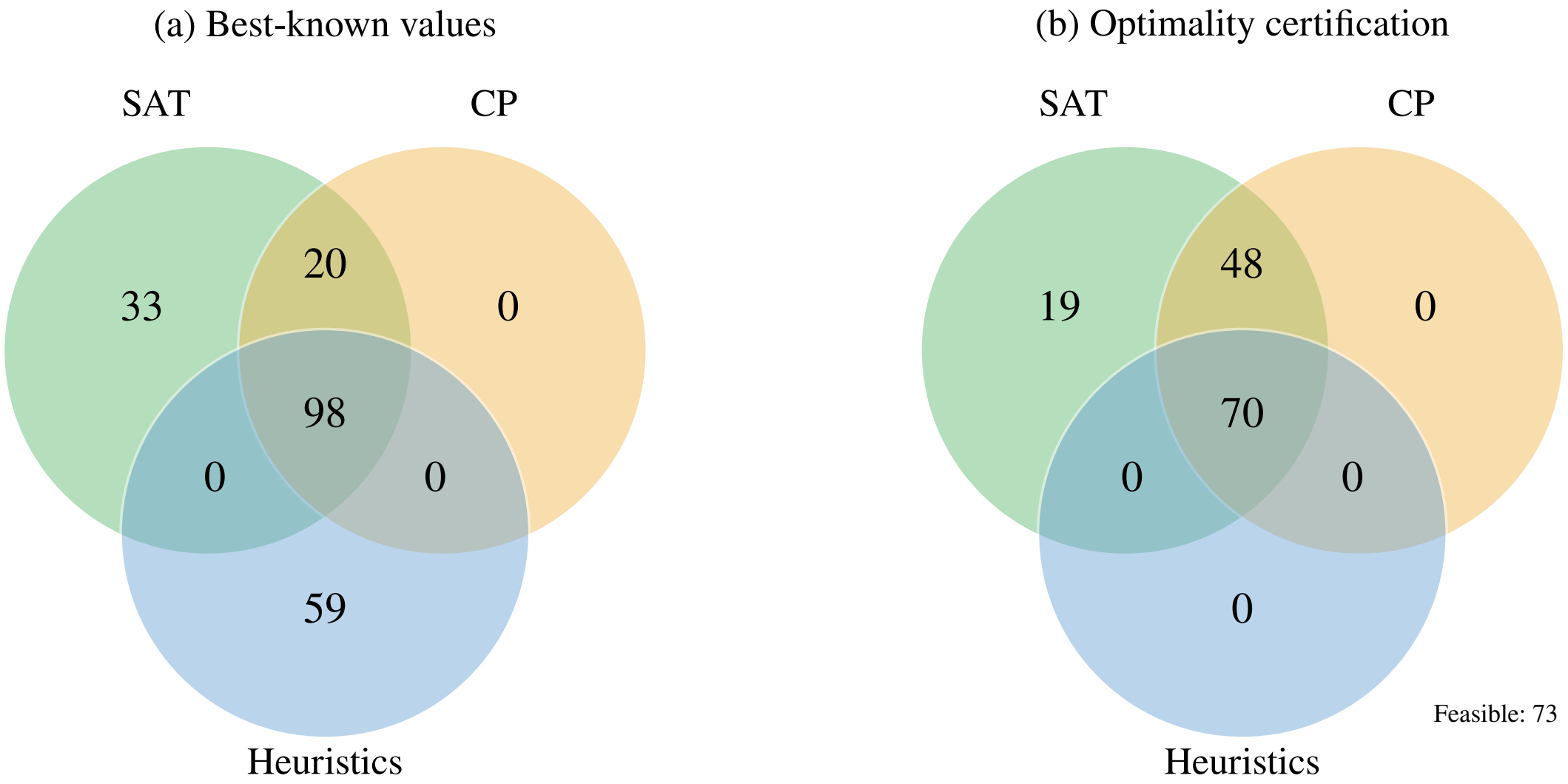
\begin{figure}[pos=!htbp]
\centering
\resizebox{\linewidth}{!}{%
\begin{tikzpicture}[
  x=69.5bp, y=69.5bp,
  venn circle/.style={draw=white, line width=1bp, opacity=.48},
  venn label/.style={font=\rmfamily\fontsize{15bp}{18bp}\selectfont},
  venn count/.style={font=\rmfamily\fontsize{17bp}{20bp}\selectfont},
  venn note/.style={font=\rmfamily\fontsize{10bp}{12bp}\selectfont}
]
\definecolor{vennSat}{HTML}{64BC73}
\definecolor{vennCp}{HTML}{F2BA55}
\definecolor{vennHeuristics}{HTML}{70A7D8}
\path[use as bounding box] (-2.59,-3.18) rectangle (7.77,2.41);

\foreach \panelX/\panelTitle/\satOnly/\cpOnly/\heuristicsOnly/\satCp/\satHeuristics/\cpHeuristics/\allThree/\outside in {
  0/{(a) Best-known values}/33/0/59/20/0/0/98/0,
  5.16/{(b) Optimality certification}/19/0/0/48/0/0/70/73
} {
  \begin{scope}[shift={(\panelX,0)}]
    \path[venn circle,fill=vennSat] (-.66,.25) circle[radius=1.15];
    \path[venn circle,fill=vennCp] (.66,.25) circle[radius=1.15];
    \path[venn circle,fill=vennHeuristics] (0,-.78) circle[radius=1.15];

    \node[venn label] at (0,2.07) {\panelTitle};
    \node[venn label] at (-.95,1.64) {SAT};
    \node[venn label] at (.95,1.64) {CP};
    \node[venn label] at (0,-2.06) {Heuristics};

    \node[venn count] at (-1.03,.50) {\satOnly};
    \node[venn count] at (1.03,.50) {\cpOnly};
    \node[venn count] at (0,-1.20) {\heuristicsOnly};
    \node[venn count] at (0,.74) {\satCp};
    \node[venn count] at (-.62,-.46) {\satHeuristics};
    \node[venn count] at (.62,-.46) {\cpHeuristics};
    \node[venn count] at (0,-.10) {\allThree};
    \ifnum\outside>0\relax
      \node[venn note,anchor=east,inner sep=0pt] at (1.78,-1.79) {Feasible: \outside};
    \fi
  \end{scope}
}

\node[venn note,align=center] at (2.59,-2.85) {%
SAT comprises SAT without SB and SAT with SB, while the heuristic baselines include EGM, IGJI, HGTSA, and MDGMBMA.};
\end{tikzpicture}%
}
\caption{Instance counts across exclusive overlap regions for (a) best makespans and (b) optimality certification among the combined SAT, CP, and heuristic sets.}
\label{fig:benchmark-venn}
\end{figure}

A breakdown by factory count shows how SAT and CP expand optimality certification and improve benchmark upper bounds across different settings, while metaheuristics remain competitive on the largest instances. At $q=2$ and $q=3$, SAT and CP establish new best-known upper bounds, but exact search reaches the time limit on the larger instances. At $q=2$, both methods certify optimality only for instances with up to 20 jobs and reach the time limit from 30 jobs onward. At $q=3$, SAT certifies optimality on all 30-job instances, whereas CP certifies only four of them, and neither method converges on the 50-job instances. Consequently, the published heuristics produce lower makespans than both SAT and CP on 59 instances across these two settings, allowing EGM and IGJI to maintain lower average deviations than SAT and CP. This pattern reverses at $q=4$, where shorter scheduling horizons enable the SAT configurations to surpass the heuristic baselines in both optimality certification and average solution quality, matching or improving upon the best heuristic makespans on every instance. The four-factory results also explain the trade-off between the two SAT variants across the full benchmark, as the encoding without SB secures more best values at $q=4$ while the symmetry-breaking encoding achieves a lower overall average deviation due to its performance at $q=2$.

Figure~\ref{fig:benchmark-venn}(a) shows how best-value coverage overlaps among SAT, CP, and the heuristics, combining the two SAT configurations into one set and the four heuristics into another. The 98 instances shared by all three groups form a common set of best values, while the regions outside this intersection reveal where each approach contributes additional solutions. SAT attains 33 best values that neither CP nor any heuristic matches, whereas CP contributes no such values. This differs from CP's stronger best-value coverage in the exact-method comparison: each of its advantages over SAT is matched or surpassed by the heuristic results, leaving no best values exclusive to CP. The two SAT configurations also complement each other. Their union covers 151 instances, adding 5 best values to those attained without SB and 11 to those attained with SB.

The overlap in optimality certification in Figure~\ref{fig:benchmark-venn}(b) reveals a different relationship. All 70 instances certified through the heuristic lower-bound criterion are also certified by CP and SAT, while CP certifies another 48 and SAT extends this coverage by a further 19. Together, the SAT configurations therefore establish 137 optimal objective values. Comparing the two panels also separates finding an optimal schedule from certifying its optimality: of the 98 instances with best values shared by all three groups, only 70 have a heuristic makespan equal to the lower bound. On the remaining 28, the heuristics already attain the optimum, but SAT and CP certify optimality. Exact optimization thus improves some schedules and certifies the optimality of others already found by heuristic search.

\begin{figure}[pos=!htbp]
\centering
\begingroup
\definecolor{gainSAT}{HTML}{0077BB}
\definecolor{gainJoint}{HTML}{AA4499}
\begin{tikzpicture}[font=\fontsize{8}{9}\selectfont\sffamily]
\begin{axis}[width=\linewidth,height=68mm,
axis x line*=bottom,axis y line*=left,axis line style={line width=0.4pt},
xlabel={Taillard instance},ylabel={Improvement over published reference (\%)},
xmin=0.25,xmax=53.75,ymin=0,ymax=3.75,ytick={0,1,2,3},
yticklabel style={/pgf/number format/.cd,fixed,fixed zerofill,precision=2,dec sep={.},1000 sep={\,}},
xtick={1,2,3,4,5,6,7,8,9,10,11,12,13,14,15,16,17,18,19,20,21,22,23,24,25,26,27,28,29,30,31,32,33,34,35,36,37,38,39,40,41,42,43,44,45,46,47,48,49,50,51,52,53},
xticklabels={tai10,tai11,tai15,tai16,tai17,tai18,tai19,tai22,tai26,tai27,tai47,tai15,tai18,tai28,tai31,tai32,tai34,tai35,tai36,tai37,tai38,tai39,tai40,tai41,tai42,tai43,tai44,tai45,tai46,tai49,tai50,tai24,tai32,tai39,tai41,tai42,tai44,tai51,tai52,tai53,tai55,tai56,tai58,tai59,tai60,tai61,tai62,tai63,tai64,tai65,tai66,tai67,tai70},
xticklabel style={rotate=90,anchor=east,font=\fontsize{7.5}{8.5}\selectfont},
ymajorgrids=true,grid style={gray!25,line width=0.25pt},
legend columns=2,legend style={draw=none,fill=none,at={(0.5,1.15)},anchor=south,column sep=4mm,row sep=1.5mm},
tick align=outside,scaled ticks=false,enlargelimits=false]
\draw[gray!60,densely dashed,line width=0.4pt] (axis cs:11.5,0) -- (axis cs:11.5,3.4);
\draw[gray!60,densely dashed,line width=0.4pt] (axis cs:31.5,0) -- (axis cs:31.5,3.4);
\node[anchor=south] at (axis cs:6,3.46) {$q=2$};
\node[anchor=south] at (axis cs:21.5,3.46) {$q=3$};
\node[anchor=south] at (axis cs:42.5,3.46) {$q=4$};
\addplot[forget plot,ycomb,gray!65,line width=0.45pt,no marks] coordinates {
  (1,0.10256410) (2,0.09950249) (3,0.30181087) (4,0.19323671) (5,0.28301887)
  (6,0.19841270) (7,0.80808081) (8,0.31397174) (9,0.23006135) (10,0.66518847)
  (11,0.14357502) (12,0.65502183) (13,0.76252723) (14,0.24291498) (15,1.87376726)
  (16,1.99240987) (17,1.91938580) (18,1.07948970) (19,1.14832536) (20,0.94786730)
  (21,0.81218274) (22,2.75510204) (23,2.30460922) (24,1.53609831) (25,1.66007905)
  (26,1.36327185) (27,1.87500000) (28,1.17554859) (29,1.14942529) (30,1.44115292)
  (31,1.87207488) (32,0.17346054) (33,2.30923695) (34,0.22050717) (35,0.96463023)
  (36,0.16750419) (37,0.82372323) (38,0.73597056) (39,0.18639329) (40,1.70777989)
  (41,1.12254443) (42,2.02578269) (43,1.79533214) (44,2.25352113) (45,2.30202578)
  (46,2.30998510) (47,2.85087719) (48,1.22605364) (49,3.18570319) (50,2.38095238)
  (51,3.28113348) (52,3.15789474) (53,2.51851852)
};
\addplot[forget plot,only marks,mark=*,mark size=2pt,color=gainSAT,
  mark options={fill=gainSAT,line width=0.8pt}] coordinates {
  (15,1.87376726) (16,1.99240987) (17,1.91938580) (18,1.07948970) (19,1.14832536)
  (21,0.81218274) (22,2.75510204) (23,2.30460922) (24,1.53609831) (25,1.66007905)
  (26,1.36327185) (27,1.87500000) (28,1.17554859) (29,1.14942529) (30,1.44115292)
  (31,1.87207488) (45,2.30202578) (48,1.22605364) (51,3.28113348)
};
\addplot[forget plot,only marks,mark=diamond,mark size=2pt,color=gainSAT,
  mark options={fill=white,line width=0.8pt}] coordinates {
  (11,0.14357502) (38,0.73597056) (39,0.18639329) (40,1.70777989) (41,1.12254443)
  (42,2.02578269) (43,1.79533214) (44,2.25352113) (46,2.30998510) (47,2.85087719)
  (49,3.18570319) (50,2.38095238) (52,3.15789474) (53,2.51851852)
};
\addplot[forget plot,only marks,mark=*,mark size=2pt,color=gainJoint,
  mark options={fill=gainJoint,line width=0.8pt}] coordinates {
  (1,0.10256410) (2,0.09950249) (3,0.30181087) (4,0.19323671) (5,0.28301887)
  (6,0.19841270) (7,0.80808081) (8,0.31397174) (9,0.23006135) (10,0.66518847)
  (12,0.65502183) (13,0.76252723) (14,0.24291498) (20,0.94786730) (32,0.17346054)
  (33,2.30923695) (34,0.22050717) (35,0.96463023) (36,0.16750419) (37,0.82372323)
};
\addlegendimage{area legend,draw=none,fill=gainSAT}
\addlegendentry{SAT alone}
\addlegendimage{area legend,draw=none,fill=gainJoint}
\addlegendentry{SAT and CP jointly}
\addlegendimage{only marks,mark=*,color=black,mark options={fill=black}}
\addlegendentry{Optimality certified}
\addlegendimage{only marks,mark=diamond,color=black,mark options={fill=white,line width=0.8pt}}
\addlegendentry{Optimality uncertified}
\end{axis}
\end{tikzpicture}
\endgroup
\caption{Makespan reductions achieved by SAT and CP on the 53 instances with improvements over the best published heuristic makespans.}
\label{fig:published-benchmark-improvements}
\end{figure}
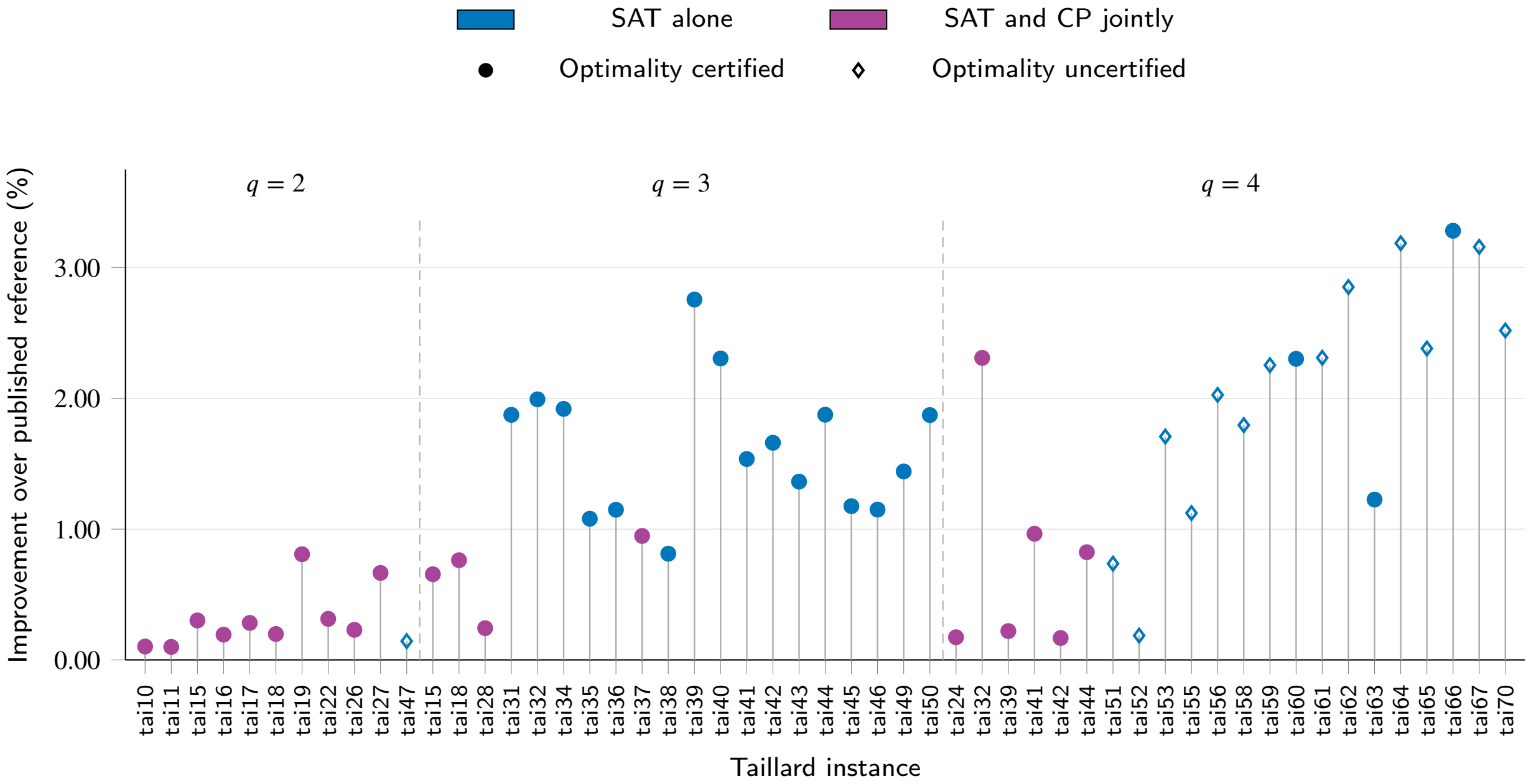

Figure~\ref{fig:published-benchmark-improvements} shows the 53 improvements over the best published heuristic makespans, of which 39 are certified optimal. All of them are attained by SAT, and CP matches 20 of them. The improvements are distributed across 11, 20, and 22 instances at $q=2$, $q=3$, and $q=4$, respectively. Their certification pattern is more uneven: 10 of the 11 improvements at $q=2$ and all 20 at $q=3$ are certified, compared with 9 at $q=4$. Hence, the gains in the first two settings primarily establish optimal objective values, whereas those at $q=4$ also strengthen upper bounds on the remaining difficult instances. Across the 53 improved instances, the makespan reduction averages 1.31\% and reaches 3.28\%. These results extend the benchmark through lower makespans and optimality certification on instances where only feasible solutions were previously available.

\FloatBarrier
\section{Conclusion}\label{sec:conclusion}

This study presents SAT and CP approaches for makespan minimization in the distributed job shop scheduling problem (DJSP), jointly optimizing factory assignment and operation scheduling. To the best of our knowledge, this work introduces the first SAT-based exact approach specifically designed for the DJSP. The proposed SAT solving approach combines an efficient encoding of factory assignments, precedence constraints among operations of each job, and assignment-dependent machine conflicts with incremental SAT solving, which progressively tightens makespan bounds using a persistent solver and reuses learned clauses to improve schedules and certify optimality. We also adapt the CP formulation of \citet{meng2020mixed}, originally developed for the distributed flexible job shop scheduling problem, to the DJSP.

Extensive experiments on 210 Taillard-derived instances involving two, three, and four factories demonstrate the effectiveness of the proposed SAT approach in improving best-known solutions and certifying optimality for the DJSP. The two SAT configurations, with and without factory symmetry breaking, achieve the best-known makespan on 151 instances, representing the highest coverage among all compared methods, while EGM, the best-performing heuristic method in terms of best-known makespan, achieves this on 136 instances. The SAT configurations establish 53 new best-known makespans (25\% of the benchmark), 20 of which are also attained by the adapted CP approach. Furthermore, the SAT configurations collectively certify optimality for 137 instances, compared with 70 instances by EGM, representing 67 more optimality certificates. Among the exact methods, the adapted CP model attains the best makespan most often, but none of its best values or optimality certificates extends beyond those obtained by SAT or the heuristics, which confirms its role as a strong exact baseline rather than a source of additional benchmark improvements.

The results also highlight the complementary roles of heuristic and exact approaches: state-of-the-art heuristic methods remain highly effective in finding high-quality solutions, while the proposed SAT approach offers an effective alternative for improving best-known makespans and establishing optimality. Nevertheless, SAT remains less effective on larger instances than strong heuristic methods, highlighting its scalability limitations. Future work will investigate more compact SAT encodings to improve its scalability on larger and more challenging instances. Extending the proposed approaches to more general distributed scheduling settings, including heterogeneous factories and transportation times, also deserves further investigation.

\appendix
\counterwithin{equation}{section}
\counterwithin{table}{section}
\counterwithin{theorem}{section}
\section{Correctness of the SAT Encoding}\label{app:sat-correctness}

\begin{theorem}\label{thm:sat-correctness}
Let $H$ be a feasible integer horizon and let $B$ be an integer with $0\le B\le H$. The SAT encoding with the factory-domain restrictions~\eqref{eq:sat-factory-symmetry} is satisfiable if and only if the DJSP instance admits a feasible schedule with $C_{\max}\le B$.
\end{theorem}

\begin{pf}
\emph{From a satisfying assignment to a schedule.}
Assign each job to the unique factory selected by~\eqref{eq:sat-factory-assignment}. For each operation $u$, set
\[
s_u=\max\{t\in[E_u,L_u]: x_{u,t}=\mathrm{true}\}.
\]
Since $H\ge\mathrm{LB}$, we have $E_u\le L_u$ by~\eqref{eq:sat-domains}, so the set contains $E_u$ by~\eqref{eq:sat-time-constants}, including when $E_u=L_u$. Monotonicity~\eqref{eq:sat-monotonicity} and the boundary constants therefore give $x_{u,t}=\mathrm{true}$ exactly when $t\le s_u$ for every integer threshold $t$.

For consecutive operations $u,v$ of a job, taking $t=s_u$ in~\eqref{eq:sat-precedence} gives $s_v\ge s_u+p_u$. For two jobs assigned to the same factory, \eqref{eq:sat-same-factory} forces $z_{j,j'}$ to be true. For each competing pair $u,v$ of these jobs, \eqref{eq:sat-machine-capacity} then requires $b_{u,v}$ or $b_{v,u}$. In the first case, taking $t=s_u$ gives $s_v\ge s_u+p_u$; in the second, taking $t=s_v$ gives $s_u\ge s_v+p_v$. Thus operations on each machine are disjoint. Finally, \eqref{eq:sat-makespan} gives $s_{j,r_j}<B-p_{j,r_j}+1$. Since start times and durations are integers, each job finishes by $B$.

\emph{From a schedule to a satisfying assignment.}
Take a feasible schedule with $C_{\max}\le B$ and factory assignment $(f_1,\ldots,f_n)\in\mathcal F^n$. Let $q'\le\min(n,q)$ be the number of distinct factories appearing in $(f_1,\ldots,f_n)$, ordered by their first appearance across $j=1,\ldots,n$. Define a bijection $\pi:\mathcal F\to\mathcal F$ that maps the $r$-th distinct used factory to $r$ for $1\le r\le q'$, and maps the remaining $q-q'$ unused factories arbitrarily to $\{q'+1,\ldots,q\}$. Because the factories are identical, relabeling each job's factory to $f'_j=\pi(f_j)$ preserves feasibility and makespan. Moreover, among the first $j$ jobs $(f_1,\ldots,f_j)$, at most $\min(j,q)$ distinct factories can appear; hence $f'_j\le\min(j,q)=d_j$ for all $j\in\mathcal J$ (with $f'_1=1$), satisfying~\eqref{eq:sat-factory-symmetry}.

For operation $O_{j,k}$, the preceding operations of job $j$ require at least $E_{j,k}$ time units before it starts. From its start, the remaining operations, including $O_{j,k}$ itself, require at least $\sum_{\ell=k}^{r_j}p_{j,\ell}$ time units before the job finishes. Since the job finishes by $B\le H$, these inequalities give $E_{j,k}\le s_{j,k}\le L_{j,k}$ by~\eqref{eq:sat-domains}. Set $x_{u,t}$ according to~\eqref{eq:sat-time-variable}. The resulting thresholds agree with~\eqref{eq:sat-time-constants} and satisfy~\eqref{eq:sat-monotonicity}. For each job precedence $u,v$, any true $x_{u,t}$ gives $t+p_u\le s_u+p_u\le s_v$, which verifies~\eqref{eq:sat-precedence}.

Set $a_{j,f}$ true exactly for the assigned factory and $z_{j,j'}$ true exactly for jobs in the same factory. These choices satisfy~\eqref{eq:sat-factory-assignment} and~\eqref{eq:sat-same-factory}. For a competing pair in the same factory, set the order variable for its scheduled direction to true and the reverse variable to false. The same threshold inequality for the chosen direction verifies~\eqref{eq:sat-machine-capacity}. For a pair in different factories, set both order variables to false, satisfying all three implications. Each terminal operation finishes by $B$, so its start time is at most $B-p_{j,r_j}$ and~\eqref{eq:sat-makespan} holds for every job.
\qed
\end{pf}

\section{Direct Encoding Used in the Ablation}\label{app:direct-encoding}

The SAT-direct configuration evaluated in Subsection~\ref{sec:encoding-ablation} keeps the start-time domains~\eqref{eq:sat-domains}, the variables $a_{j,f}$, $z_{j,j'}$, and $b_{u,v}$ with clauses~\eqref{eq:sat-factory-assignment} and~\eqref{eq:sat-same-factory}, the factory symmetry breaking~\eqref{eq:sat-factory-symmetry}, and Algorithm~\ref{alg:sat-search}. It replaces the order variables $x_{u,t}$ by value variables:
\begin{equation}
y_{u,t}\ \Longleftrightarrow\ (s_u=t),\qquad E_u\le t\le L_u.
\label{eq:direct-variable}
\end{equation}

Each operation starts exactly once:
\begin{equation}
\sum_{t=E_u}^{L_u}y_{u,t}=1.
\label{eq:direct-exactly-one}
\end{equation}
This constraint is encoded by an at-least-one clause together with the sequential-counter at-most-one encoding of \citet{sinz2005towards}, which introduces $D_u-1$ auxiliary variables per operation, where $D_u=L_u-E_u+1$ denotes the width of the start-time window of $u$.
For every pair of consecutive operations $u=O_{j,k}$ and $v=O_{j,k+1}$, the precedence $s_v\ge s_u+p_u$ is enforced by excluding every incompatible pair of start times:
\begin{equation}
\neg y_{u,t}\lor\neg y_{v,t'},\qquad E_u\le t\le L_u,\quad E_v\le t'\le\min(L_v,\,t+p_u-1).
\label{eq:direct-precedence}
\end{equation}
For every competing pair $(u,v)\in\mathcal P$, the order-selection clause $z_{j,j'}\to(b_{u,v}\lor b_{v,u})$ of~\eqref{eq:sat-machine-capacity} is retained, and the two temporal implications are replaced by
\begin{equation}
\begin{aligned}
&\neg b_{u,v}\lor\neg y_{u,t}\lor\neg y_{v,t'},&&E_u\le t\le L_u,\quad E_v\le t'\le\min(L_v,\,t+p_u-1),
\\
&\neg b_{v,u}\lor\neg y_{v,t}\lor\neg y_{u,t'},&&E_v\le t\le L_v,\quad E_u\le t'\le\min(L_u,\,t+p_v-1).
\end{aligned}
\label{eq:direct-machine}
\end{equation}
Finally, a candidate bound $B$ is imposed by the unit clauses $\neg y_{j,r_j,t}$ for $\max(E_{j,r_j},\,B-p_{j,r_j}+1)\le t\le L_{j,r_j}$ and $j\in\mathcal J$.

The auxiliary variables of the sequential counter record whether a start time no later than a given $t$ has been selected, and therefore carry threshold information similar to that of the order variables $x_{u,t}$. However, they occur only in the encoding of~\eqref{eq:direct-exactly-one} and not in the temporal clauses~\eqref{eq:direct-precedence} and~\eqref{eq:direct-machine}. The difference from the order encoding therefore lies in the literals over which the temporal constraints are stated, rather than in the availability of threshold-like variables.

\begin{theorem}[Correctness of the Direct Encoding]\label{thm:direct-correctness}
Let $H$ be a feasible integer horizon and let $B$ be an integer with $0\le B\le H$. The direct encoding with the factory-domain restrictions~\eqref{eq:sat-factory-symmetry} and the bound clauses for $B$ is satisfiable if and only if the DJSP instance admits a feasible schedule with $C_{\max}\le B$.
\end{theorem}

\begin{pf}
\emph{From a satisfying assignment to a schedule.} Assign each job to the unique factory selected by~\eqref{eq:sat-factory-assignment}. By~\eqref{eq:direct-exactly-one}, every operation $u$ has a unique start time $s_u$, namely the $t$ for which $y_{u,t}$ is true. For consecutive operations $u,v$ of a job, \eqref{eq:direct-precedence} excludes every pair with $s_v<s_u+p_u$, so $s_v\ge s_u+p_u$. For two jobs assigned to the same factory, \eqref{eq:sat-same-factory} forces $z_{j,j'}$ to be true, and the order-selection clause then requires $b_{u,v}$ or $b_{v,u}$ for each competing pair $u,v$ of these jobs. By~\eqref{eq:direct-machine}, the first case gives $s_v\ge s_u+p_u$ and the second gives $s_u\ge s_v+p_v$, so operations on each machine are disjoint. Finally, the bound clauses give $s_{j,r_j}\le B-p_{j,r_j}$, so each job finishes by $B$.

\emph{From a schedule to a satisfying assignment.} Take a feasible schedule with $C_{\max}\le B$. Relabel its factories as in the proof of Theorem~\ref{thm:sat-correctness} so that~\eqref{eq:sat-factory-symmetry} holds; as shown there, $E_u\le s_u\le L_u$ for every operation $u$. Set $y_{u,t}$ true exactly for $t=s_u$, and choose the auxiliary variables of the sequential counter so that its clauses hold, which is possible because exactly one value variable of $u$ is true. Assign $a_{j,f}$, $z_{j,j'}$, $b_{u,v}$, and $b_{v,u}$ as in the proof of Theorem~\ref{thm:sat-correctness}. Every pair of start times excluded by~\eqref{eq:direct-precedence} or, for the selected order, by~\eqref{eq:direct-machine} violates a constraint that the schedule satisfies, so none of these clauses is falsified. For pairs in different factories, both order variables are false and~\eqref{eq:direct-machine} holds trivially. Since each job finishes by $B$, the bound clauses also hold.
\qed
\end{pf}

\begin{proposition}[Size of the Direct Encoding]\label{prop:direct-size}
For a feasible horizon $H$, let $d=\min(n,q)$. The direct encoding with~\eqref{eq:sat-factory-symmetry} uses $O(RH+nd+n^2+P)$ Boolean variables and $O\bigl((R+P)H^2+nd^2+n^2d\bigr)$ clauses.
\end{proposition}

\begin{pf}
Let $D_u=L_u-E_u+1\le H+1$. Each operation $u$ uses $D_u$ value variables and $D_u-1$ auxiliary variables of the sequential counter, giving $O(RH)$ variables, while the factory assignment, co-assignment, and machine-order variables are counted as in Theorem~\ref{thm:sat-complexity}. The encoding of~\eqref{eq:direct-exactly-one} contributes $O(D_u)$ clauses per operation \citep{sinz2005towards}, or $O(RH)$ in total. For a pair of consecutive operations $(u,v)$, \eqref{eq:direct-precedence} contributes at most $D_uD_v\le(H+1)^2$ clauses, giving $O(RH^2)$ in total, and for a competing pair, each line of~\eqref{eq:direct-machine} contributes at most $(H+1)^2$ clauses, giving $O(PH^2)$ in total. The bound clauses add $O(nH)$ clauses over all tested bounds, which is covered since $n\le R$, and the factory clauses contribute $O(nd^2+n^2d)$ as in Theorem~\ref{thm:sat-complexity}.
\qed
\end{pf}

The quadratic dependence on $H$ is not merely an artifact of the upper bound, as the following count of the precedence clauses shows.

\begin{proposition}[Precedence Clauses per Pair of Operations]\label{prop:direct-pair}
Let $D_j=H-\sum_{k=1}^{r_j}p_{j,k}+1$. For every pair of consecutive operations of job $j$, the direct encoding contains exactly $D_j(D_j-1)/2$ precedence clauses~\eqref{eq:direct-precedence}, whereas the order encoding contains $D_j$ clauses~\eqref{eq:sat-precedence}.
\end{proposition}

\begin{pf}
By~\eqref{eq:sat-domains}, every operation of job $j$ has a start-time window of width $D_j$. For consecutive operations $u$ and $v$ of job $j$, we have $E_v=E_u+p_u$ and $L_v=L_u+p_u$. Writing $t=E_u+i$ with $0\le i\le D_j-1$, the admissible values in~\eqref{eq:direct-precedence} are $E_v\le t'\le E_v+i-1$, which never exceed $L_v$. Hence $t$ contributes exactly $i$ clauses, and the pair contributes $\sum_{i=0}^{D_j-1}i=D_j(D_j-1)/2$ clauses. In the order encoding, \eqref{eq:sat-precedence} contributes one clause for each $t\in[E_u,L_u]$, that is, $D_j$ clauses, of which the clause at $t=E_u$ is satisfied by the boundary constants~\eqref{eq:sat-time-constants}.
\qed
\end{pf}

\section{Instance-Level Makespans and Deviations}\label{app:makespans}

Table~\ref{tab:appendix-makespans} reports makespans and the common job-length lower bound (LB) reported by \citet{huang2026enhanced}, defined as the largest total processing time of any job in the instance. Tables~\ref{tab:appendix-deviations-2}--\ref{tab:appendix-deviations-4} report percentage deviations from the lowest available makespan across the five solver configurations and four heuristics for the same instance and factory count. In these tables, Size is given as $n\times m$, where $n$ is the number of jobs and $m$ is the number of machines.
The final row of each deviation table reports Avg. Dev. only for methods with a makespan for every instance at the corresponding factory count. At each factory count, the MILP solvers (CPLEX and Gurobi) reached the time limit on some instances without finding a feasible schedule, so their Avg. Dev. entries are shown as dashes.
\begin{itemize}
    \item \textbf{Bold} values identify all methods attaining that minimum and their corresponding zero deviations.
    \item  A superscript \textbf{*} marks optimality certification by the corresponding SAT, CP, or MILP run or by a heuristic makespan equal to LB.
    \item A dash in an instance row indicates that the solver reached the 3000~s time limit without finding a feasible schedule and therefore returned no makespan.
    \item Published heuristic makespans were obtained from EGM~\citep{huang2026enhanced}, IGJI~\citep{huang2024iterated}, HGTSA~\citep{xie2024hybrid}, and MDGMBMA~\citep{wang2024multidisjunctive}.
\end{itemize}

\begingroup
\footnotesize\sffamily
\setlength{\tabcolsep}{2pt}
\renewcommand{\arraystretch}{1.00}
\setlength{\LTcapwidth}{\linewidth}
\setlength{\LTleft}{0pt}
\setlength{\LTright}{0pt}
\begin{longtable}{@{}>{\raggedright\arraybackslash}p{0.08\linewidth}>{\centering\arraybackslash}p{0.09\linewidth}>{\centering\arraybackslash}p{0.035\linewidth}>{\raggedleft\arraybackslash}p{0.06\linewidth}>{\raggedleft\arraybackslash}p{\dimexpr(0.735\linewidth-24\tabcolsep)*14/100\relax}>{\raggedleft\arraybackslash}p{\dimexpr(0.735\linewidth-24\tabcolsep)*10/100\relax}>{\raggedleft\arraybackslash}p{\dimexpr(0.735\linewidth-24\tabcolsep)*8/100\relax}>{\raggedleft\arraybackslash}p{\dimexpr(0.735\linewidth-24\tabcolsep)*11/100\relax}>{\raggedleft\arraybackslash}p{\dimexpr(0.735\linewidth-24\tabcolsep)*11/100\relax}>{\raggedleft\arraybackslash}p{\dimexpr(0.735\linewidth-24\tabcolsep)*9/100\relax}>{\raggedleft\arraybackslash}p{\dimexpr(0.735\linewidth-24\tabcolsep)*9/100\relax}>{\raggedleft\arraybackslash}p{\dimexpr(0.735\linewidth-24\tabcolsep)*12/100\relax}>{\raggedleft\arraybackslash}p{\dimexpr(0.735\linewidth-24\tabcolsep)*16/100\relax}@{}}
\caption{Makespans and lower bounds for two, three, and four factories.}\label{tab:appendix-makespans}\\
\toprule
 &  &  &  & \multicolumn{5}{c}{Exact methods} & \multicolumn{4}{c}{Heuristics} \\
\cmidrule(lr){5-9}\cmidrule(lr){10-13}
Instance & Size & $q$ & LB & \shortstack[r]{SAT\\without SB} & \shortstack[r]{SAT\\with SB} & CP & \shortstack[r]{MILP\\CPLEX} & \shortstack[r]{MILP\\Gurobi} & EGM & IGJI & HGTSA & MDGMBMA \\
\midrule
\endfirsthead
\caption[]{Makespans and lower bounds for two, three, and four factories. (continued)}\\
\toprule
 &  &  &  & \multicolumn{5}{c}{Exact methods} & \multicolumn{4}{c}{Heuristics} \\
\cmidrule(lr){5-9}\cmidrule(lr){10-13}
Instance & Size & $q$ & LB & \shortstack[r]{SAT\\without SB} & \shortstack[r]{SAT\\with SB} & CP & \shortstack[r]{MILP\\CPLEX} & \shortstack[r]{MILP\\Gurobi} & EGM & IGJI & HGTSA & MDGMBMA \\
\midrule
\endhead
\midrule
\multicolumn{13}{r}{\textit{Continued on next page}}\\
\endfoot
\bottomrule
\endlastfoot
\textit{tai01} & $15\times 15$ & 2 & 963 & \textbf{966}\rlap{\textsuperscript{*}} & \textbf{966}\rlap{\textsuperscript{*}} & \textbf{966}\rlap{\textsuperscript{*}} & \textbf{966}\rlap{\textsuperscript{*}} & \textbf{966}\rlap{\textsuperscript{*}} & \textbf{966} & \textbf{966} & \textbf{966} & 998 \\
\textit{tai02} & $15\times 15$ & 2 & 942 & \textbf{963}\rlap{\textsuperscript{*}} & \textbf{963}\rlap{\textsuperscript{*}} & \textbf{963}\rlap{\textsuperscript{*}} & \textbf{963}\rlap{\textsuperscript{*}} & \textbf{963}\rlap{\textsuperscript{*}} & \textbf{963} & \textbf{963} & 971 & 1019 \\
\textit{tai03} & $15\times 15$ & 2 & 921 & \textbf{987}\rlap{\textsuperscript{*}} & \textbf{987}\rlap{\textsuperscript{*}} & \textbf{987}\rlap{\textsuperscript{*}} & \textbf{987}\rlap{\textsuperscript{*}} & \textbf{987}\rlap{\textsuperscript{*}} & \textbf{987} & \textbf{987} & 992 & 1012 \\
\textit{tai04} & $15\times 15$ & 2 & 911 & \textbf{939}\rlap{\textsuperscript{*}} & \textbf{939}\rlap{\textsuperscript{*}} & \textbf{939}\rlap{\textsuperscript{*}} & \textbf{939}\rlap{\textsuperscript{*}} & \textbf{939}\rlap{\textsuperscript{*}} & \textbf{939} & \textbf{939} & 943 & 1001 \\
\textit{tai05} & $15\times 15$ & 2 & 940 & \textbf{945}\rlap{\textsuperscript{*}} & \textbf{945}\rlap{\textsuperscript{*}} & \textbf{945}\rlap{\textsuperscript{*}} & \textbf{945}\rlap{\textsuperscript{*}} & \textbf{945}\rlap{\textsuperscript{*}} & \textbf{945} & \textbf{945} & 969 & 949 \\
\textit{tai06} & $15\times 15$ & 2 & 849 & \textbf{956}\rlap{\textsuperscript{*}} & \textbf{956}\rlap{\textsuperscript{*}} & \textbf{956}\rlap{\textsuperscript{*}} & \textbf{956}\rlap{\textsuperscript{*}} & \textbf{956}\rlap{\textsuperscript{*}} & \textbf{956} & \textbf{956} & 967 & 1039 \\
\end{longtable}
\endgroup

\begingroup
\footnotesize\sffamily
\setlength{\tabcolsep}{2pt}
\renewcommand{\arraystretch}{1.00}
\setlength{\LTcapwidth}{\linewidth}
\setlength{\LTleft}{0pt}
\setlength{\LTright}{0pt}
\begin{longtable}{@{}>{\raggedright\arraybackslash}p{0.08\linewidth}>{\centering\arraybackslash}p{0.09\linewidth}>{\centering\arraybackslash}p{0.035\linewidth}>{\raggedleft\arraybackslash}p{\dimexpr(0.795\linewidth-22\tabcolsep)*13/100\relax}>{\raggedleft\arraybackslash}p{\dimexpr(0.795\linewidth-22\tabcolsep)*10/100\relax}>{\raggedleft\arraybackslash}p{\dimexpr(0.795\linewidth-22\tabcolsep)*8/100\relax}>{\raggedleft\arraybackslash}p{\dimexpr(0.795\linewidth-22\tabcolsep)*11/100\relax}>{\raggedleft\arraybackslash}p{\dimexpr(0.795\linewidth-22\tabcolsep)*11/100\relax}>{\raggedleft\arraybackslash}p{\dimexpr(0.795\linewidth-22\tabcolsep)*9/100\relax}>{\raggedleft\arraybackslash}p{\dimexpr(0.795\linewidth-22\tabcolsep)*9/100\relax}>{\raggedleft\arraybackslash}p{\dimexpr(0.795\linewidth-22\tabcolsep)*12/100\relax}>{\raggedleft\arraybackslash}p{\dimexpr(0.795\linewidth-22\tabcolsep)*17/100\relax}@{}}
\caption{Percentage deviations from the best available makespan for $q=2$.}\label{tab:appendix-deviations-2}\\
\toprule
 &  &  & \multicolumn{5}{c}{Exact methods} & \multicolumn{4}{c}{Heuristics} \\
\cmidrule(lr){4-8}\cmidrule(lr){9-12}
Instance & Size & $q$ & \shortstack[r]{SAT\\without SB} & \shortstack[r]{SAT\\with SB} & CP & \shortstack[r]{MILP\\CPLEX} & \shortstack[r]{MILP\\Gurobi} & EGM & IGJI & HGTSA & MDGMBMA \\
\midrule
\endfirsthead
\caption[]{Percentage deviations from the best available makespan for $q=2$. (continued)}\\
\toprule
 &  &  & \multicolumn{5}{c}{Exact methods} & \multicolumn{4}{c}{Heuristics} \\
\cmidrule(lr){4-8}\cmidrule(lr){9-12}
Instance & Size & $q$ & \shortstack[r]{SAT\\without SB} & \shortstack[r]{SAT\\with SB} & CP & \shortstack[r]{MILP\\CPLEX} & \shortstack[r]{MILP\\Gurobi} & EGM & IGJI & HGTSA & MDGMBMA \\
\midrule
\endhead
\midrule
\multicolumn{12}{r}{\textit{Continued on next page}}\\
\endfoot
\bottomrule
\endlastfoot
\textit{tai01} & $15\times 15$ & 2 & \textbf{0.00} & \textbf{0.00} & \textbf{0.00} & \textbf{0.00} & \textbf{0.00} & \textbf{0.00} & \textbf{0.00} & \textbf{0.00} & 3.31 \\
\textit{tai02} & $15\times 15$ & 2 & \textbf{0.00} & \textbf{0.00} & \textbf{0.00} & \textbf{0.00} & \textbf{0.00} & \textbf{0.00} & \textbf{0.00} & 0.83 & 5.82 \\
\textit{tai03} & $15\times 15$ & 2 & \textbf{0.00} & \textbf{0.00} & \textbf{0.00} & \textbf{0.00} & \textbf{0.00} & \textbf{0.00} & \textbf{0.00} & 0.51 & 2.53 \\
\textit{tai04} & $15\times 15$ & 2 & \textbf{0.00} & \textbf{0.00} & \textbf{0.00} & \textbf{0.00} & \textbf{0.00} & \textbf{0.00} & \textbf{0.00} & 0.43 & 6.60 \\
\textit{tai05} & $15\times 15$ & 2 & \textbf{0.00} & \textbf{0.00} & \textbf{0.00} & \textbf{0.00} & \textbf{0.00} & \textbf{0.00} & \textbf{0.00} & 2.54 & 0.42 \\
\textit{tai06} & $15\times 15$ & 2 & \textbf{0.00} & \textbf{0.00} & \textbf{0.00} & \textbf{0.00} & \textbf{0.00} & \textbf{0.00} & \textbf{0.00} & 1.15 & 8.68 \\
\textit{tai07} & $15\times 15$ & 2 & \textbf{0.00} & \textbf{0.00} & \textbf{0.00} & \textbf{0.00} & \textbf{0.00} & \textbf{0.00} & \textbf{0.00} & 0.71 & 5.91 \\
\textit{tai08} & $15\times 15$ & 2 & \textbf{0.00} & \textbf{0.00} & \textbf{0.00} & \textbf{0.00} & \textbf{0.00} & \textbf{0.00} & \textbf{0.00} & 1.84 & 4.29 \\
\end{longtable}
\endgroup

\begingroup
\footnotesize\sffamily
\setlength{\tabcolsep}{2pt}
\renewcommand{\arraystretch}{1.00}
\setlength{\LTcapwidth}{\linewidth}
\setlength{\LTleft}{0pt}
\setlength{\LTright}{0pt}
\begin{longtable}{@{}>{\raggedright\arraybackslash}p{0.08\linewidth}>{\centering\arraybackslash}p{0.09\linewidth}>{\centering\arraybackslash}p{0.035\linewidth}>{\raggedleft\arraybackslash}p{\dimexpr(0.795\linewidth-22\tabcolsep)*13/100\relax}>{\raggedleft\arraybackslash}p{\dimexpr(0.795\linewidth-22\tabcolsep)*10/100\relax}>{\raggedleft\arraybackslash}p{\dimexpr(0.795\linewidth-22\tabcolsep)*8/100\relax}>{\raggedleft\arraybackslash}p{\dimexpr(0.795\linewidth-22\tabcolsep)*11/100\relax}>{\raggedleft\arraybackslash}p{\dimexpr(0.795\linewidth-22\tabcolsep)*11/100\relax}>{\raggedleft\arraybackslash}p{\dimexpr(0.795\linewidth-22\tabcolsep)*9/100\relax}>{\raggedleft\arraybackslash}p{\dimexpr(0.795\linewidth-22\tabcolsep)*9/100\relax}>{\raggedleft\arraybackslash}p{\dimexpr(0.795\linewidth-22\tabcolsep)*12/100\relax}>{\raggedleft\arraybackslash}p{\dimexpr(0.795\linewidth-22\tabcolsep)*17/100\relax}@{}}
\caption{Percentage deviations from the best available makespan for $q=3$.}\label{tab:appendix-deviations-3}\\
\toprule
 &  &  & \multicolumn{5}{c}{Exact methods} & \multicolumn{4}{c}{Heuristics} \\
\cmidrule(lr){4-8}\cmidrule(lr){9-12}
Instance & Size & $q$ & \shortstack[r]{SAT\\without SB} & \shortstack[r]{SAT\\with SB} & CP & \shortstack[r]{MILP\\CPLEX} & \shortstack[r]{MILP\\Gurobi} & EGM & IGJI & HGTSA & MDGMBMA \\
\midrule
\endfirsthead
\caption[]{Percentage deviations from the best available makespan for $q=3$. (continued)}\\
\toprule
 &  &  & \multicolumn{5}{c}{Exact methods} & \multicolumn{4}{c}{Heuristics} \\
\cmidrule(lr){4-8}\cmidrule(lr){9-12}
Instance & Size & $q$ & \shortstack[r]{SAT\\without SB} & \shortstack[r]{SAT\\with SB} & CP & \shortstack[r]{MILP\\CPLEX} & \shortstack[r]{MILP\\Gurobi} & EGM & IGJI & HGTSA & MDGMBMA \\
\midrule
\endhead
\midrule
\multicolumn{12}{r}{\textit{Continued on next page}}\\
\endfoot
\bottomrule
\endlastfoot
\textit{tai01} & $15\times 15$ & 3 & \textbf{0.00} & \textbf{0.00} & \textbf{0.00} & \textbf{0.00} & \textbf{0.00} & \textbf{0.00} & \textbf{0.00} & \textbf{0.00} & 3.95 \\
\textit{tai02} & $15\times 15$ & 3 & \textbf{0.00} & \textbf{0.00} & \textbf{0.00} & \textbf{0.00} & \textbf{0.00} & \textbf{0.00} & \textbf{0.00} & \textbf{0.00} & 2.87 \\
\textit{tai03} & $15\times 15$ & 3 & \textbf{0.00} & \textbf{0.00} & \textbf{0.00} & \textbf{0.00} & \textbf{0.00} & \textbf{0.00} & \textbf{0.00} & \textbf{0.00} & 6.41 \\
\textit{tai04} & $15\times 15$ & 3 & \textbf{0.00} & \textbf{0.00} & \textbf{0.00} & \textbf{0.00} & \textbf{0.00} & \textbf{0.00} & \textbf{0.00} & \textbf{0.00} & 4.83 \\
\textit{tai05} & $15\times 15$ & 3 & \textbf{0.00} & \textbf{0.00} & \textbf{0.00} & \textbf{0.00} & \textbf{0.00} & \textbf{0.00} & \textbf{0.00} & \textbf{0.00} & 6.06 \\
\textit{tai06} & $15\times 15$ & 3 & \textbf{0.00} & \textbf{0.00} & \textbf{0.00} & \textbf{0.00} & \textbf{0.00} & \textbf{0.00} & \textbf{0.00} & \textbf{0.00} & 7.40 \\
\textit{tai07} & $15\times 15$ & 3 & \textbf{0.00} & \textbf{0.00} & \textbf{0.00} & \textbf{0.00} & \textbf{0.00} & \textbf{0.00} & \textbf{0.00} & \textbf{0.00} & 8.13 \\
\textit{tai08} & $15\times 15$ & 3 & \textbf{0.00} & \textbf{0.00} & \textbf{0.00} & \textbf{0.00} & \textbf{0.00} & \textbf{0.00} & \textbf{0.00} & \textbf{0.00} & 2.28 \\
\end{longtable}
\endgroup

\begingroup
\footnotesize\sffamily
\setlength{\tabcolsep}{2pt}
\renewcommand{\arraystretch}{1.00}
\setlength{\LTcapwidth}{\linewidth}
\setlength{\LTleft}{0pt}
\setlength{\LTright}{0pt}
\begin{longtable}{@{}>{\raggedright\arraybackslash}p{0.08\linewidth}>{\centering\arraybackslash}p{0.09\linewidth}>{\centering\arraybackslash}p{0.035\linewidth}>{\raggedleft\arraybackslash}p{\dimexpr(0.795\linewidth-22\tabcolsep)*13/100\relax}>{\raggedleft\arraybackslash}p{\dimexpr(0.795\linewidth-22\tabcolsep)*10/100\relax}>{\raggedleft\arraybackslash}p{\dimexpr(0.795\linewidth-22\tabcolsep)*8/100\relax}>{\raggedleft\arraybackslash}p{\dimexpr(0.795\linewidth-22\tabcolsep)*11/100\relax}>{\raggedleft\arraybackslash}p{\dimexpr(0.795\linewidth-22\tabcolsep)*11/100\relax}>{\raggedleft\arraybackslash}p{\dimexpr(0.795\linewidth-22\tabcolsep)*9/100\relax}>{\raggedleft\arraybackslash}p{\dimexpr(0.795\linewidth-22\tabcolsep)*9/100\relax}>{\raggedleft\arraybackslash}p{\dimexpr(0.795\linewidth-22\tabcolsep)*12/100\relax}>{\raggedleft\arraybackslash}p{\dimexpr(0.795\linewidth-22\tabcolsep)*17/100\relax}@{}}
\caption{Percentage deviations from the best available makespan for $q=4$.}\label{tab:appendix-deviations-4}\\
\toprule
 &  &  & \multicolumn{5}{c}{Exact methods} & \multicolumn{4}{c}{Heuristics} \\
\cmidrule(lr){4-8}\cmidrule(lr){9-12}
Instance & Size & $q$ & \shortstack[r]{SAT\\without SB} & \shortstack[r]{SAT\\with SB} & CP & \shortstack[r]{MILP\\CPLEX} & \shortstack[r]{MILP\\Gurobi} & EGM & IGJI & HGTSA & MDGMBMA \\
\midrule
\endfirsthead
\caption[]{Percentage deviations from the best available makespan for $q=4$. (continued)}\\
\toprule
 &  &  & \multicolumn{5}{c}{Exact methods} & \multicolumn{4}{c}{Heuristics} \\
\cmidrule(lr){4-8}\cmidrule(lr){9-12}
Instance & Size & $q$ & \shortstack[r]{SAT\\without SB} & \shortstack[r]{SAT\\with SB} & CP & \shortstack[r]{MILP\\CPLEX} & \shortstack[r]{MILP\\Gurobi} & EGM & IGJI & HGTSA & MDGMBMA \\
\midrule
\endhead
\midrule
\multicolumn{12}{r}{\textit{Continued on next page}}\\
\endfoot
\bottomrule
\endlastfoot
\textit{tai01} & $15\times 15$ & 4 & \textbf{0.00} & \textbf{0.00} & \textbf{0.00} & \textbf{0.00} & \textbf{0.00} & \textbf{0.00} & \textbf{0.00} & \textbf{0.00} & \textbf{0.00} \\
\textit{tai02} & $15\times 15$ & 4 & \textbf{0.00} & \textbf{0.00} & \textbf{0.00} & \textbf{0.00} & \textbf{0.00} & \textbf{0.00} & \textbf{0.00} & \textbf{0.00} & \textbf{0.00} \\
\textit{tai03} & $15\times 15$ & 4 & \textbf{0.00} & \textbf{0.00} & \textbf{0.00} & \textbf{0.00} & \textbf{0.00} & \textbf{0.00} & \textbf{0.00} & \textbf{0.00} & \textbf{0.00} \\
\textit{tai04} & $15\times 15$ & 4 & \textbf{0.00} & \textbf{0.00} & \textbf{0.00} & \textbf{0.00} & \textbf{0.00} & \textbf{0.00} & \textbf{0.00} & \textbf{0.00} & \textbf{0.00} \\
\textit{tai05} & $15\times 15$ & 4 & \textbf{0.00} & \textbf{0.00} & \textbf{0.00} & \textbf{0.00} & \textbf{0.00} & \textbf{0.00} & \textbf{0.00} & \textbf{0.00} & \textbf{0.00} \\
\textit{tai06} & $15\times 15$ & 4 & \textbf{0.00} & \textbf{0.00} & \textbf{0.00} & \textbf{0.00} & \textbf{0.00} & \textbf{0.00} & \textbf{0.00} & 0.92 & 4.51 \\
\textit{tai07} & $15\times 15$ & 4 & \textbf{0.00} & \textbf{0.00} & \textbf{0.00} & \textbf{0.00} & \textbf{0.00} & \textbf{0.00} & \textbf{0.00} & \textbf{0.00} & \textbf{0.00} \\
\textit{tai08} & $15\times 15$ & 4 & \textbf{0.00} & \textbf{0.00} & \textbf{0.00} & \textbf{0.00} & \textbf{0.00} & \textbf{0.00} & \textbf{0.00} & \textbf{0.00} & \textbf{0.00} \\
\end{longtable}
\endgroup

\section{Instance-Level Runtimes, Makespans, and Solution Statuses}\label{app:runtimes}

Tables~\ref{tab:appendix-runtime-2}--\ref{tab:appendix-runtime-4} report total runtimes in seconds, final makespans, and termination statuses for SAT without and with symmetry breaking (SB), CP, and the MILP formulation solved with CPLEX and Gurobi. The status \emph{optimal} denotes optimality certification, \emph{feasible} denotes a returned schedule without optimality certification, and \emph{timeout} denotes a run that reached the time limit without a recorded makespan. Bold entries mark optimal statuses and the lowest available makespan across the five solver runs, including ties.

\begingroup
\footnotesize\sffamily
\setlength{\tabcolsep}{1.5pt}
\renewcommand{\arraystretch}{1.08}
\setlength{\LTcapwidth}{\linewidth}
\setlength{\LTleft}{0pt}
\setlength{\LTright}{0pt}
\begin{longtable}{@{}>{\raggedright\arraybackslash}p{0.065\linewidth}>{\raggedleft\arraybackslash}p{\dimexpr(0.935\linewidth-30\tabcolsep)*24/500\relax}>{\centering\arraybackslash}p{\dimexpr(0.935\linewidth-30\tabcolsep)*36/500\relax}>{\raggedleft\arraybackslash}p{\dimexpr(0.935\linewidth-30\tabcolsep)*40/500\relax}>{\raggedleft\arraybackslash}p{\dimexpr(0.935\linewidth-30\tabcolsep)*24/500\relax}>{\centering\arraybackslash}p{\dimexpr(0.935\linewidth-30\tabcolsep)*36/500\relax}>{\raggedleft\arraybackslash}p{\dimexpr(0.935\linewidth-30\tabcolsep)*40/500\relax}>{\raggedleft\arraybackslash}p{\dimexpr(0.935\linewidth-30\tabcolsep)*24/500\relax}>{\centering\arraybackslash}p{\dimexpr(0.935\linewidth-30\tabcolsep)*36/500\relax}>{\raggedleft\arraybackslash}p{\dimexpr(0.935\linewidth-30\tabcolsep)*40/500\relax}>{\raggedleft\arraybackslash}p{\dimexpr(0.935\linewidth-30\tabcolsep)*24/500\relax}>{\centering\arraybackslash}p{\dimexpr(0.935\linewidth-30\tabcolsep)*36/500\relax}>{\raggedleft\arraybackslash}p{\dimexpr(0.935\linewidth-30\tabcolsep)*40/500\relax}>{\raggedleft\arraybackslash}p{\dimexpr(0.935\linewidth-30\tabcolsep)*24/500\relax}>{\centering\arraybackslash}p{\dimexpr(0.935\linewidth-30\tabcolsep)*36/500\relax}>{\raggedleft\arraybackslash}p{\dimexpr(0.935\linewidth-30\tabcolsep)*40/500\relax}@{}}
\caption{Total runtimes, makespans, and solution statuses for $q=2$.}\label{tab:appendix-runtime-2}\\
\toprule
 & \multicolumn{3}{c}{SAT without SB} & \multicolumn{3}{c}{SAT with SB} & \multicolumn{3}{c}{CP} & \multicolumn{3}{c}{MILP--CPLEX} & \multicolumn{3}{c}{MILP--Gurobi} \\
\cmidrule(lr){2-4}\cmidrule(lr){5-7}\cmidrule(lr){8-10}\cmidrule(lr){11-13}\cmidrule(lr){14-16}
Instance & $C_{\max}$ & Status & Time (s) & $C_{\max}$ & Status & Time (s) & $C_{\max}$ & Status & Time (s) & $C_{\max}$ & Status & Time (s) & $C_{\max}$ & Status & Time (s) \\
\midrule
\endfirsthead
\caption[]{Total runtimes, makespans, and solution statuses for $q=2$. (continued)}\\
\toprule
 & \multicolumn{3}{c}{SAT without SB} & \multicolumn{3}{c}{SAT with SB} & \multicolumn{3}{c}{CP} & \multicolumn{3}{c}{MILP--CPLEX} & \multicolumn{3}{c}{MILP--Gurobi} \\
\cmidrule(lr){2-4}\cmidrule(lr){5-7}\cmidrule(lr){8-10}\cmidrule(lr){11-13}\cmidrule(lr){14-16}
Instance & $C_{\max}$ & Status & Time (s) & $C_{\max}$ & Status & Time (s) & $C_{\max}$ & Status & Time (s) & $C_{\max}$ & Status & Time (s) & $C_{\max}$ & Status & Time (s) \\
\midrule
\endhead
\midrule
\multicolumn{16}{r}{\textit{Continued on next page}}\\
\endfoot
\bottomrule
\endlastfoot
\textit{tai01} & \textbf{966} & \textbf{optimal} & 0.92 & \textbf{966} & \textbf{optimal} & 0.52 & \textbf{966} & \textbf{optimal} & 1.68 & \textbf{966} & \textbf{optimal} & 5.08 & \textbf{966} & \textbf{optimal} & 7.53 \\
\textit{tai02} & \textbf{963} & \textbf{optimal} & 1.17 & \textbf{963} & \textbf{optimal} & 0.72 & \textbf{963} & \textbf{optimal} & 1.77 & \textbf{963} & \textbf{optimal} & 5.63 & \textbf{963} & \textbf{optimal} & 8.54 \\
\textit{tai03} & \textbf{987} & \textbf{optimal} & 1.17 & \textbf{987} & \textbf{optimal} & 0.57 & \textbf{987} & \textbf{optimal} & 1.98 & \textbf{987} & \textbf{optimal} & 6.60 & \textbf{987} & \textbf{optimal} & 5.80 \\
\textit{tai04} & \textbf{939} & \textbf{optimal} & 1.77 & \textbf{939} & \textbf{optimal} & 1.00 & \textbf{939} & \textbf{optimal} & 3.29 & \textbf{939} & \textbf{optimal} & 12.13 & \textbf{939} & \textbf{optimal} & 11.55 \\
\textit{tai05} & \textbf{945} & \textbf{optimal} & 1.00 & \textbf{945} & \textbf{optimal} & 0.67 & \textbf{945} & \textbf{optimal} & 2.83 & \textbf{945} & \textbf{optimal} & 5.12 & \textbf{945} & \textbf{optimal} & 13.22 \\
\textit{tai06} & \textbf{956} & \textbf{optimal} & 2.13 & \textbf{956} & \textbf{optimal} & 1.17 & \textbf{956} & \textbf{optimal} & 2.25 & \textbf{956} & \textbf{optimal} & 21.66 & \textbf{956} & \textbf{optimal} & 11.41 \\
\textit{tai07} & \textbf{982} & \textbf{optimal} & 0.92 & \textbf{982} & \textbf{optimal} & 0.57 & \textbf{982} & \textbf{optimal} & 1.68 & \textbf{982} & \textbf{optimal} & 12.14 & \textbf{982} & \textbf{optimal} & 10.02 \\
\textit{tai08} & \textbf{980} & \textbf{optimal} & 0.52 & \textbf{980} & \textbf{optimal} & 0.42 & \textbf{980} & \textbf{optimal} & 1.72 & \textbf{980} & \textbf{optimal} & 4.59 & \textbf{980} & \textbf{optimal} & 8.82 \\
\textit{tai09} & \textbf{992} & \textbf{optimal} & 1.04 & \textbf{992} & \textbf{optimal} & 0.87 & \textbf{992} & \textbf{optimal} & 2.02 & \textbf{992} & \textbf{optimal} & 6.70 & \textbf{992} & \textbf{optimal} & 8.00 \\
\textit{tai10} & \textbf{974} & \textbf{optimal} & 2.08 & \textbf{974} & \textbf{optimal} & 0.77 & \textbf{974} & \textbf{optimal} & 2.32 & \textbf{974} & \textbf{optimal} & 7.17 & \textbf{974} & \textbf{optimal} & 56.98 \\
\addlinespace[2pt]
\textit{tai11} & \textbf{1004} & \textbf{optimal} & 25.38 & \textbf{1004} & \textbf{optimal} & 11.42 & \textbf{1004} & \textbf{optimal} & 18.32 & \textbf{1004} & \textbf{optimal} & 149.32 & \textbf{1004} & \textbf{optimal} & 308.63 \\
\textit{tai12} & \textbf{1028} & \textbf{optimal} & 34.03 & \textbf{1028} & \textbf{optimal} & 16.19 & \textbf{1028} & \textbf{optimal} & 20.97 & \textbf{1028} & \textbf{optimal} & 138.76 & \textbf{1028} & \textbf{optimal} & 1195.17 \\
\textit{tai13} & \textbf{1004} & \textbf{optimal} & 13.83 & \textbf{1004} & \textbf{optimal} & 4.29 & \textbf{1004} & \textbf{optimal} & 8.33 & \textbf{1004} & \textbf{optimal} & 364.08 & \textbf{1004} & \textbf{optimal} & 49.32 \\
\textit{tai14} & \textbf{990} & \textbf{optimal} & 10.47 & \textbf{990} & \textbf{optimal} & 2.33 & \textbf{990} & \textbf{optimal} & 4.55 & \textbf{990} & \textbf{optimal} & 40.50 & \textbf{990} & \textbf{optimal} & 30.12 \\
\textit{tai15} & \textbf{991} & \textbf{optimal} & 41.00 & \textbf{991} & \textbf{optimal} & 27.59 & \textbf{991} & \textbf{optimal} & 63.32 & \textbf{991} & \textbf{optimal} & 282.42 & \textbf{991} & \textbf{optimal} & 587.89 \\
\textit{tai16} & \textbf{1033} & \textbf{optimal} & 22.97 & \textbf{1033} & \textbf{optimal} & 9.32 & \textbf{1033} & \textbf{optimal} & 34.96 & \textbf{1033} & \textbf{optimal} & 416.67 & \textbf{1033} & \textbf{optimal} & 492.85 \\
\textit{tai17} & \textbf{1057} & \textbf{optimal} & 14.58 & \textbf{1057} & \textbf{optimal} & 8.70 & \textbf{1057} & \textbf{optimal} & 11.67 & \textbf{1057} & \textbf{optimal} & 88.36 & \textbf{1057} & \textbf{optimal} & 719.15 \\
\textit{tai18} & \textbf{1006} & \textbf{optimal} & 42.84 & \textbf{1006} & \textbf{optimal} & 46.12 & \textbf{1006} & \textbf{optimal} & 99.24 & \textbf{1006} & feasible & 3000.46 & \textbf{1006} & \textbf{optimal} & 2386.63 \\
\textit{tai19} & \textbf{982} & \textbf{optimal} & 40.49 & \textbf{982} & \textbf{optimal} & 31.52 & \textbf{982} & \textbf{optimal} & 95.53 & \textbf{982} & \textbf{optimal} & 1317.03 & 990 & feasible & 3000.92 \\
\textit{tai20} & \textbf{1003} & \textbf{optimal} & 33.25 & \textbf{1003} & \textbf{optimal} & 20.21 & \textbf{1003} & \textbf{optimal} & 41.64 & \textbf{1003} & \textbf{optimal} & 228.34 & \textbf{1003} & \textbf{optimal} & 162.60 \\
\addlinespace[2pt]
\textit{tai21} & \textbf{1300} & \textbf{optimal} & 23.55 & \textbf{1300} & \textbf{optimal} & 13.90 & \textbf{1300} & \textbf{optimal} & 52.03 & \textbf{1300} & \textbf{optimal} & 318.42 & \textbf{1300} & \textbf{optimal} & 218.83 \\
\textit{tai22} & \textbf{1270} & \textbf{optimal} & 32.61 & \textbf{1270} & \textbf{optimal} & 12.18 & \textbf{1270} & \textbf{optimal} & 66.40 & \textbf{1270} & \textbf{optimal} & 241.11 & \textbf{1270} & \textbf{optimal} & 2451.00 \\
\textit{tai23} & \textbf{1242} & \textbf{optimal} & 43.31 & \textbf{1242} & \textbf{optimal} & 16.79 & \textbf{1242} & \textbf{optimal} & 113.75 & \textbf{1242} & \textbf{optimal} & 204.33 & \textbf{1242} & \textbf{optimal} & 281.90 \\
\textit{tai24} & \textbf{1269} & \textbf{optimal} & 53.62 & \textbf{1269} & \textbf{optimal} & 15.10 & \textbf{1269} & \textbf{optimal} & 89.14 & \textbf{1269} & \textbf{optimal} & 2217.54 & \textbf{1269} & feasible & 3000.50 \\
\textit{tai25} & \textbf{1262} & \textbf{optimal} & 21.04 & \textbf{1262} & \textbf{optimal} & 10.54 & \textbf{1262} & \textbf{optimal} & 32.84 & \textbf{1262} & \textbf{optimal} & 372.87 & \textbf{1262} & \textbf{optimal} & 94.08 \\
\textit{tai26} & \textbf{1301} & \textbf{optimal} & 30.71 & \textbf{1301} & \textbf{optimal} & 14.81 & \textbf{1301} & \textbf{optimal} & 79.60 & \textbf{1301} & \textbf{optimal} & 167.19 & \textbf{1301} & \textbf{optimal} & 496.47 \\
\textit{tai27} & \textbf{1344} & \textbf{optimal} & 20.32 & \textbf{1344} & \textbf{optimal} & 9.27 & \textbf{1344} & \textbf{optimal} & 22.02 & \textbf{1344} & \textbf{optimal} & 204.96 & \textbf{1344} & \textbf{optimal} & 71.46 \\
\textit{tai28} & \textbf{1299} & \textbf{optimal} & 12.20 & \textbf{1299} & \textbf{optimal} & 4.95 & \textbf{1299} & \textbf{optimal} & 39.00 & \textbf{1299} & \textbf{optimal} & 183.83 & \textbf{1299} & \textbf{optimal} & 124.37 \\
\textit{tai29} & \textbf{1311} & \textbf{optimal} & 9.48 & \textbf{1311} & \textbf{optimal} & 4.25 & \textbf{1311} & \textbf{optimal} & 13.41 & \textbf{1311} & \textbf{optimal} & 167.79 & \textbf{1311} & \textbf{optimal} & 46.84 \\
\textit{tai30} & \textbf{1269} & \textbf{optimal} & 19.01 & \textbf{1269} & \textbf{optimal} & 13.46 & \textbf{1269} & \textbf{optimal} & 43.52 & \textbf{1269} & \textbf{optimal} & 781.76 & \textbf{1269} & \textbf{optimal} & 163.58 \\
\addlinespace[2pt]
\textit{tai31} & \textbf{1181} & feasible & 3000.12 & 1193 & feasible & 3000.10 & 1215 & feasible & 3000.04 & 1223 & feasible & 3001.63 & 1212 & feasible & 3000.72 \\
\textit{tai32} & 1240 & feasible & 3000.42 & \textbf{1232} & feasible & 3000.10 & 1247 & feasible & 3000.04 & 1238 & feasible & 3001.93 & 1306 & feasible & 3000.67 \\
\textit{tai33} & 1241 & feasible & 3000.14 & \textbf{1235} & feasible & 3000.09 & 1249 & feasible & 3000.05 & 1252 & feasible & 3001.49 & 1240 & feasible & 3000.46 \\
\textit{tai34} & 1227 & feasible & 3000.13 & 1223 & feasible & 3000.13 & \textbf{1207} & feasible & 3000.06 & 1230 & feasible & 3001.19 & 1240 & feasible & 3000.14 \\
\textit{tai35} & 1218 & feasible & 3000.12 & \textbf{1213} & feasible & 3000.15 & 1220 & feasible & 3000.05 & 1250 & feasible & 3001.34 & 1256 & feasible & 3000.53 \\
\textit{tai36} & 1225 & feasible & 3000.12 & 1223 & feasible & 3000.12 & \textbf{1218} & feasible & 3000.05 & 1245 & feasible & 3001.57 & 1250 & feasible & 3000.52 \\
\textit{tai37} & 1228 & feasible & 3000.11 & \textbf{1214} & feasible & 3000.12 & 1236 & feasible & 3000.06 & 1238 & feasible & 3001.42 & 1226 & feasible & 3000.62 \\
\textit{tai38} & 1154 & feasible & 3000.12 & 1146 & feasible & 3000.12 & \textbf{1143} & feasible & 3000.06 & 1159 & feasible & 3001.34 & 1162 & feasible & 3000.25 \\
\textit{tai39} & 1184 & feasible & 3000.16 & 1178 & feasible & 3000.14 & \textbf{1177} & feasible & 3000.05 & 1204 & feasible & 3001.65 & 1218 & feasible & 3000.46 \\
\textit{tai40} & 1172 & feasible & 3000.13 & \textbf{1164} & feasible & 3000.12 & 1180 & feasible & 3000.05 & 1193 & feasible & 3001.32 & 1185 & feasible & 3000.36 \\
\addlinespace[2pt]
\textit{tai41} & 1498 & feasible & 3000.20 & 1492 & feasible & 3000.15 & 1503 & feasible & 3000.05 & 1505 & feasible & 3001.36 & \textbf{1490} & feasible & 3000.32 \\
\textit{tai42} & 1427 & feasible & 3000.15 & 1418 & feasible & 3000.09 & \textbf{1415} & feasible & 3000.07 & 1470 & feasible & 3001.66 & 1477 & feasible & 3000.24 \\
\textit{tai43} & 1390 & feasible & 3000.12 & 1397 & feasible & 3000.15 & 1422 & feasible & 3000.07 & \textbf{1387} & feasible & 3001.40 & 1393 & feasible & 3000.16 \\
\textit{tai44} & \textbf{1451} & feasible & 3000.14 & \textbf{1451} & feasible & 3000.14 & 1478 & feasible & 3000.08 & 1460 & feasible & 3001.78 & 1479 & feasible & 3001.06 \\
\textit{tai45} & 1450 & feasible & 3000.14 & 1445 & feasible & 3000.13 & \textbf{1443} & feasible & 3000.07 & 1470 & feasible & 3001.22 & 1455 & feasible & 3000.22 \\
\textit{tai46} & 1477 & feasible & 3000.17 & \textbf{1473} & feasible & 3000.28 & 1486 & feasible & 3000.06 & 1492 & feasible & 3001.15 & 1504 & feasible & 3000.23 \\
\textit{tai47} & 1399 & feasible & 3000.12 & \textbf{1391} & feasible & 3000.14 & 1435 & feasible & 3000.07 & 1428 & feasible & 3000.98 & 1442 & feasible & 3000.16 \\
\textit{tai48} & 1431 & feasible & 3000.19 & \textbf{1420} & feasible & 3000.14 & 1443 & feasible & 3000.07 & 1450 & feasible & 3001.16 & 1468 & feasible & 3000.38 \\
\textit{tai49} & \textbf{1429} & feasible & 3000.17 & 1430 & feasible & 3000.14 & 1447 & feasible & 3000.08 & 1455 & feasible & 3001.63 & 1479 & feasible & 3000.31 \\
\textit{tai50} & 1442 & feasible & 3000.12 & 1435 & feasible & 3000.12 & \textbf{1430} & feasible & 3000.06 & 1432 & feasible & 3001.41 & 1446 & feasible & 3000.46 \\
\addlinespace[2pt]
\textit{tai51} & 1742 & feasible & 3000.54 & 1750 & feasible & 3000.48 & \textbf{1550} & feasible & 3000.10 & --- & timeout & 3002.09 & --- & timeout & 3000.24 \\
\textit{tai52} & 1722 & feasible & 3000.54 & 1725 & feasible & 3002.35 & \textbf{1557} & feasible & 3000.11 & --- & timeout & 3001.55 & --- & timeout & 3000.30 \\
\textit{tai53} & 1656 & feasible & 3000.51 & 1653 & feasible & 3000.45 & \textbf{1499} & feasible & 3000.11 & --- & timeout & 3002.00 & --- & timeout & 3000.18 \\
\textit{tai54} & 1662 & feasible & 3000.50 & 1656 & feasible & 3000.41 & \textbf{1513} & feasible & 3000.11 & --- & timeout & 3002.03 & --- & timeout & 3000.30 \\
\textit{tai55} & 1725 & feasible & 3004.67 & 1712 & feasible & 3000.47 & \textbf{1581} & feasible & 3000.10 & --- & timeout & 3002.53 & --- & timeout & 3000.31 \\
\textit{tai56} & 1707 & feasible & 3000.54 & 1703 & feasible & 3000.51 & \textbf{1577} & feasible & 3000.10 & --- & timeout & 3002.05 & --- & timeout & 3000.28 \\
\textit{tai57} & 1760 & feasible & 3001.97 & 1763 & feasible & 3000.48 & \textbf{1622} & feasible & 3000.10 & --- & timeout & 3001.54 & --- & timeout & 3000.31 \\
\textit{tai58} & 1773 & feasible & 3000.48 & 1776 & feasible & 3000.51 & \textbf{1649} & feasible & 3000.09 & --- & timeout & 3002.07 & --- & timeout & 3000.34 \\
\textit{tai59} & 1677 & feasible & 3000.51 & 1669 & feasible & 3000.48 & \textbf{1500} & feasible & 3000.11 & --- & timeout & 3002.00 & --- & timeout & 3000.31 \\
\textit{tai60} & 1688 & feasible & 3000.49 & 1691 & feasible & 3000.49 & \textbf{1531} & feasible & 3000.11 & --- & timeout & 3002.08 & --- & timeout & 3000.32 \\
\addlinespace[2pt]
\textit{tai61} & 1937 & feasible & 3000.55 & 1929 & feasible & 3000.62 & \textbf{1763} & feasible & 3000.11 & --- & timeout & 3002.04 & --- & timeout & 3000.32 \\
\textit{tai62} & 1972 & feasible & 3000.60 & 1972 & feasible & 3000.59 & \textbf{1820} & feasible & 3000.12 & --- & timeout & 3002.44 & --- & timeout & 3000.30 \\
\textit{tai63} & 1846 & feasible & 3000.57 & 1848 & feasible & 3000.54 & \textbf{1708} & feasible & 3000.13 & --- & timeout & 3002.06 & --- & timeout & 3000.30 \\
\textit{tai64} & 1830 & feasible & 3000.53 & 1823 & feasible & 3000.52 & \textbf{1685} & feasible & 3000.14 & --- & timeout & 3001.99 & --- & timeout & 3000.25 \\
\textit{tai65} & 1871 & feasible & 3000.55 & 1871 & feasible & 3000.63 & \textbf{1712} & feasible & 3000.12 & --- & timeout & 3002.56 & --- & timeout & 3000.17 \\
\textit{tai66} & 1927 & feasible & 3000.60 & 1933 & feasible & 3000.62 & \textbf{1775} & feasible & 3000.15 & --- & timeout & 3002.02 & --- & timeout & 3000.23 \\
\textit{tai67} & 1887 & feasible & 3000.63 & 1909 & feasible & 3000.65 & \textbf{1739} & feasible & 3000.12 & --- & timeout & 3002.05 & --- & timeout & 3000.29 \\
\textit{tai68} & 1864 & feasible & 3000.63 & 1859 & feasible & 3000.60 & \textbf{1789} & feasible & 3000.14 & --- & timeout & 3002.12 & --- & timeout & 3000.28 \\
\textit{tai69} & 1989 & feasible & 3004.23 & 1980 & feasible & 3000.70 & \textbf{1782} & feasible & 3000.12 & --- & timeout & 3002.56 & --- & timeout & 3000.28 \\
\textit{tai70} & 1984 & feasible & 3000.61 & 1980 & feasible & 3000.81 & \textbf{1862} & feasible & 3000.13 & --- & timeout & 3002.01 & --- & timeout & 3000.29 \\
\end{longtable}
\endgroup

\begingroup
\footnotesize\sffamily
\setlength{\tabcolsep}{1.5pt}
\renewcommand{\arraystretch}{1.08}
\setlength{\LTcapwidth}{\linewidth}
\setlength{\LTleft}{0pt}
\setlength{\LTright}{0pt}
\begin{longtable}{@{}>{\raggedright\arraybackslash}p{0.065\linewidth}>{\raggedleft\arraybackslash}p{\dimexpr(0.935\linewidth-30\tabcolsep)*24/500\relax}>{\centering\arraybackslash}p{\dimexpr(0.935\linewidth-30\tabcolsep)*36/500\relax}>{\raggedleft\arraybackslash}p{\dimexpr(0.935\linewidth-30\tabcolsep)*40/500\relax}>{\raggedleft\arraybackslash}p{\dimexpr(0.935\linewidth-30\tabcolsep)*24/500\relax}>{\centering\arraybackslash}p{\dimexpr(0.935\linewidth-30\tabcolsep)*36/500\relax}>{\raggedleft\arraybackslash}p{\dimexpr(0.935\linewidth-30\tabcolsep)*40/500\relax}>{\raggedleft\arraybackslash}p{\dimexpr(0.935\linewidth-30\tabcolsep)*24/500\relax}>{\centering\arraybackslash}p{\dimexpr(0.935\linewidth-30\tabcolsep)*36/500\relax}>{\raggedleft\arraybackslash}p{\dimexpr(0.935\linewidth-30\tabcolsep)*40/500\relax}>{\raggedleft\arraybackslash}p{\dimexpr(0.935\linewidth-30\tabcolsep)*24/500\relax}>{\centering\arraybackslash}p{\dimexpr(0.935\linewidth-30\tabcolsep)*36/500\relax}>{\raggedleft\arraybackslash}p{\dimexpr(0.935\linewidth-30\tabcolsep)*40/500\relax}>{\raggedleft\arraybackslash}p{\dimexpr(0.935\linewidth-30\tabcolsep)*24/500\relax}>{\centering\arraybackslash}p{\dimexpr(0.935\linewidth-30\tabcolsep)*36/500\relax}>{\raggedleft\arraybackslash}p{\dimexpr(0.935\linewidth-30\tabcolsep)*40/500\relax}@{}}
\caption{Total runtimes, makespans, and solution statuses for $q=3$.}\label{tab:appendix-runtime-3}\\
\toprule
 & \multicolumn{3}{c}{SAT without SB} & \multicolumn{3}{c}{SAT with SB} & \multicolumn{3}{c}{CP} & \multicolumn{3}{c}{MILP--CPLEX} & \multicolumn{3}{c}{MILP--Gurobi} \\
\cmidrule(lr){2-4}\cmidrule(lr){5-7}\cmidrule(lr){8-10}\cmidrule(lr){11-13}\cmidrule(lr){14-16}
Instance & $C_{\max}$ & Status & Time (s) & $C_{\max}$ & Status & Time (s) & $C_{\max}$ & Status & Time (s) & $C_{\max}$ & Status & Time (s) & $C_{\max}$ & Status & Time (s) \\
\midrule
\endfirsthead
\caption[]{Total runtimes, makespans, and solution statuses for $q=3$. (continued)}\\
\toprule
 & \multicolumn{3}{c}{SAT without SB} & \multicolumn{3}{c}{SAT with SB} & \multicolumn{3}{c}{CP} & \multicolumn{3}{c}{MILP--CPLEX} & \multicolumn{3}{c}{MILP--Gurobi} \\
\cmidrule(lr){2-4}\cmidrule(lr){5-7}\cmidrule(lr){8-10}\cmidrule(lr){11-13}\cmidrule(lr){14-16}
Instance & $C_{\max}$ & Status & Time (s) & $C_{\max}$ & Status & Time (s) & $C_{\max}$ & Status & Time (s) & $C_{\max}$ & Status & Time (s) & $C_{\max}$ & Status & Time (s) \\
\midrule
\endhead
\midrule
\multicolumn{16}{r}{\textit{Continued on next page}}\\
\endfoot
\bottomrule
\endlastfoot
\textit{tai01} & \textbf{963} & \textbf{optimal} & 0.12 & \textbf{963} & \textbf{optimal} & 0.07 & \textbf{963} & \textbf{optimal} & 0.09 & \textbf{963} & \textbf{optimal} & 1.02 & \textbf{963} & \textbf{optimal} & 0.39 \\
\textit{tai02} & \textbf{942} & \textbf{optimal} & 0.12 & \textbf{942} & \textbf{optimal} & 0.07 & \textbf{942} & \textbf{optimal} & 0.08 & \textbf{942} & \textbf{optimal} & 1.02 & \textbf{942} & \textbf{optimal} & 0.55 \\
\textit{tai03} & \textbf{921} & \textbf{optimal} & 0.32 & \textbf{921} & \textbf{optimal} & 0.17 & \textbf{921} & \textbf{optimal} & 0.13 & \textbf{921} & \textbf{optimal} & 2.08 & \textbf{921} & \textbf{optimal} & 1.30 \\
\textit{tai04} & \textbf{911} & \textbf{optimal} & 0.12 & \textbf{911} & \textbf{optimal} & 0.07 & \textbf{911} & \textbf{optimal} & 0.10 & \textbf{911} & \textbf{optimal} & 1.02 & \textbf{911} & \textbf{optimal} & 0.47 \\
\textit{tai05} & \textbf{940} & \textbf{optimal} & 0.12 & \textbf{940} & \textbf{optimal} & 0.07 & \textbf{940} & \textbf{optimal} & 0.10 & \textbf{940} & \textbf{optimal} & 1.02 & \textbf{940} & \textbf{optimal} & 0.38 \\
\textit{tai06} & \textbf{892} & \textbf{optimal} & 0.27 & \textbf{892} & \textbf{optimal} & 0.17 & \textbf{892} & \textbf{optimal} & 1.63 & \textbf{892} & \textbf{optimal} & 4.07 & \textbf{892} & \textbf{optimal} & 8.62 \\
\textit{tai07} & \textbf{935} & \textbf{optimal} & 0.12 & \textbf{935} & \textbf{optimal} & 0.07 & \textbf{935} & \textbf{optimal} & 0.10 & \textbf{935} & \textbf{optimal} & 2.02 & \textbf{935} & \textbf{optimal} & 0.88 \\
\textit{tai08} & \textbf{963} & \textbf{optimal} & 0.12 & \textbf{963} & \textbf{optimal} & 0.07 & \textbf{963} & \textbf{optimal} & 0.09 & \textbf{963} & \textbf{optimal} & 1.02 & \textbf{963} & \textbf{optimal} & 0.41 \\
\textit{tai09} & \textbf{982} & \textbf{optimal} & 0.12 & \textbf{982} & \textbf{optimal} & 0.07 & \textbf{982} & \textbf{optimal} & 0.09 & \textbf{982} & \textbf{optimal} & 1.02 & \textbf{982} & \textbf{optimal} & 0.48 \\
\textit{tai10} & \textbf{896} & \textbf{optimal} & 0.22 & \textbf{896} & \textbf{optimal} & 0.12 & \textbf{896} & \textbf{optimal} & 0.25 & \textbf{896} & \textbf{optimal} & 4.07 & \textbf{896} & \textbf{optimal} & 2.63 \\
\addlinespace[2pt]
\textit{tai11} & \textbf{949} & \textbf{optimal} & 1.27 & \textbf{949} & \textbf{optimal} & 0.47 & \textbf{949} & \textbf{optimal} & 0.75 & \textbf{949} & \textbf{optimal} & 4.65 & \textbf{949} & \textbf{optimal} & 4.37 \\
\textit{tai12} & \textbf{1012} & \textbf{optimal} & 0.27 & \textbf{1012} & \textbf{optimal} & 0.17 & \textbf{1012} & \textbf{optimal} & 0.12 & \textbf{1012} & \textbf{optimal} & 3.54 & \textbf{1012} & \textbf{optimal} & 1.35 \\
\textit{tai13} & \textbf{924} & \textbf{optimal} & 1.22 & \textbf{924} & \textbf{optimal} & 0.62 & \textbf{924} & \textbf{optimal} & 3.03 & \textbf{924} & \textbf{optimal} & 17.23 & \textbf{924} & \textbf{optimal} & 16.17 \\
\textit{tai14} & \textbf{990} & \textbf{optimal} & 0.32 & \textbf{990} & \textbf{optimal} & 0.22 & \textbf{990} & \textbf{optimal} & 0.13 & \textbf{990} & \textbf{optimal} & 2.54 & \textbf{990} & \textbf{optimal} & 0.99 \\
\textit{tai15} & \textbf{910} & \textbf{optimal} & 1.72 & \textbf{910} & \textbf{optimal} & 0.87 & \textbf{910} & \textbf{optimal} & 4.62 & \textbf{910} & \textbf{optimal} & 16.73 & \textbf{910} & \textbf{optimal} & 20.58 \\
\textit{tai16} & \textbf{945} & \textbf{optimal} & 1.62 & \textbf{945} & \textbf{optimal} & 0.57 & \textbf{945} & \textbf{optimal} & 4.28 & \textbf{945} & \textbf{optimal} & 14.24 & \textbf{945} & \textbf{optimal} & 13.77 \\
\textit{tai17} & \textbf{979} & \textbf{optimal} & 0.72 & \textbf{979} & \textbf{optimal} & 0.42 & \textbf{979} & \textbf{optimal} & 0.70 & \textbf{979} & \textbf{optimal} & 13.12 & \textbf{979} & \textbf{optimal} & 12.19 \\
\textit{tai18} & \textbf{911} & \textbf{optimal} & 1.57 & \textbf{911} & \textbf{optimal} & 0.87 & \textbf{911} & \textbf{optimal} & 5.25 & \textbf{911} & \textbf{optimal} & 19.23 & \textbf{911} & \textbf{optimal} & 21.45 \\
\textit{tai19} & \textbf{920} & \textbf{optimal} & 0.97 & \textbf{920} & \textbf{optimal} & 0.52 & \textbf{920} & \textbf{optimal} & 1.25 & \textbf{920} & \textbf{optimal} & 9.62 & \textbf{920} & \textbf{optimal} & 12.10 \\
\textit{tai20} & \textbf{928} & \textbf{optimal} & 1.47 & \textbf{928} & \textbf{optimal} & 0.47 & \textbf{928} & \textbf{optimal} & 2.48 & \textbf{928} & \textbf{optimal} & 13.68 & \textbf{928} & \textbf{optimal} & 13.64 \\
\addlinespace[2pt]
\textit{tai21} & \textbf{1218} & \textbf{optimal} & 2.58 & \textbf{1218} & \textbf{optimal} & 0.82 & \textbf{1218} & \textbf{optimal} & 4.27 & \textbf{1218} & \textbf{optimal} & 13.67 & \textbf{1218} & \textbf{optimal} & 15.27 \\
\textit{tai22} & \textbf{1223} & \textbf{optimal} & 1.48 & \textbf{1223} & \textbf{optimal} & 0.72 & \textbf{1223} & \textbf{optimal} & 4.65 & \textbf{1223} & \textbf{optimal} & 15.62 & \textbf{1223} & \textbf{optimal} & 11.72 \\
\textit{tai23} & \textbf{1164} & \textbf{optimal} & 1.93 & \textbf{1164} & \textbf{optimal} & 0.77 & \textbf{1164} & \textbf{optimal} & 5.96 & \textbf{1164} & \textbf{optimal} & 13.81 & \textbf{1164} & \textbf{optimal} & 14.97 \\
\textit{tai24} & \textbf{1172} & \textbf{optimal} & 2.13 & \textbf{1172} & \textbf{optimal} & 1.01 & \textbf{1172} & \textbf{optimal} & 6.04 & \textbf{1172} & \textbf{optimal} & 17.31 & \textbf{1172} & \textbf{optimal} & 18.38 \\
\textit{tai25} & \textbf{1182} & \textbf{optimal} & 1.73 & \textbf{1182} & \textbf{optimal} & 0.77 & \textbf{1182} & \textbf{optimal} & 7.26 & \textbf{1182} & \textbf{optimal} & 13.23 & \textbf{1182} & \textbf{optimal} & 17.94 \\
\textit{tai26} & \textbf{1227} & \textbf{optimal} & 0.67 & \textbf{1227} & \textbf{optimal} & 0.37 & \textbf{1227} & \textbf{optimal} & 5.55 & \textbf{1227} & \textbf{optimal} & 17.62 & \textbf{1227} & \textbf{optimal} & 14.62 \\
\textit{tai27} & \textbf{1291} & \textbf{optimal} & 1.83 & \textbf{1291} & \textbf{optimal} & 0.62 & \textbf{1291} & \textbf{optimal} & 4.59 & \textbf{1291} & \textbf{optimal} & 14.69 & \textbf{1291} & \textbf{optimal} & 7.17 \\
\textit{tai28} & \textbf{1232} & \textbf{optimal} & 1.88 & \textbf{1232} & \textbf{optimal} & 0.97 & \textbf{1232} & \textbf{optimal} & 6.63 & \textbf{1232} & \textbf{optimal} & 36.92 & \textbf{1232} & \textbf{optimal} & 15.59 \\
\textit{tai29} & \textbf{1238} & \textbf{optimal} & 0.97 & \textbf{1238} & \textbf{optimal} & 0.37 & \textbf{1238} & \textbf{optimal} & 1.21 & \textbf{1238} & \textbf{optimal} & 11.65 & \textbf{1238} & \textbf{optimal} & 20.89 \\
\textit{tai30} & \textbf{1212} & \textbf{optimal} & 1.53 & \textbf{1212} & \textbf{optimal} & 0.77 & \textbf{1212} & \textbf{optimal} & 1.24 & \textbf{1212} & \textbf{optimal} & 12.16 & \textbf{1212} & \textbf{optimal} & 9.65 \\
\addlinespace[2pt]
\textit{tai31} & \textbf{995} & \textbf{optimal} & 225.15 & \textbf{995} & \textbf{optimal} & 180.97 & 1009 & feasible & 3000.07 & 1014 & feasible & 3002.08 & 1013 & feasible & 3000.30 \\
\textit{tai32} & \textbf{1033} & \textbf{optimal} & 333.84 & \textbf{1033} & \textbf{optimal} & 194.56 & 1066 & feasible & 3000.07 & 1051 & feasible & 3000.48 & 1067 & feasible & 3000.22 \\
\textit{tai33} & \textbf{1056} & \textbf{optimal} & 100.59 & \textbf{1056} & \textbf{optimal} & 81.90 & \textbf{1056} & \textbf{optimal} & 43.08 & \textbf{1056} & \textbf{optimal} & 941.27 & \textbf{1056} & \textbf{optimal} & 1146.71 \\
\textit{tai34} & \textbf{1022} & \textbf{optimal} & 354.89 & \textbf{1022} & \textbf{optimal} & 222.19 & 1038 & feasible & 3000.05 & 1035 & feasible & 3000.50 & 1056 & feasible & 3000.35 \\
\textit{tai35} & \textbf{1008} & \textbf{optimal} & 236.44 & \textbf{1008} & \textbf{optimal} & 126.86 & 1027 & feasible & 3000.05 & 1026 & feasible & 3000.54 & 1026 & feasible & 3000.27 \\
\textit{tai36} & \textbf{1033} & \textbf{optimal} & 203.68 & \textbf{1033} & \textbf{optimal} & 114.99 & 1056 & feasible & 3000.06 & 1037 & feasible & 3000.59 & 1057 & feasible & 3000.28 \\
\textit{tai37} & \textbf{1045} & \textbf{optimal} & 88.19 & \textbf{1045} & \textbf{optimal} & 76.51 & \textbf{1045} & \textbf{optimal} & 266.70 & \textbf{1045} & \textbf{optimal} & 1544.14 & 1059 & feasible & 3000.26 \\
\textit{tai38} & \textbf{977} & \textbf{optimal} & 147.05 & \textbf{977} & \textbf{optimal} & 76.60 & 1000 & feasible & 3000.07 & 978 & feasible & 3000.33 & 988 & feasible & 3000.14 \\
\textit{tai39} & 958 & feasible & 3000.12 & \textbf{953} & \textbf{optimal} & 2560.50 & 983 & feasible & 3000.06 & 995 & feasible & 3001.38 & 986 & feasible & 3000.30 \\
\textit{tai40} & \textbf{975} & \textbf{optimal} & 165.83 & \textbf{975} & \textbf{optimal} & 94.41 & 998 & feasible & 3000.06 & 978 & feasible & 3000.52 & 999 & feasible & 3000.32 \\
\addlinespace[2pt]
\textit{tai41} & \textbf{1282} & \textbf{optimal} & 659.69 & \textbf{1282} & \textbf{optimal} & 402.91 & 1319 & feasible & 3000.09 & 1306 & feasible & 3001.23 & 1316 & feasible & 3000.31 \\
\textit{tai42} & \textbf{1244} & \textbf{optimal} & 109.48 & \textbf{1244} & \textbf{optimal} & 65.46 & 1271 & feasible & 3000.06 & 1258 & feasible & 3000.42 & 1267 & feasible & 3000.40 \\
\textit{tai43} & \textbf{1230} & \textbf{optimal} & 101.67 & \textbf{1230} & \textbf{optimal} & 86.62 & 1240 & feasible & 3000.08 & \textbf{1230} & \textbf{optimal} & 1312.42 & 1245 & feasible & 3000.17 \\
\textit{tai44} & \textbf{1256} & \textbf{optimal} & 177.81 & \textbf{1256} & \textbf{optimal} & 119.05 & 1273 & feasible & 3000.07 & 1260 & feasible & 3000.46 & 1284 & feasible & 3000.32 \\
\textit{tai45} & \textbf{1261} & \textbf{optimal} & 224.24 & \textbf{1261} & \textbf{optimal} & 115.83 & 1285 & feasible & 3000.07 & 1265 & feasible & 3000.39 & 1284 & feasible & 3000.21 \\
\textit{tai46} & \textbf{1290} & \textbf{optimal} & 119.44 & \textbf{1290} & \textbf{optimal} & 86.97 & 1313 & feasible & 3000.06 & 1297 & feasible & 3000.24 & 1301 & feasible & 3000.16 \\
\textit{tai47} & \textbf{1334} & \textbf{optimal} & 6.60 & \textbf{1334} & \textbf{optimal} & 2.64 & \textbf{1334} & \textbf{optimal} & 1.95 & \textbf{1334} & \textbf{optimal} & 127.37 & \textbf{1334} & \textbf{optimal} & 100.97 \\
\textit{tai48} & \textbf{1282} & \textbf{optimal} & 54.01 & \textbf{1282} & \textbf{optimal} & 45.35 & \textbf{1282} & \textbf{optimal} & 81.32 & \textbf{1282} & \textbf{optimal} & 254.70 & \textbf{1282} & \textbf{optimal} & 490.01 \\
\textit{tai49} & \textbf{1231} & \textbf{optimal} & 524.75 & \textbf{1231} & \textbf{optimal} & 230.05 & 1263 & feasible & 3000.07 & 1243 & feasible & 3000.39 & 1258 & feasible & 3000.19 \\
\textit{tai50} & \textbf{1258} & \textbf{optimal} & 187.81 & \textbf{1258} & \textbf{optimal} & 67.16 & 1282 & feasible & 3000.08 & 1264 & feasible & 3000.37 & 1271 & feasible & 3000.16 \\
\addlinespace[2pt]
\textit{tai51} & 1311 & feasible & 3000.31 & 1296 & feasible & 3000.30 & \textbf{1231} & feasible & 3000.09 & --- & timeout & 3002.54 & --- & timeout & 3000.40 \\
\textit{tai52} & 1289 & feasible & 3000.31 & 1285 & feasible & 3000.30 & \textbf{1227} & feasible & 3000.13 & --- & timeout & 3002.57 & --- & timeout & 3000.39 \\
\textit{tai53} & 1242 & feasible & 3000.25 & 1251 & feasible & 3000.26 & \textbf{1190} & feasible & 3000.13 & --- & timeout & 3002.06 & --- & timeout & 3000.35 \\
\textit{tai54} & 1240 & feasible & 3000.26 & 1243 & feasible & 3000.28 & \textbf{1217} & feasible & 3000.11 & --- & timeout & 3001.99 & --- & timeout & 3000.32 \\
\textit{tai55} & 1292 & feasible & 3000.32 & 1279 & feasible & 3000.28 & \textbf{1250} & feasible & 3000.09 & --- & timeout & 3002.05 & --- & timeout & 3000.31 \\
\textit{tai56} & 1275 & feasible & 3000.28 & 1280 & feasible & 3000.26 & \textbf{1256} & feasible & 3000.13 & --- & timeout & 3002.03 & --- & timeout & 3000.32 \\
\textit{tai57} & 1306 & feasible & 3000.29 & 1313 & feasible & 3000.32 & \textbf{1257} & feasible & 3000.09 & --- & timeout & 3002.06 & --- & timeout & 3000.39 \\
\textit{tai58} & 1326 & feasible & 3000.32 & 1333 & feasible & 3000.30 & \textbf{1277} & feasible & 3000.12 & --- & timeout & 3002.00 & --- & timeout & 3000.37 \\
\textit{tai59} & 1260 & feasible & 3000.30 & 1258 & feasible & 3000.26 & \textbf{1251} & feasible & 3000.11 & --- & timeout & 3002.55 & --- & timeout & 3000.29 \\
\textit{tai60} & 1271 & feasible & 3000.29 & 1275 & feasible & 3000.30 & \textbf{1239} & feasible & 3000.09 & --- & timeout & 3002.01 & --- & timeout & 3000.39 \\
\addlinespace[2pt]
\textit{tai61} & 1524 & feasible & 3000.36 & 1526 & feasible & 3000.37 & \textbf{1496} & feasible & 3000.14 & --- & timeout & 3002.49 & --- & timeout & 3000.35 \\
\textit{tai62} & 1556 & feasible & 3000.33 & 1567 & feasible & 3000.36 & \textbf{1508} & feasible & 3000.15 & --- & timeout & 3002.05 & --- & timeout & 3000.28 \\
\textit{tai63} & 1449 & feasible & 3001.36 & 1452 & feasible & 3000.34 & \textbf{1434} & feasible & 3000.15 & 1545 & feasible & 3000.64 & --- & timeout & 3000.27 \\
\textit{tai64} & 1444 & feasible & 3000.35 & 1441 & feasible & 3001.14 & \textbf{1415} & feasible & 3000.15 & --- & timeout & 3002.10 & --- & timeout & 3000.34 \\
\textit{tai65} & 1471 & feasible & 3000.60 & 1472 & feasible & 3000.33 & \textbf{1418} & feasible & 3000.15 & --- & timeout & 3002.10 & --- & timeout & 3000.34 \\
\textit{tai66} & 1515 & feasible & 3004.96 & 1517 & feasible & 3000.39 & \textbf{1486} & feasible & 3000.14 & --- & timeout & 3002.05 & --- & timeout & 3000.30 \\
\textit{tai67} & 1493 & feasible & 3000.32 & 1492 & feasible & 3000.38 & \textbf{1448} & feasible & 3000.17 & --- & timeout & 3002.09 & --- & timeout & 3000.31 \\
\textit{tai68} & 1469 & feasible & 3000.30 & 1472 & feasible & 3000.34 & \textbf{1428} & feasible & 3000.15 & --- & timeout & 3002.04 & --- & timeout & 3000.31 \\
\textit{tai69} & 1530 & feasible & 3000.32 & 1543 & feasible & 3000.36 & \textbf{1520} & feasible & 3000.17 & --- & timeout & 3001.06 & --- & timeout & 3000.29 \\
\textit{tai70} & 1561 & feasible & 3000.38 & 1558 & feasible & 3000.36 & \textbf{1512} & feasible & 3000.16 & --- & timeout & 3002.56 & --- & timeout & 3000.34 \\
\end{longtable}
\endgroup

\begingroup
\footnotesize\sffamily
\setlength{\tabcolsep}{1.5pt}
\renewcommand{\arraystretch}{1.08}
\setlength{\LTcapwidth}{\linewidth}
\setlength{\LTleft}{0pt}
\setlength{\LTright}{0pt}
\begin{longtable}{@{}>{\raggedright\arraybackslash}p{0.065\linewidth}>{\raggedleft\arraybackslash}p{\dimexpr(0.935\linewidth-30\tabcolsep)*24/500\relax}>{\centering\arraybackslash}p{\dimexpr(0.935\linewidth-30\tabcolsep)*36/500\relax}>{\raggedleft\arraybackslash}p{\dimexpr(0.935\linewidth-30\tabcolsep)*40/500\relax}>{\raggedleft\arraybackslash}p{\dimexpr(0.935\linewidth-30\tabcolsep)*24/500\relax}>{\centering\arraybackslash}p{\dimexpr(0.935\linewidth-30\tabcolsep)*36/500\relax}>{\raggedleft\arraybackslash}p{\dimexpr(0.935\linewidth-30\tabcolsep)*40/500\relax}>{\raggedleft\arraybackslash}p{\dimexpr(0.935\linewidth-30\tabcolsep)*24/500\relax}>{\centering\arraybackslash}p{\dimexpr(0.935\linewidth-30\tabcolsep)*36/500\relax}>{\raggedleft\arraybackslash}p{\dimexpr(0.935\linewidth-30\tabcolsep)*40/500\relax}>{\raggedleft\arraybackslash}p{\dimexpr(0.935\linewidth-30\tabcolsep)*24/500\relax}>{\centering\arraybackslash}p{\dimexpr(0.935\linewidth-30\tabcolsep)*36/500\relax}>{\raggedleft\arraybackslash}p{\dimexpr(0.935\linewidth-30\tabcolsep)*40/500\relax}>{\raggedleft\arraybackslash}p{\dimexpr(0.935\linewidth-30\tabcolsep)*24/500\relax}>{\centering\arraybackslash}p{\dimexpr(0.935\linewidth-30\tabcolsep)*36/500\relax}>{\raggedleft\arraybackslash}p{\dimexpr(0.935\linewidth-30\tabcolsep)*40/500\relax}@{}}
\caption{Total runtimes, makespans, and solution statuses for $q=4$.}\label{tab:appendix-runtime-4}\\
\toprule
 & \multicolumn{3}{c}{SAT without SB} & \multicolumn{3}{c}{SAT with SB} & \multicolumn{3}{c}{CP} & \multicolumn{3}{c}{MILP--CPLEX} & \multicolumn{3}{c}{MILP--Gurobi} \\
\cmidrule(lr){2-4}\cmidrule(lr){5-7}\cmidrule(lr){8-10}\cmidrule(lr){11-13}\cmidrule(lr){14-16}
Instance & $C_{\max}$ & Status & Time (s) & $C_{\max}$ & Status & Time (s) & $C_{\max}$ & Status & Time (s) & $C_{\max}$ & Status & Time (s) & $C_{\max}$ & Status & Time (s) \\
\midrule
\endfirsthead
\caption[]{Total runtimes, makespans, and solution statuses for $q=4$. (continued)}\\
\toprule
 & \multicolumn{3}{c}{SAT without SB} & \multicolumn{3}{c}{SAT with SB} & \multicolumn{3}{c}{CP} & \multicolumn{3}{c}{MILP--CPLEX} & \multicolumn{3}{c}{MILP--Gurobi} \\
\cmidrule(lr){2-4}\cmidrule(lr){5-7}\cmidrule(lr){8-10}\cmidrule(lr){11-13}\cmidrule(lr){14-16}
Instance & $C_{\max}$ & Status & Time (s) & $C_{\max}$ & Status & Time (s) & $C_{\max}$ & Status & Time (s) & $C_{\max}$ & Status & Time (s) & $C_{\max}$ & Status & Time (s) \\
\midrule
\endhead
\midrule
\multicolumn{16}{r}{\textit{Continued on next page}}\\
\endfoot
\bottomrule
\endlastfoot
\textit{tai01} & \textbf{963} & \textbf{optimal} & 0.12 & \textbf{963} & \textbf{optimal} & 0.07 & \textbf{963} & \textbf{optimal} & 0.10 & \textbf{963} & \textbf{optimal} & 1.02 & \textbf{963} & \textbf{optimal} & 0.55 \\
\textit{tai02} & \textbf{942} & \textbf{optimal} & 0.12 & \textbf{942} & \textbf{optimal} & 0.07 & \textbf{942} & \textbf{optimal} & 0.10 & \textbf{942} & \textbf{optimal} & 1.02 & \textbf{942} & \textbf{optimal} & 0.52 \\
\textit{tai03} & \textbf{921} & \textbf{optimal} & 0.12 & \textbf{921} & \textbf{optimal} & 0.07 & \textbf{921} & \textbf{optimal} & 0.10 & \textbf{921} & \textbf{optimal} & 1.52 & \textbf{921} & \textbf{optimal} & 0.72 \\
\textit{tai04} & \textbf{911} & \textbf{optimal} & 0.12 & \textbf{911} & \textbf{optimal} & 0.07 & \textbf{911} & \textbf{optimal} & 0.11 & \textbf{911} & \textbf{optimal} & 1.03 & \textbf{911} & \textbf{optimal} & 0.52 \\
\textit{tai05} & \textbf{940} & \textbf{optimal} & 0.12 & \textbf{940} & \textbf{optimal} & 0.12 & \textbf{940} & \textbf{optimal} & 0.10 & \textbf{940} & \textbf{optimal} & 1.02 & \textbf{940} & \textbf{optimal} & 0.55 \\
\textit{tai06} & \textbf{865} & \textbf{optimal} & 0.07 & \textbf{865} & \textbf{optimal} & 0.07 & \textbf{865} & \textbf{optimal} & 0.25 & \textbf{865} & \textbf{optimal} & 4.53 & \textbf{865} & \textbf{optimal} & 3.55 \\
\textit{tai07} & \textbf{935} & \textbf{optimal} & 0.07 & \textbf{935} & \textbf{optimal} & 0.07 & \textbf{935} & \textbf{optimal} & 0.10 & \textbf{935} & \textbf{optimal} & 1.02 & \textbf{935} & \textbf{optimal} & 0.56 \\
\textit{tai08} & \textbf{963} & \textbf{optimal} & 0.12 & \textbf{963} & \textbf{optimal} & 0.07 & \textbf{963} & \textbf{optimal} & 0.11 & \textbf{963} & \textbf{optimal} & 1.02 & \textbf{963} & \textbf{optimal} & 0.53 \\
\textit{tai09} & \textbf{982} & \textbf{optimal} & 0.12 & \textbf{982} & \textbf{optimal} & 0.07 & \textbf{982} & \textbf{optimal} & 0.10 & \textbf{982} & \textbf{optimal} & 1.02 & \textbf{982} & \textbf{optimal} & 0.56 \\
\textit{tai10} & \textbf{896} & \textbf{optimal} & 0.07 & \textbf{896} & \textbf{optimal} & 0.07 & \textbf{896} & \textbf{optimal} & 0.10 & \textbf{896} & \textbf{optimal} & 1.02 & \textbf{896} & \textbf{optimal} & 0.66 \\
\addlinespace[2pt]
\textit{tai11} & \textbf{949} & \textbf{optimal} & 0.22 & \textbf{949} & \textbf{optimal} & 0.17 & \textbf{949} & \textbf{optimal} & 0.12 & \textbf{949} & \textbf{optimal} & 2.04 & \textbf{949} & \textbf{optimal} & 1.27 \\
\textit{tai12} & \textbf{1012} & \textbf{optimal} & 0.22 & \textbf{1012} & \textbf{optimal} & 0.17 & \textbf{1012} & \textbf{optimal} & 0.12 & \textbf{1012} & \textbf{optimal} & 2.54 & \textbf{1012} & \textbf{optimal} & 1.06 \\
\textit{tai13} & \textbf{919} & \textbf{optimal} & 0.17 & \textbf{919} & \textbf{optimal} & 0.17 & \textbf{919} & \textbf{optimal} & 0.13 & \textbf{919} & \textbf{optimal} & 3.04 & \textbf{919} & \textbf{optimal} & 1.73 \\
\textit{tai14} & \textbf{990} & \textbf{optimal} & 0.27 & \textbf{990} & \textbf{optimal} & 0.22 & \textbf{990} & \textbf{optimal} & 0.16 & \textbf{990} & \textbf{optimal} & 2.04 & \textbf{990} & \textbf{optimal} & 1.22 \\
\textit{tai15} & \textbf{880} & \textbf{optimal} & 0.67 & \textbf{880} & \textbf{optimal} & 0.52 & \textbf{880} & \textbf{optimal} & 0.34 & \textbf{880} & \textbf{optimal} & 13.73 & \textbf{880} & \textbf{optimal} & 10.82 \\
\textit{tai16} & \textbf{932} & \textbf{optimal} & 0.32 & \textbf{932} & \textbf{optimal} & 0.17 & \textbf{932} & \textbf{optimal} & 0.22 & \textbf{932} & \textbf{optimal} & 3.09 & \textbf{932} & \textbf{optimal} & 3.82 \\
\textit{tai17} & \textbf{979} & \textbf{optimal} & 0.17 & \textbf{979} & \textbf{optimal} & 0.12 & \textbf{979} & \textbf{optimal} & 0.14 & \textbf{979} & \textbf{optimal} & 1.54 & \textbf{979} & \textbf{optimal} & 1.03 \\
\textit{tai18} & \textbf{900} & \textbf{optimal} & 0.22 & \textbf{900} & \textbf{optimal} & 0.17 & \textbf{900} & \textbf{optimal} & 0.16 & \textbf{900} & \textbf{optimal} & 10.58 & \textbf{900} & \textbf{optimal} & 5.68 \\
\textit{tai19} & \textbf{920} & \textbf{optimal} & 0.17 & \textbf{920} & \textbf{optimal} & 0.12 & \textbf{920} & \textbf{optimal} & 0.14 & \textbf{920} & \textbf{optimal} & 2.04 & \textbf{920} & \textbf{optimal} & 1.35 \\
\textit{tai20} & \textbf{928} & \textbf{optimal} & 0.17 & \textbf{928} & \textbf{optimal} & 0.12 & \textbf{928} & \textbf{optimal} & 0.14 & \textbf{928} & \textbf{optimal} & 2.04 & \textbf{928} & \textbf{optimal} & 1.92 \\
\addlinespace[2pt]
\textit{tai21} & \textbf{1217} & \textbf{optimal} & 0.27 & \textbf{1217} & \textbf{optimal} & 0.17 & \textbf{1217} & \textbf{optimal} & 0.22 & \textbf{1217} & \textbf{optimal} & 4.06 & \textbf{1217} & \textbf{optimal} & 1.97 \\
\textit{tai22} & \textbf{1223} & \textbf{optimal} & 0.22 & \textbf{1223} & \textbf{optimal} & 0.17 & \textbf{1223} & \textbf{optimal} & 0.19 & \textbf{1223} & \textbf{optimal} & 4.56 & \textbf{1223} & \textbf{optimal} & 2.13 \\
\textit{tai23} & \textbf{1164} & \textbf{optimal} & 0.17 & \textbf{1164} & \textbf{optimal} & 0.12 & \textbf{1164} & \textbf{optimal} & 0.17 & \textbf{1164} & \textbf{optimal} & 2.55 & \textbf{1164} & \textbf{optimal} & 1.83 \\
\textit{tai24} & \textbf{1151} & \textbf{optimal} & 0.27 & \textbf{1151} & \textbf{optimal} & 0.17 & \textbf{1151} & \textbf{optimal} & 0.51 & \textbf{1151} & \textbf{optimal} & 15.62 & \textbf{1151} & \textbf{optimal} & 8.63 \\
\textit{tai25} & \textbf{1170} & \textbf{optimal} & 0.22 & \textbf{1170} & \textbf{optimal} & 0.17 & \textbf{1170} & \textbf{optimal} & 0.21 & \textbf{1170} & \textbf{optimal} & 3.05 & \textbf{1170} & \textbf{optimal} & 7.18 \\
\textit{tai26} & \textbf{1207} & \textbf{optimal} & 0.82 & \textbf{1207} & \textbf{optimal} & 0.37 & \textbf{1207} & \textbf{optimal} & 0.32 & \textbf{1207} & \textbf{optimal} & 10.65 & \textbf{1207} & \textbf{optimal} & 6.32 \\
\textit{tai27} & \textbf{1291} & \textbf{optimal} & 0.27 & \textbf{1291} & \textbf{optimal} & 0.22 & \textbf{1291} & \textbf{optimal} & 0.17 & \textbf{1291} & \textbf{optimal} & 2.55 & \textbf{1291} & \textbf{optimal} & 1.58 \\
\textit{tai28} & \textbf{1221} & \textbf{optimal} & 0.47 & \textbf{1221} & \textbf{optimal} & 0.27 & \textbf{1221} & \textbf{optimal} & 0.27 & \textbf{1221} & \textbf{optimal} & 5.09 & \textbf{1221} & \textbf{optimal} & 8.17 \\
\textit{tai29} & \textbf{1227} & \textbf{optimal} & 0.37 & \textbf{1227} & \textbf{optimal} & 0.32 & \textbf{1227} & \textbf{optimal} & 0.27 & \textbf{1227} & \textbf{optimal} & 4.07 & \textbf{1227} & \textbf{optimal} & 3.85 \\
\textit{tai30} & \textbf{1212} & \textbf{optimal} & 0.22 & \textbf{1212} & \textbf{optimal} & 0.17 & \textbf{1212} & \textbf{optimal} & 0.20 & \textbf{1212} & \textbf{optimal} & 2.05 & \textbf{1212} & \textbf{optimal} & 1.71 \\
\addlinespace[2pt]
\textit{tai31} & \textbf{990} & \textbf{optimal} & 1.82 & \textbf{990} & \textbf{optimal} & 0.62 & \textbf{990} & \textbf{optimal} & 0.28 & \textbf{990} & \textbf{optimal} & 42.14 & \textbf{990} & \textbf{optimal} & 24.84 \\
\textit{tai32} & \textbf{973} & \textbf{optimal} & 19.31 & \textbf{973} & \textbf{optimal} & 9.64 & \textbf{973} & \textbf{optimal} & 123.83 & \textbf{973} & feasible & 3000.32 & 974 & feasible & 3000.14 \\
\textit{tai33} & \textbf{1056} & \textbf{optimal} & 1.77 & \textbf{1056} & \textbf{optimal} & 0.47 & \textbf{1056} & \textbf{optimal} & 0.36 & \textbf{1056} & \textbf{optimal} & 27.11 & \textbf{1056} & \textbf{optimal} & 16.83 \\
\textit{tai34} & \textbf{975} & \textbf{optimal} & 11.99 & \textbf{975} & \textbf{optimal} & 7.31 & \textbf{975} & \textbf{optimal} & 8.41 & \textbf{975} & \textbf{optimal} & 126.24 & \textbf{975} & \textbf{optimal} & 226.48 \\
\textit{tai35} & \textbf{969} & \textbf{optimal} & 10.84 & \textbf{969} & \textbf{optimal} & 2.89 & \textbf{969} & \textbf{optimal} & 16.59 & \textbf{969} & \textbf{optimal} & 128.32 & \textbf{969} & \textbf{optimal} & 256.54 \\
\textit{tai36} & \textbf{988} & \textbf{optimal} & 14.79 & \textbf{988} & \textbf{optimal} & 4.03 & \textbf{988} & \textbf{optimal} & 3.79 & \textbf{988} & \textbf{optimal} & 105.89 & \textbf{988} & \textbf{optimal} & 207.15 \\
\textit{tai37} & \textbf{1045} & \textbf{optimal} & 0.67 & \textbf{1045} & \textbf{optimal} & 0.67 & \textbf{1045} & \textbf{optimal} & 0.43 & \textbf{1045} & \textbf{optimal} & 11.10 & \textbf{1045} & \textbf{optimal} & 13.43 \\
\textit{tai38} & \textbf{952} & \textbf{optimal} & 3.05 & \textbf{952} & \textbf{optimal} & 1.38 & \textbf{952} & \textbf{optimal} & 9.11 & \textbf{952} & \textbf{optimal} & 51.74 & \textbf{952} & \textbf{optimal} & 41.98 \\
\textit{tai39} & \textbf{905} & \textbf{optimal} & 33.77 & \textbf{905} & \textbf{optimal} & 14.36 & \textbf{905} & \textbf{optimal} & 44.48 & \textbf{905} & \textbf{optimal} & 665.71 & 906 & feasible & 3000.17 \\
\textit{tai40} & \textbf{961} & \textbf{optimal} & 1.42 & \textbf{961} & \textbf{optimal} & 0.87 & \textbf{961} & \textbf{optimal} & 5.84 & \textbf{961} & \textbf{optimal} & 64.18 & \textbf{961} & \textbf{optimal} & 40.56 \\
\addlinespace[2pt]
\textit{tai41} & \textbf{1232} & \textbf{optimal} & 18.35 & \textbf{1232} & \textbf{optimal} & 13.63 & \textbf{1232} & \textbf{optimal} & 36.88 & \textbf{1232} & \textbf{optimal} & 795.60 & \textbf{1232} & \textbf{optimal} & 1023.16 \\
\textit{tai42} & \textbf{1192} & \textbf{optimal} & 10.34 & \textbf{1192} & \textbf{optimal} & 4.41 & \textbf{1192} & \textbf{optimal} & 24.88 & \textbf{1192} & \textbf{optimal} & 325.46 & \textbf{1192} & \textbf{optimal} & 216.10 \\
\textit{tai43} & \textbf{1230} & \textbf{optimal} & 3.89 & \textbf{1230} & \textbf{optimal} & 2.02 & \textbf{1230} & \textbf{optimal} & 6.43 & \textbf{1230} & \textbf{optimal} & 86.01 & \textbf{1230} & \textbf{optimal} & 18.71 \\
\textit{tai44} & \textbf{1204} & \textbf{optimal} & 14.62 & \textbf{1204} & \textbf{optimal} & 9.58 & \textbf{1204} & \textbf{optimal} & 26.17 & \textbf{1204} & \textbf{optimal} & 436.69 & \textbf{1204} & \textbf{optimal} & 163.46 \\
\textit{tai45} & \textbf{1253} & \textbf{optimal} & 8.64 & \textbf{1253} & \textbf{optimal} & 3.25 & \textbf{1253} & \textbf{optimal} & 1.51 & \textbf{1253} & \textbf{optimal} & 91.66 & \textbf{1253} & \textbf{optimal} & 83.41 \\
\textit{tai46} & \textbf{1290} & \textbf{optimal} & 2.54 & \textbf{1290} & \textbf{optimal} & 1.43 & \textbf{1290} & \textbf{optimal} & 0.94 & \textbf{1290} & \textbf{optimal} & 74.77 & \textbf{1290} & \textbf{optimal} & 39.05 \\
\textit{tai47} & \textbf{1334} & \textbf{optimal} & 0.98 & \textbf{1334} & \textbf{optimal} & 0.72 & \textbf{1334} & \textbf{optimal} & 0.34 & \textbf{1334} & \textbf{optimal} & 11.10 & \textbf{1334} & \textbf{optimal} & 5.90 \\
\textit{tai48} & \textbf{1282} & \textbf{optimal} & 0.88 & \textbf{1282} & \textbf{optimal} & 0.83 & \textbf{1282} & \textbf{optimal} & 0.52 & \textbf{1282} & \textbf{optimal} & 14.12 & \textbf{1282} & \textbf{optimal} & 10.34 \\
\textit{tai49} & \textbf{1190} & \textbf{optimal} & 16.76 & \textbf{1190} & \textbf{optimal} & 4.25 & \textbf{1190} & \textbf{optimal} & 31.79 & \textbf{1190} & \textbf{optimal} & 81.14 & \textbf{1190} & \textbf{optimal} & 135.97 \\
\textit{tai50} & \textbf{1251} & \textbf{optimal} & 3.49 & \textbf{1251} & \textbf{optimal} & 2.29 & \textbf{1251} & \textbf{optimal} & 6.71 & \textbf{1251} & \textbf{optimal} & 73.32 & \textbf{1251} & \textbf{optimal} & 55.00 \\
\addlinespace[2pt]
\textit{tai51} & \textbf{1079} & feasible & 3000.17 & 1083 & feasible & 3000.18 & 1091 & feasible & 3000.14 & --- & timeout & 3002.11 & --- & timeout & 3000.45 \\
\textit{tai52} & \textbf{1071} & feasible & 3000.18 & 1072 & feasible & 3000.19 & 1108 & feasible & 3000.10 & 1121 & feasible & 3000.68 & 1116 & feasible & 3000.30 \\
\textit{tai53} & \textbf{1036} & feasible & 3000.18 & 1041 & feasible & 3000.62 & 1049 & feasible & 3000.11 & --- & timeout & 3002.08 & --- & timeout & 3000.30 \\
\textit{tai54} & \textbf{1144} & \textbf{optimal} & 214.80 & \textbf{1144} & \textbf{optimal} & 82.66 & \textbf{1144} & \textbf{optimal} & 34.96 & --- & timeout & 3000.73 & \textbf{1144} & \textbf{optimal} & 1020.34 \\
\textit{tai55} & 1059 & feasible & 3000.16 & \textbf{1057} & feasible & 3000.14 & 1071 & feasible & 3000.13 & 1148 & feasible & 3002.14 & --- & timeout & 3000.33 \\
\textit{tai56} & \textbf{1064} & feasible & 3000.16 & 1069 & feasible & 3000.17 & 1096 & feasible & 3000.11 & 1161 & feasible & 3002.25 & 1173 & feasible & 3000.35 \\
\textit{tai57} & \textbf{1137} & \textbf{optimal} & 537.68 & \textbf{1137} & \textbf{optimal} & 496.70 & \textbf{1137} & \textbf{optimal} & 1840.21 & --- & timeout & 3002.13 & \textbf{1137} & \textbf{optimal} & 1467.24 \\
\textit{tai58} & 1101 & feasible & 3000.18 & \textbf{1094} & feasible & 3000.14 & 1105 & feasible & 3000.11 & --- & timeout & 3001.66 & --- & timeout & 3000.33 \\
\textit{tai59} & \textbf{1041} & feasible & 3000.15 & 1051 & feasible & 3000.15 & 1076 & feasible & 3000.11 & --- & timeout & 3002.64 & 1132 & feasible & 3000.31 \\
\textit{tai60} & \textbf{1061} & \textbf{optimal} & 2716.19 & 1065 & feasible & 3000.17 & 1090 & feasible & 3000.12 & --- & timeout & 3001.62 & --- & timeout & 3000.37 \\
\addlinespace[2pt]
\textit{tai61} & 1314 & feasible & 3000.18 & \textbf{1311} & feasible & 3000.21 & 1362 & feasible & 3000.16 & --- & timeout & 3002.18 & 1403 & feasible & 3000.30 \\
\textit{tai62} & \textbf{1329} & feasible & 3000.17 & 1330 & feasible & 3000.23 & 1389 & feasible & 3000.15 & --- & timeout & 3000.69 & 1455 & feasible & 3000.34 \\
\textit{tai63} & \textbf{1289} & \textbf{optimal} & 660.32 & \textbf{1289} & \textbf{optimal} & 814.78 & 1298 & feasible & 3000.18 & 1378 & feasible & 3000.58 & 1339 & feasible & 3000.34 \\
\textit{tai64} & \textbf{1246} & feasible & 3000.20 & 1254 & feasible & 3000.18 & 1309 & feasible & 3000.18 & 1346 & feasible & 3000.85 & 1356 & feasible & 3000.34 \\
\textit{tai65} & \textbf{1271} & feasible & 3000.19 & 1275 & feasible & 3000.20 & 1309 & feasible & 3000.17 & 1390 & feasible & 3000.65 & 1383 & feasible & 3000.38 \\
\textit{tai66} & \textbf{1297} & \textbf{optimal} & 2217.84 & 1299 & feasible & 3000.17 & 1319 & feasible & 3000.18 & 1406 & feasible & 3000.96 & 1404 & feasible & 3000.37 \\
\textit{tai67} & \textbf{1288} & feasible & 3000.19 & \textbf{1288} & feasible & 3000.21 & 1338 & feasible & 3000.14 & 1417 & feasible & 3000.99 & 1410 & feasible & 3000.35 \\
\textit{tai68} & \textbf{1343} & \textbf{optimal} & 389.03 & \textbf{1343} & \textbf{optimal} & 469.78 & \textbf{1343} & \textbf{optimal} & 424.29 & 1391 & feasible & 3000.82 & 1371 & feasible & 3000.35 \\
\textit{tai69} & \textbf{1416} & \textbf{optimal} & 225.32 & \textbf{1416} & \textbf{optimal} & 236.31 & \textbf{1416} & \textbf{optimal} & 96.59 & --- & timeout & 3000.63 & 1431 & feasible & 3000.38 \\
\textit{tai70} & \textbf{1316} & feasible & 3000.18 & 1321 & feasible & 3000.18 & 1353 & feasible & 3000.15 & 1387 & feasible & 3000.72 & --- & timeout & 3000.34 \\
\end{longtable}
\endgroup

\printcredits

\section*{Funding}
This research did not receive any specific grant from funding agencies in the public, commercial, or not-for-profit sectors.

\section*{Declaration of competing interest}
The authors declare that they have no known competing financial interests or personal relationships that could have appeared to influence the work reported in this paper.

\section*{Declaration of generative AI and AI-assisted technologies in the manuscript preparation process}
During the preparation of this work, the authors used OpenAI ChatGPT for language refinement and consistency checks during manuscript preparation. The authors reviewed and verified all outputs and take full responsibility for the accuracy, originality, citations, analyses, and conclusions.

\bibliographystyle{apacite}

\bibliography{cas-refs}

\end{document}